\documentclass[a4paper,11pt]{article}
\pdfoutput=1

\usepackage{jheppub}
\usepackage[T1]{fontenc}
\usepackage{amsmath,amssymb}
\usepackage{mathtools}
\usepackage{graphicx}
\usepackage{booktabs}
\usepackage{slashed}
\usepackage{orcidlink}
\usepackage[normalem]{ulem}
\usepackage{xcolor}
\usepackage{marginnote}
\usepackage{tikz}
\usetikzlibrary{decorations.pathmorphing,decorations.markings,arrows.meta}
\tikzset{diag/.style={line width=0.8pt,scale=0.52,transform shape=false},
quark/.style={postaction={decorate},decoration={markings,mark=at position 0.55 with {\arrow{Stealth[length=5pt,width=4pt]}}}},
wline/.style={dash pattern=on 4pt off 3pt,postaction={decorate},decoration={markings,mark=at position 0.55 with {\arrow{Stealth[length=5pt,width=4pt]}}}},
gluon/.style={decorate,decoration={coil,amplitude=2.6pt,segment length=4.2pt,aspect=0.85}},
ghost/.style={dotted,line width=1pt},
cur/.pic={\draw[fill=white,line width=0.8pt] (0,0) circle (0.26); \draw (-0.18,-0.18)--(0.18,0.18) (-0.18,0.18)--(0.18,-0.18);}}

\newcommand{\nb}{{\bar{n}}}
\newcounter{panel}[figure]

\newcommand{\panels}[1]{\refstepcounter{panel}\label{#1-a}\refstepcounter{panel}\label{#1-b}}
\newcommand{\panelsfour}[1]{\panels{#1}\refstepcounter{panel}\label{#1-c}\refstepcounter{panel}\label{#1-d}}
\newcommand{\MSb}{\overline{\mathrm{MS}}}
\newcommand{\Ord}{\mathcal{O}}
\newcommand{\LQCD}{\Lambda_\mathrm{QCD}}
\newcommand{\eps}{\varepsilon}
\newcommand{\as}{\alpha_s}
\newcommand{\bare}{\mathrm{bare}}
\newcommand{\nn}{\nonumber}
\newcommand{\rd}{\mathrm{d}}
\newcommand{\Tr}{\mathrm{Tr}}
\newcommand{\Gc}{\Gamma_{\!\rm c}}
\newcommand{\gC}{\gamma_{C_1}}
\newcommand{\vp}{v \mspace{-1.5mu} \cdot \mspace{-1.5mu} p}
\newcommand{\vP}{v \mspace{-1.5mu} \cdot \mspace{-1.5mu} P}
\newcommand{\LP}{L_{11}}
\newcommand{\Lmu}{L_1}
\newcommand{\Li}{\mathrm{Li}}
\newcommand{\Cl}{\mathrm{Cl}}

\newcommand{\re}{\mathrm{Re}}
\newcommand{\im}{\mathrm{Im}}

\DeclareRobustCommand{\eq}[1]{Eq.~\eqref{eq:#1}}
\DeclareRobustCommand{\eqs}[2]{Eqs.~\eqref{eq:#1} and \eqref{eq:#2}}

\DeclareRobustCommand{\fig}[1]{Fig.~\ref{fig:#1}}
\DeclareRobustCommand{\figs}[2]{Figs.~\ref{fig:#1} and \ref{fig:#2}}
\DeclareRobustCommand{\msec}[1]{Sec.~\ref{sec:#1}}

\DeclareRobustCommand{\Msec}[1]{Section~\ref{sec:#1}}
\DeclareRobustCommand{\app}[1]{App.~\ref{app:#1}}
\DeclareRobustCommand{\rcite}[1]{Ref.~\cite{#1}}
\DeclareRobustCommand{\rcites}[1]{Refs.~\cite{#1}}
\DeclareRobustCommand{\tab}[1]{Table~\ref{tab:#1}}
\DeclareRobustCommand{\Eq}[1]{Equation~\eqref{eq:#1}}
\DeclareRobustCommand{\Tab}[1]{Table~\ref{tab:#1}}
\DeclareRobustCommand{\Fig}[1]{Figure~\ref{fig:#1}}

\title{Three-loop hard matching coefficient for quasi-TMDs}

\author{Alberto M.~Clavero\,\orcidlink{0009-0004-7406-4776},}
\author{Vicent Mateu\,\orcidlink{0000-0003-0902-5012}}
\affiliation{Departamento de F\'isica Fundamental e IUFFyM,\\Universidad de Salamanca, E-37008 Salamanca, Spain}
\emailAdd{albertomarcla@usal.es}
\emailAdd{vmateu@usal.es}

\abstract{Quasi-transverse-momentum-dependent distributions (quasi-TMDs), defined as equal-time
correlators computable in lattice QCD, factorize for large hadron momentum into
physical TMDs, a non-perturbative soft factor and a perturbative hard
function \mbox{$C_{11}=|C_1|^2$}.
The bare coefficient
$C_1$ coincides with the so-called heavy-light Sudakov form factor that governs the threshold factorization of quasi-PDFs and the factorization of quasi-TMD wave functions.
We compute $C_1$ at $\Ord(\as^3)$ with an automated multiloop setup in a general covariant gauge, reproducing previous
two-loop computations, and provide the first direct calculation of the three-loop non-cusp
anomalous dimension of $C_1$, which confirms the prediction based on the consistency of the
factorization theorem.
We give
all-order relations that determine the logarithmic terms of $C_1$, and discuss the role of the $\pi^2$ terms generated by the
space-like nature of the Wilson line. We also compute $C_1$ in the \mbox{large-$\beta_0$}
limit, i.e.\ all terms of the form $\alpha_s^{n+1}n_f^n$, confirming that the $u=1/2$ renormalon of $C_1$ is purely imaginary and
therefore cancels in $C_{11}$, and show that $\pi^2$-resummation does
not improve the behavior of the series. Finally, we compute the two-loop corrections from secondary
massive quarks, with closed analytic results and convergent threshold, small- and
large-mass expansions, and present a phenomenological analysis at N$^3$LL$^\prime$ including
implications for lattice determinations of the Collins-Soper kernel.}

\begin{document}
\maketitle
\flushbottom
\setcounter{topnumber}{1}\setcounter{bottomnumber}{1}\setcounter{totalnumber}{1}

\section{Introduction}\label{sec:intro}

Transverse-momentum-dependent parton distribution functions (TMD PDFs, or TMDs for
short) describe the
three-dimensional structure of hadrons in momentum space and are essential to
predict observables with a measured transverse momentum much smaller than the hard scale,
such as the
Drell-Yan and $Z$-boson $q_T$ spectra, or semi-inclusive deep-inelastic scattering
(SIDIS)~\cite{Collins:1981uk,Collins:1984kg,Collins:2011zzd,Becher:2010tm,
Echevarria:2011epo,Chiu:2012ir,Boussarie:2023izj}. The definition of TMDs is subtle:
in the factorized cross section, the collinear and soft functions
individually contain rapidity divergences, which cancel only in their product. Well-defined
and universal TMDs are obtained by appropriately splitting the soft function between the
two collinear sectors, either through suitable square roots of soft factors in the
Collins formalism~\cite{Collins:2011zzd} or, equivalently, by distributing the soft
function after zero-bin subtraction~\cite{Manohar:2006nz} in soft-collinear effective theory
(SCET)~\cite{Bauer:2000ew,Bauer:2000yr,Bauer:2001ct,Bauer:2001yt,Bauer:2002nz,Beneke:2002ph,Echevarria:2011epo}.
This requires a rapidity regulator, such as tilted Wilson
lines, the $\delta$, $\eta$ or exponential
regulators~\cite{Collins:2011zzd,Echevarria:2011epo,Chiu:2012ir,Li:2016axz}, and
introduces a rapidity scale $\zeta$ (or $\nu$ in the rapidity renormalization
group~\cite{Chiu:2012ir}) in addition to the renormalization scale $\mu$.
The Collins-Soper (CS) kernel governs the dependence on this scale and allows one to resum the associated rapidity logarithms (see
also the $\zeta$-prescription of \rcite{Scimemi:2018xaf}). At small transverse separations, $b_T \ll 1/\LQCD$, the ingredients of TMD
factorization and evolution are perturbative and known to very high orders: the matching onto collinear parton
distributions~\cite{Luo:2019szz,Ebert:2020yqt,Luo:2020epw} has been computed at $\Ord(\as^3)$,
while the CS kernel~\cite{Li:2016ctv,Vladimirov:2016dll,Duhr:2022yyp,Moult:2022xzt} and the
cusp and non-cusp anomalous dimensions that govern the $\mu$
evolution~\cite{Henn:2019swt,vonManteuffel:2020vjv,Henn:2019rmi,Bruser:2019auj,Moch:2018wjh,Moch:2017uml,Agarwal:2021zft} are known at $\Ord(\as^4)$. For $b_T\gtrsim 1/\LQCD$, however, the operator product expansion that relates
TMDs to collinear PDFs breaks down and the CS kernel itself becomes non-perturbative, so that
global fits to experimental data
\cite{Bacchetta:2017gcc,Scimemi:2019cmh,Bacchetta:2019sam,Bacchetta:2022awv,
Moos:2023yfa,Bacchetta:2024qre,Moos:2025sal} rely on models whose functional form
is a source of theoretical uncertainty.
A first-principles determination of these non-perturbative quantities is therefore highly desirable.

Lattice QCD cannot directly access light-cone correlators, since they have a
real-time dependence. The large-momentum effective theory (LaMET)
\cite{Ji:2013dva,Ji:2014hxa,Ji:2020ect} circumvents this obstacle by considering
equal-time (Euclidean) correlators of a hadron, typically a pion or a nucleon, with mass $M$
and large momentum $P^z=\vP\gg M$ along the direction $v^\mu$ of the space-like
separation between the quark fields.
These quasi-distributions can be related to physical light-cone quantities
through a factorization theorem valid up to corrections suppressed by inverse powers of
the large momentum component $P^z$ (see
\rcites{Lin:2017snn,Cichy:2018mum,Radyushkin:2017cyf,Izubuchi:2018srq,
Constantinou:2020pek} for related approaches and reviews).
For TMDs the relevant objects are quasi-TMD distributions (qTMDs), built from a
quark-antiquark pair connected by a staple-shaped Wilson line with space-like legs of
length $L$ along the direction of the hadron three-momentum
\cite{Hagler:2009mb,Musch:2010ka,Musch:2011er,Yoon:2017qzo,Ji:2018hvs,
Ebert:2018gzl,Ebert:2019okf}. Their factorization into physical TMDs, a soft
factor related to the lattice geometry, and a perturbative hard function was
established in \rcites{Ebert:2019okf,Ji:2019sxk,Ji:2019ewn,Vladimirov:2020ofp,
Ebert:2022fmh} (see also \rcites{Ebert:2019tvc,Ebert:2020gxr,Schindler:2022eva} for
spin-dependent and gluon qTMDs). For quark qTMDs, the hard function is independent of the leading-twist Dirac structure and, since it follows from an operator-level matching, of the hadron. For massless quarks, it is also independent of the quark flavor. The factorization theorem receives power
corrections involving the hadron mass, the transverse separation $b_T$ and the length $L$ of
the staple. For the leading-twist qTMDs, the corrections in the large momentum are
quadratic, of order $M^2/(x\,\vP)^2$ and $1/(b_T\,\vP)^2$, while those due to the finite
length of the staple are linear, of order $b_T/L$ and $1/(ML)$~\cite{Rodini:2022wic,Vladimirov:2021hdn,BrisCuerpo:2026pma}.

At leading power, the $P^z$ dependence of a qTMD enters only through the hard
function and the rapidity scale $\zeta$ of the TMD. Hence, ratios of qTMDs at different
hadron momenta give direct access to the CS kernel~\cite{Ebert:2018gzl,
Ebert:2019tvc,Vladimirov:2020ofp}. This strategy has been implemented by several lattice
collaborations
\cite{Shanahan:2020zxr,Schlemmer:2021aij,Li:2021wvl,Shanahan:2021tst,
LatticePartonLPC:2022eev,Shu:2023cot,LatticePartonLPC:2023pdv,Avkhadiev:2023poz,
Avkhadiev:2024mgd,Bollweg:2024zet,Mukherjee:2024xie,Avkhadiev:2025wps,Tan:2025ofx}, and an alternative determination of the CS kernel from a vacuum soft function has recently been proposed~\cite{Francis:2026czb}. Moreover, qTMDs themselves have been computed for pions and
nucleons~\cite{LatticePartonCollaborationLPC:2022myp,Zhang:2022xuw,Zhao:2023ptv,
Bollweg:2025iol,Bollweg:2025ecn}, and the reduced soft function (related to our $\Psi$ in \msec{fact}), which cannot be
computed directly as an equal-time correlator, has been extracted indirectly from lattice
calculations of light-meson form factors~\cite{Ji:2019sxk,LatticeParton:2020uhz,
Li:2021wvl} (see \rcite{Lin:2026sxj} for a recent review). The precision of these determinations is increasingly limited by the
perturbative accuracy of the hard function, and the slow convergence
observed in some lattice analyses has motivated studies of renormalons and of threshold
resummation for the corresponding kernels
\cite{Braun:2018brg,Liu:2020rqi,Zhang:2023bxs,Ji:2023pba,Liu:2023onm,Ji:2024hit,
delRio:2025qgz}.

The hard function is $C_{11}=|C_1|^2$, where $C_1$ is the Wilson coefficient that matches onto SCET the QCD current built from a light-quark field and a space-like Wilson line. It has been computed at one loop in \rcites{Ji:2019ewn,Ebert:2019okf,Vladimirov:2020ofp,Ebert:2020gxr}, and at two loops both directly~\cite{delRio:2023pse} and from the threshold limit of the matching kernel of quasi-PDFs (qPDFs)~\cite{Ji:2023pba}, where the same object appears as the heavy-light Sudakov form factor. This form factor also governs the factorization of quasi-TMD
wave functions~\cite{Ji:2021znw}. Its non-cusp anomalous dimension is
known at $\Ord(\as^3)$~\cite{delRio:2023pse,Liu:2023onm}, as it follows from the
consistency of the factorization theorem and the anomalous dimensions of other
objects~\cite{Chetyrkin:2003vi,Bruser:2019yjk,Moch:2005tm,Baikov:2009bg,Gehrmann:2010ue},
and the cusp anomalous dimension at $\Ord(\as^4)$~\cite{Henn:2019swt,vonManteuffel:2020vjv,Henn:2019rmi,Bruser:2019auj,Moch:2018wjh,Moch:2017uml}, which allows
renormalization-group (RG) evolution at N$^3$LL~\cite{Avkhadiev:2023poz,
Avkhadiev:2024mgd,delRio:2025qgz}. The missing ingredient for a complete N$^3$LL$^\prime$
analysis is the non-logarithmic three-loop coefficient.

In this article we compute $C_1$ at N$^3$LO. We use an automated setup, similar to the one employed for the three-loop bHQET jet
function in \rcite{Clavero:2024yav}, working in a general covariant gauge. Our two-loop
result reproduces \rcites{delRio:2023pse,Ji:2023pba}, but is obtained to all orders in
$\eps$, and the
cancellation of the gauge parameter provides an explicit check of gauge invariance. The UV poles of the bare
three-loop result provide the first direct calculation of the three-loop non-cusp
anomalous dimension of $C_1$, and confirm the result previously inferred from the
consistency of the factorization theorem and the known anomalous dimensions of other
objects.
Since the logarithmic terms of $C_1$ and $C_{11}$ are fixed by the renormalization group,
we derive all-order relations that express them in terms of anomalous dimensions and
lower-order non-logarithmic coefficients. We also relate the perturbative coefficients of $C_1$
and $C_{11}$. Additionally, these relations allow us to separate the $\pi^2$ terms that
arise from the space-like nature of the Wilson line from the genuinely non-logarithmic contribution. Both contributions are large, but have
opposite signs and cancel partially.

To gain insight into the behavior of the perturbative series at higher orders, we
also compute $C_1$ in the \mbox{large-$\beta_0$} limit, which predicts all terms of
the form $\as^{n+1}n_f^n$ and determines the renormalon structure. This computation was
first carried out in \rcite{Liu:2023onm}, where it was shown that the $u=1/2$ renormalon of
$C_1$ is purely imaginary and cancels in $C_{11}$. We reproduce
these results, derive closed expressions for the renormalization factor, and show that
all half-integer poles cancel in $C_{11}$, whose leading ambiguity is
of order $\LQCD^2/(xP^z)^2$. In this framework we also examine whether summing the $\pi^2$ terms
through an imaginary matching scale improves the convergence, and find it does not.

Since lattice simulations are increasingly performed with dynamical charm quarks, we
furthermore compute the two-loop corrections to $C_{11}$ from secondary massive quarks,
using the Mellin-Barnes (MB) technique of \rcite{Bris:2024bcq},
yielding closed analytic results as well as rapidly converging threshold, small- and
large-mass expansions. Finally, we study the impact of the three-loop corrections on RG-improved
predictions at N$^3$LL$^\prime$ for $C_{11}$ and for the combination of hard functions entering
lattice determinations of the CS kernel.

This article is organized as follows. In \msec{fact} we review the
factorization theorem, fix our notation and compare it to the conventions used in
the literature. \Msec{anom} discusses the RG equations obeyed by $C_1$ and $C_{11}$,
their renormalization factors, the structure of logarithms and the
relations among the coefficients of the various series. The multiloop computation,
carried out in a general covariant gauge, is described in \msec{comp}. The \mbox{large-$\beta_0$}
limit is the subject of \msec{largeb0}, and \msec{massive} discusses the corrections from
secondary massive quarks. \Msec{pheno} contains a phenomenological analysis of $C_{11}$ and
its implications for the CS kernel, and we conclude in \msec{conclusions}. The appendices collect the anomalous dimensions, the two- and three-loop MIs, the analytic solution of the RG equations, and the one-loop result with a
massive gluon.

\section{The qTMD factorization theorem}\label{sec:fact}

In this section we sketch the derivation of the factorization theorem for qTMDs in
the large-momentum limit. Detailed derivations, based on different approaches and
regularization schemes, can be found in
\rcites{Ebert:2019okf,Ji:2019sxk,Ji:2019ewn,Vladimirov:2020ofp,Ebert:2022fmh}. Our
goal is to fix the notation and show that the hard function is
fully determined by an on-shell partonic matrix element of a single current, which
is the object we compute.

\subsection*{Kinematics and definitions}

We use light-cone vectors $n^\mu=(1,0,0,-1)$ and $\nb^\mu=(1,0,0,1)$, with
$n^2=\nb^2=0$ and $n\cdot\nb=2$, and the unit space-like vector\footnote{Explicit components refer to Cartesian coordinates,
$k^\mu=(k^0,k^x,k^y,k^z)$, with a mostly-minus metric.}
\begin{equation}\label{eq:vdef}
v^\mu = \frac{n^\mu-\nb^\mu}{2}=(0,0,0,-1)\,,\qquad v^2=n\cdot v=-\nb\cdot v=-1\,.
\end{equation}
A generic four-vector is decomposed in light-cone coordinates as
\begin{equation}
k^\mu = k^+\,\frac{\nb^\mu}{2} + k^-\,\frac{n^\mu}{2} + k_\perp^\mu\,,
\qquad k^+\equiv n\cdot k\,,\quad k^-\equiv\nb\cdot k\,, \quad
n \cdot k_\perp = \nb \cdot k_\perp = 0\,.
\end{equation}
The hadron whose qTMD we consider has momentum
\mbox{$P^\mu = P^+\,\nb^\mu/2 + \Ord(M^2/P^+)$} and mass $M$. The massless struck
parton carries $p^\mu = x P^\mu$, so that \mbox{$2\vp = x P^+ + \Ord(xM^2/P^+)$}.
Following \rcites{Vladimirov:2020ofp,Rodini:2022wic}, we define two space-like
Wilson lines along $v^\mu$ and the transverse separation
$b^\mu=(0,\vec b_\perp,0)$ whose length we denote by $b_T\equiv|\vec b_\perp|$,
\begin{align}\label{eq:Wilson}
H_v(z) &= \mathcal{P}\exp\Biggl[ig\!\int_{z_v}^{L}\!\rd s\, v \mspace{-1mu}\cdot \mspace{-1mu} A(z_\perp+s v)\Biggr],&
H_b(z) &= \mathcal{P}\exp\Biggl[ig\!\int_0^1\!\rd t\, b\mspace{-1mu}\cdot \mspace{-1mu}A(z+t b)\Biggr],
\end{align}
where $\mathcal{P}$ denotes path ordering, $z_v \equiv -v\cdot z$ and $A^\mu=A^\mu_aT^a$, with $T^a$ the generators in the fundamental representation,
so that both Wilson lines are $N_c\times N_c$ matrices in color space. We also introduce the
quark current $J_f(z)=H_v(z)\,q_f(z)$, with $q_f$ the quark field of
flavor $f$ (e.g.\ $f=u,d,s$). The current carries a fundamental color index and, for
$L\to\infty$, is invariant under gauge transformations that vanish at infinity.
The bare qTMD is then defined as
\begin{equation}\label{eq:qTMDdef}
\Omega^{[\Gamma]}_{f}(x,b;P) = \int\!\frac{\rd z_v}{2\pi}\, e^{-i x z_v v \cdot P}
\bigl\langle P,S\bigr|\,\bar J_f(z_v v+b)\,H_b(L v)\,\frac{\Gamma}{2}\,J_f(0)\,
\bigl|P,S\bigr\rangle\,,
\end{equation}
where $\bar J_f = J_f^\dagger\gamma^0 = \bar q_f H_v^\dagger$. The three Wilson lines form a
staple of length $L$ and width $b_T$ that connects the two quark fields (see \fig{staple-a}), so that the
qTMD is gauge invariant for any finite $L$. The correlator involves only space-like
separations, so it can be computed in Euclidean lattice QCD. Here, $\Gamma$ is a Dirac matrix
satisfying $\slashed{n}\,\Gamma=\Gamma\,\slashed{n}=0$, \mbox{e.g.\ $\Gamma\in\{\slashed{n},
\slashed{n}\gamma_5, i\sigma^{\alpha n}\gamma_5\}$} for the unpolarized, helicity and
transversity distributions, respectively.

The physical (bare) TMD for the same quark flavor $f$ is defined with light-like Wilson
lines $W_\nb$ along $n$ (see \fig{staple-b}),
\begin{align}\label{eq:TMDdef}
F^{[\Gamma]}_{f}(x,b) &= \int\!\frac{\rd z^-\!\!}{2\pi}e^{-\frac{i}{2}x P^+\!z^-}
\!
\langle P,S|\bar q_f\Bigl(\frac{z^-}{2}n+b\Bigr)
W_\nb^\dagger\Bigl(\frac{z^-}{2}n+b\Bigr)H_b(\infty n)\frac{\Gamma}{2}W_\nb(0)q_f(0)
|P,S\rangle,\nn\\[0.2em]
W_\nb(z) &= \mathcal{P}\exp\biggl[ig\!\int_0^\infty\!\rd s\, n\cdot A(z+sn)\biggr],
\end{align}
and for $b=0$ it reduces to the bare collinear PDF, since the two light-like Wilson
lines then combine into a single one running along $n$ between $0$ and $z^-n/2$. Here \mbox{$H_b(\infty n)\equiv\lim_{L\to\infty}H_b(Ln)$} is the
transverse gauge link at light-cone infinity, which is required for gauge invariance in singular gauges such as the
light-cone one~\cite{Ji:2002aa,Belitsky:2002sm} and reduces to unity in
covariant gauges. Note that $W_\nb$ can be
obtained from a finite straight Wilson line of length $L$ in the limit
$L\to\infty$, in complete analogy with $H_v$.

\begin{figure}[t]
\centering
\begin{tabular}{@{}c@{\hspace{0.3cm}}c@{}}
\includegraphics[page=1,scale=0.87]{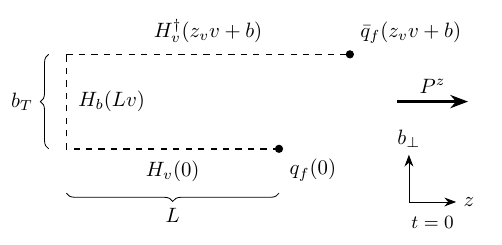} &
\includegraphics[page=2,scale=0.87]{staple}\\[1mm]
(a) & (b)
\end{tabular}
\caption{(a) Equal-time staple-shaped Wilson line of the qTMD in \eq{qTMDdef}, with legs of
length $L$ along the space-like direction $v$, opposite to the hadron momentum. (b) Staple of
the physical TMD in \eq{TMDdef}, with legs along the light-cone direction $n$ extending to
infinity.}
\label{fig:staple}\panels{fig:staple}
\end{figure}

While $\Omega$ depends on $P^z=\vP$, the bare TMD does not. A boost along the $z$ axis
is equivalent to a rescaling of $n^\mu$, and $F$ is invariant under such transformations,
a manifestation of reparametrization invariance~\cite{Manohar:2002fd}. This argument
does not apply to $\Omega$, since $v^\mu$ is space-like and a boost does not simply rescale it.

\subsection*{Sketch of the derivation}

The derivation proceeds in the limit $L\to\infty$ and $P^z\to\infty$, with $b$ fixed.
Since $\Omega$ is gauge invariant for finite $L$, we can work in a covariant gauge, in which
$A^\mu$ vanishes at infinity, such that $H_b(Lv)\to1$ for $L\to\infty$ up to
corrections of order $b_T/L$. The correlator in \eq{qTMDdef} then becomes a matrix element
of a product of two currents $J_f$, each invariant under (non-singular) gauge
transformations: $q_f(x)\to U(x) q_f(x)$ and $H_v(x)\to H_v(x)U^\dagger(x)$. Within each current, the
interactions between the energetic quark and the Wilson line along $v$ set a single hard
scale, $2\vp\simeq2x\,v\cdot P\gg\LQCD$. Integrating out fluctuations at this scale
leaves collinear and soft modes, which are the SCET degrees of freedom. As in TMD
factorization, the transverse separation sets the transverse momenta of both to be of order
$1/b_T$, such that the low-energy theory is SCET$_{\rm II}$, which, unless otherwise stated, we simply
refer to as SCET. Since the two
currents are separated by a transverse distance $b_T\gg 1/(\vp)$, hard interactions
connecting them are power suppressed by $1/[b_T\,(\vp)]^2$, and each current can be matched
separately. Invariance under soft and collinear gauge transformations
fixes the operator structure to be~\cite{Vladimirov:2020ofp}
\begin{equation}\label{eq:currentmatching}
J_f(x) = C_1(\hat P^+)\, H_s(x)\, S_\nb(x)\,
\chi_\nb(x) + \Ord(\lambda)\,,\qquad \chi_\nb \equiv W_\nb^\dagger\, \xi_\nb\,,
\end{equation}
where $\xi_\nb$ is the collinear quark field, $\chi_\nb$ is the corresponding collinear
gauge-invariant jet field, and $H_s$ and $S_\nb$ are soft space- and light-like Wilson lines
along $v$ and $\nb$, respectively. The latter arises from the
eikonal coupling of soft gluons to the $\nb$-collinear quark (equivalently, from
integrating out the off-shell soft-collinear modes in the SCET$_{\rm I}\to{}$SCET$_{\rm II}$
matching). The line $H_s$, in turn, is obtained from $H_v$ by replacing the QCD gluon field by its soft SCET counterpart, $A^\mu\to A_s^\mu$. The Wilson coefficient depends on the label
momentum operator $\hat P^+$ acting on the collinear field, and $\lambda$ denotes the SCET
power-counting parameter. The soft Wilson lines do not transform under collinear gauge
transformations, while under soft ones $H_s\to H_s U_s^\dagger$ and
$S_\nb\to U_s S_\nb$, such that the product $H_s S_\nb$ is invariant. Hence, the right\nobreakdash-hand side is
invariant under both soft and collinear gauge transformations. Since the left-hand side is also gauge invariant, so is $C_1$. As shown in the discussion following \eq{matrixelement}, no other Dirac structure contributes at leading power, so that a single operator, with Wilson coefficient $C_1$, suffices.

At leading power, the soft and collinear sectors decouple in the SCET Lagrangian,
such that the hadronic state factorizes into $|P,S\rangle = |P,S\rangle_\nb\otimes|0\rangle_s$.
Multipole expanding the soft and collinear fields and using that the soft vacuum is colorless,
one obtains
\begin{align}\label{eq:Psidef}
\Omega^{[\Gamma]}_{f}(x,b;P) &= \int\!\frac{\rd z^-\!\!}{2\pi}\,e^{-\frac{i}{2}xP^+\!z^-}
\langle P,S|\,\bar\chi_\nb\Bigl(\frac{z^-}{2}n+b\Bigr)C_1(\hat P^+)^\dagger\,
\frac{\Gamma}{2}\,C_1(\hat P^+)\chi_\nb(0)|P,S\rangle\,\Psi(b_T)\,,\nn\\
\Psi(b_T) &= \frac{1}{N_c}\,\langle 0|\Tr\bigl[S_\nb^\dagger(b)\,H_s^\dagger(b)\,
H_s(0)\,S_\nb(0)\bigr]|0\rangle\,,
\end{align}
where $C_1(\hat P^+)^\dagger$ acts to the left, and we have renamed $z_v\to z^-$: after
the multipole expansion the collinear fields depend only on $\nb\cdot(z_vv)=z_v$, and
$v\cdot P=P^+/2$ at leading power. Since $\chi_\nb$ and the product $H_sS_\nb$ are gauge invariant,
the collinear matrix element and the soft factor $\Psi$ are separately gauge invariant.
For generic transverse separations, $b_T\sim1/\LQCD$,
$\Psi$ is a genuinely non-perturbative object, which does not depend on the
hadron state or the momentum fraction. It involves light-like Wilson lines and hence
cannot be computed directly as an equal-time correlator, but it can be extracted from
lattice calculations of light-meson form factors combined with
LaMET~\cite{Ji:2019sxk,LatticeParton:2020uhz,Li:2021wvl}, or eliminated by considering
suitable ratios of qTMDs, see \msec{CSratio}.
In SCET the large component $P^+$ is a label momentum, while the transverse
components are dynamical~\cite{Bauer:2000yr,Manohar:2006nz}. Making the sum over labels
explicit, the Fourier transform in $z^-$ fixes the label to $xP^+$, such that the label
operators can be traded for the momentum fraction,
\begin{equation}
\int\!\rd z^-\,e^{\frac{i}{2}z^-(\hat P^+-xP^+)}|C_1(\hat P^+)|^2 = C_{11}(xP^+)\int\!\rd z^-\,e^{\frac{i}{2}z^-(\hat P^+-xP^+)}\,,
\end{equation}
and one arrives at the bare factorization theorem
\begin{equation}
\Omega^{[\Gamma]}_f(x,b;P) = C_{11}(2x\,\vP)\, \Psi(b_T)\, F^{[\Gamma]}_f(x,b)+\Ord(\lambda^2)\,,\qquad C_{11}\equiv |C_1|^2\,.
\end{equation}
The bare TMD and $\Psi$ individually contain rapidity divergences,
which cancel in their product, and a rapidity regulator is needed to define them
separately. Since only the product is physical, one can multiply one of them by the square
root of a soft function and divide the other by it, and the specific choice defines the
renormalized TMD. With the convention used for Drell-Yan and SIDIS, discussed in
\msec{intro}, one chooses the soft function with light-like Wilson lines along $n$ and $\nb$,
such that the renormalized TMD is precisely the one entering these processes, while the renormalized $\Psi$
plays the role of the remaining soft contribution. Note that the qTMD itself is free from rapidity
divergences: the space-like Wilson line acts as a physical rapidity regulator. After ultraviolet and rapidity renormalization one has
(renormalized quantities being distinguished from bare ones by their explicit dependence on $\mu$ and, where applicable, on $\zeta$ and $\bar\zeta$)
\begin{equation}\label{eq:factorization}
\Omega^{[\Gamma]}_f(x,b;\mu,P) = C_{11}(2x\,\vP,\mu)\,\Psi(b_T;\mu,\bar\zeta)\,
F^{[\Gamma]}_f(x,b;\mu,\zeta)+\Ord(\lambda^2)\,,
\end{equation}
with $\zeta\bar\zeta = \mu^2(2x\,\vP)^2$. Since $\Omega$ involves only space-like directions, its anomalous dimension has no
cusp term depending on $x\,v\mspace{-1.5mu}\cdot\mspace{-1.5mu}P$, so that the one of $C_{11}$ in \eq{RGEC11} must be compensated
by $F$ and $\Psi$. This fixes the product $\zeta\bar\zeta$, but not $\zeta$ and $\bar\zeta$
separately.

Different notations are used in the literature for the objects entering
\eq{factorization}. In our notation, the LaMET factorization of \rcites{Ji:2019ewn,Ji:2020ect,
LatticePartonLPC:2022eev} reads
\begin{equation}
\Omega^{[\Gamma]}_f(x,b;\mu,P) = C_{11}(2x\,\vP,\mu)\,
\biggl(\frac{\zeta_z}{\zeta}\biggr)^{\!-\mathcal{D}(b_T,\mu)}S_r^{-1/2}(b_T,\mu)\,
F^{[\Gamma]}_f(x,b;\mu,\zeta)\,,
\end{equation}
where ${\zeta_z \equiv (2\vp)^2}$, $S_r$ is the reduced soft function, and $\mathcal{D}$ is the CS
kernel, defined through $\zeta\,\rd\log(F_f)/\rd\zeta=-\mathcal{D}$, which is related to the kernel $K$ used therein by $K=-2\mathcal{D}$. Comparing with \eq{factorization} one finds
\begin{equation}
\Psi(b_T;\mu,\bar\zeta) = \biggl(\frac{\bar\zeta}{\mu^2}\biggr)^{\!-\mathcal{D}(b_T,\mu)}
S_r^{-1/2}(b_T,\mu)\,,
\end{equation}
such that $S_r^{-1/2}(b_T,\mu)=\Psi(b_T;\mu,\mu^2)$. In these references, $\Omega$,
$F$ and $C_{11}$ are denoted $\tilde f$, $f$ and $H$, respectively, while the hard function
is denoted $C^{\rm TMD}_{ns}(\mu,xP^z)$ in \rcites{Ebert:2019okf,Ebert:2022fmh} and $|C_H|^2$
in \rcite{Vladimirov:2020ofp}, where $\Psi$ is dubbed the lattice-related factor. We follow the notation of \rcites{Vladimirov:2020ofp,delRio:2023pse} for the
non-perturbative functions, and that of \rcite{delRio:2023pse} for the Wilson coefficient
$C_1$ and the hard function $C_{11}=|C_1|^2$.

The hard function $C_{11}$ is independent of $\Gamma$: all leading-twist
Dirac structures share the same hard function, as shown at one loop in
\rcite{Ebert:2020gxr} and to all orders below. Since it follows from the
operator relation in \eq{currentmatching}, it is also independent of the hadron and its spin,
and, for massless quarks, of the quark flavor.

\subsection*{Extraction of \texorpdfstring{$\boldsymbol{C_1}$}{C1} from a partonic matrix element}

To compute $C_1$ we consider the matrix element of the current in \eq{currentmatching} between an on-shell
massless quark with momentum $p^\mu=(n\cdot p)\nb^\mu/2$, color $\alpha$ and spin $s$,
and the vacuum. All loop integrals on the SCET side are scaleless and vanish in
dimensional regularization, such that the effective-theory matrix element is simply
$u(p,s)\,\delta_{\alpha\beta}$ to all orders, with $\beta$ the color index of the
operator. In full QCD the matrix element takes the form
\begin{equation}\label{eq:matrixelement}
\langle 0|\,[H_v(0)\, q(0)]_\beta\,|p,s,\alpha\rangle = \mathcal{A}_{\beta\alpha}\, u(p,s)\,,
\end{equation}
where $\mathcal{A}$ is a matrix in color and Dirac spaces, and color conservation implies
$\mathcal{A}_{\beta\alpha}\propto\delta_{\beta\alpha}$. After integrating over all loop momenta, $\mathcal{A}$
depends only on the external vectors $p$ and $v$, so its Dirac structure is a linear combination of the identity,
$\slashed{v}$, $\slashed{p}$ and $\slashed{p}\slashed{v}$. The open quark line contains an
even number of Dirac matrices, since each quark-gluon vertex comes with a massless
propagator and Wilson-line vertices carry none. This excludes $\slashed{v}$ and
$\slashed{p}$, and, as $\slashed{p}\,\slashed{v}\,u(p,s)=2\vp\,u(p,s)$, only the identity remains, such that
$\mathcal{A}_{\beta\alpha}\,u(p,s)=C_1\,\delta_{\beta\alpha}\,u(p,s)$. Multiplying from the
left by $\bar u(p,s)\,\slashed{n}$, summing over spins with
$\sum_s u(p,s)\bar u(p,s)=p^+\slashed{\nb}/2$, and averaging over colors, one
obtains
\begin{equation}\label{eq:projector}
C_1 = \frac{1}{2N_c}\,\Tr\biggl[\frac{\slashed{\nb}\slashed{n}}{4}\,\mathcal{A}\biggr] = 1+\Ord(\as)\,,
\end{equation}
where the trace runs over both color and Dirac indices. The amputated matrix element
\mbox{$\mathcal{A}_{\beta\alpha}=\langle 0|[H_v(0)\,q(0)]_\beta|p,\alpha\rangle_{\rm amp}$} is computed directly with Feynman diagrams.
It is convenient to express the light-cone vectors in terms of $v$ and $p$,
\begin{equation}\label{eq:nnbar}
\nb^\mu = \frac{p^\mu}{\vp}\,,\qquad n^\mu = 2v^\mu+\frac{p^\mu}{\vp}\,,
\end{equation}
such that all scalar products involve only $v$, $p$ and the loop momenta.

Throughout this work we expand in
\begin{equation}
a_s(\mu) \equiv \frac{\as^{(n_f)}(\mu)}{4\pi}\,,
\end{equation}
with $\as$ renormalized in the $\MSb$ scheme with $n_f$ active flavors. We omit the argument of $a_s$
when it is $\mu$, and define the logarithms
\begin{equation}\label{eq:logs}
\Lmu \equiv \log\biggl[\frac{v^2\mu^2}{(2\vp)^2}\biggr]\,,\qquad
\LP \equiv \log\biggl[\frac{\mu^2}{(2\vp)^2}\biggr]\,,
\end{equation}
which for $v^2=-1$ and real $\mu$ are related through $\Lmu = \LP\pm i\pi$, the sign being fixed by the
orientation of the Wilson line, i.e., by the $i0$ prescription of the eikonal propagator. As we shall see, $\log(C_{11})$ depends only on $\re[\Lmu^k]$, while
in the matching coefficient of quasi-TMD wave functions the imaginary parts do not cancel.

\section{Renormalization and anomalous dimensions}\label{sec:anom}

In this section we discuss the general structure of the Wilson coefficient $C_1$ and the hard function $C_{11}$,
starting with the dependence of the bare result on $v$ and $p$, which at every order
in $\as$ is fixed by rescaling invariance and dimensional analysis. We then renormalize $C_1$ and
derive the RG equations of $C_1$ and $C_{11}$, governed by known anomalous dimensions. Finally, we use the RG equations to fix the renormalization factor and
predict all logarithmic terms of the renormalized coefficient from lower-order results.

\subsection{Bare and renormalized coefficients}\label{sec:vdep}

The Feynman rules for the Wilson line $H_v$ are the eikonal vertex $igT^a v^\mu$ and
propagator $i/(v\cdot k+i0)$, which carry no Dirac structure. Since vertices and
eikonal propagators always appear in pairs, every diagram is invariant under the rescaling
$v\to\lambda v$. Together with $p^2=0$, this implies that the bare coefficient can only depend on $v$
and $p$ through the ratio $v^2/(2\vp)^2$. As the coefficient of $(\as^{\bare})^l$ has mass dimension
$-2l\eps$ in $d=4-2\eps$ dimensions, this dependence is completely fixed:
\begin{equation}\label{eq:C1bare}
C_1^{\bare} = \sum_{l=0}^\infty \bigl(Z_{\as} a_s\bigr)^l
\biggl[\frac{v^2\mu^2 e^{\gamma_E}}{(2\vp)^2}\biggr]^{l\eps} C_1^{(l)}(\eps)\,,\qquad
C_1^{(0)}=1\,,
\end{equation}
where the bare coupling is
$\as^{\bare}=Z_{\as}\,\as(\mu)\,\mu^{2\eps}e^{\eps\gamma_E}(4\pi)^{-\eps}$, with $Z_{\as}$ the $\MSb$
renormalization constant of the strong coupling, and
$C_1^{(l)}(\eps)$ are functions of $\eps$ only. At one
loop~\cite{Ji:2019ewn,Ebert:2019okf,Vladimirov:2020ofp}
\begin{equation}\label{eq:C1oneloop}
C_1^{(1)}(\eps) = -\,C_F\,\frac{\Gamma(2-\eps)\,\Gamma(1+2\eps)}{(1-2\eps)\,\eps^2}\,.
\end{equation}
\Eq{C1bare} has two important consequences. First, the computation can be carried out
for any convenient value of $v^2$ and $\vp$. Second, the renormalized coefficient depends on $\mu$, $v$ and $p$ only through the
logarithm $\Lmu$ defined in \eq{logs}. The anomalous
dimensions are therefore the same for space-like and time-like Wilson lines, and the
sign of $v^2$ only determines whether $\Lmu$ is real or acquires an imaginary
part $\pm i\pi$. For a light-like Wilson line, $v^2=0$ and all
loop corrections are instead scaleless and vanish in dimensional regularization, since UV and
IR divergences cancel. The latter include rapidity divergences, which for $v^2\neq0$ are
regulated, so the renormalized coefficient contains powers of $\log(v^2)$ and its light-like limit is singular. For $v^2=-1$, the bare
modulus squared reads
\begin{align}\label{eq:C11bare}
C_{11}^{\bare} ={}& \sum_{l=0}^\infty \bigl(Z_{\as} a_s\bigr)^l
\biggl[\frac{\mu^2 e^{\gamma_E}}{(2\vp)^2}\biggr]^{l\eps}
\\&\times\biggl\{2\!\!\sum_{k=0}^{\lfloor (l-1)/2\rfloor}\! C_1^{(l-k)}(\eps)\,C_1^{(k)}(\eps)
\cos[\pi(l-2k)\eps] + \delta_{l,{\rm even}}\bigl[C_1^{(l/2)}(\eps)\bigr]^2\biggr\},\nn
\end{align}
where $\lfloor x\rfloor$ denotes the integer part of $x$. The cosine, which arises from the phase \mbox{$[v^2]^{l\eps}=e^{\mp i\pi l\eps}$} in \eq{C1bare} and generates the $\pi^2$ terms in $C_{11}$ discussed below, is even and hence independent of the $i0$ prescription.

\label{sec:RGE}

The bare full-theory matrix element in \eq{matrixelement} contains both ultraviolet and infrared divergences.
Since the corresponding SCET bare matrix element is scaleless, the infrared divergences are
reproduced by the renormalized SCET matrix element, such that all poles of
the bare Wilson coefficient $C_1^{\bare}$ are of UV type and hence removed by $\MSb$ renormalization.
The renormalized coefficient is defined through $C_1^{\bare}=Z_{C_1}(\mu)\,C_1(\mu)$,
and obeys the RG equation
\begin{equation}\label{eq:RGEC1}
\mu\frac{\rd\log\bigl[C_1(\mu)\bigr]}{\rd\mu} = \gC[a_s(\mu)] - \frac{\Gc[a_s(\mu)]}{2}\,\Lmu\,,
\end{equation}
where $\Gc$ is the light-like cusp anomalous dimension and $\gC$ is the non-cusp anomalous dimension of $C_1$. We expand all
anomalous dimensions and the QCD $\beta$ function as
\begin{equation}\label{eq:ADexp}
\gamma(a_s) = \sum_{i=0}^\infty \gamma^{(i)} a_s^{i+1}\,,\qquad
\mu\frac{\rd\as}{\rd\mu} = \beta_{\rm QCD}(\as) = -2\as\,\hat\beta(a_s)
= -2\as\sum_{i=0}^\infty \beta_i\, a_s^{i+1}\,.
\end{equation}
Taking the modulus squared, the imaginary part of
$\Lmu$ cancels, and
\begin{equation}\label{eq:RGEC11}
\mu\frac{\rd\log\bigl[C_{11}(\mu)\bigr]}{\rd\mu} = 2\gC[a_s(\mu)] - \Gc[a_s(\mu)]\,\LP\,.
\end{equation}
Its solution reads
\begin{align}\label{eq:C11evol}
C_{11}(2\vp,\mu) &= C_{11}(2\vp,\mu_0)\,U(2\vp,\mu_0,\mu)\,,\\
U(2\vp,\mu_0,\mu) &= \biggl(\frac{\mu_0}{2\vp}\biggr)^{\!-\tilde\omega_{\Gc}(\mu_0,\mu)}
e^{\tilde\omega_{\gC}\!(\mu_0,\mu)-\tilde k_{\Gc}(\mu_0,\mu)}\,,\nn
\end{align}
with the evolution kernels
\begin{equation}\label{eq:kernels}
\tilde\omega_\gamma(\mu_1,\mu_2) \equiv -\int_{a_s(\mu_1)}^{a_s(\mu_2)}\!\rd a_s\,
\frac{\gamma(a_s)}{a_s\,\hat\beta(a_s)}\,,\qquad
\tilde k_\Gamma(\mu_0,\mu) \equiv \int_{\mu_0}^{\mu}\frac{\rd\mu'}{\mu'}\,
\tilde\omega_\Gamma(\mu',\mu)\,.
\end{equation}
The analytic solution for $\tilde\omega_\gamma$ at arbitrary order was derived in
\rcite{Hoang:2021fhn}, while, to the best of our knowledge, the corresponding solution for
$\tilde k_\Gamma$ has not been given in the literature before. These expressions, collected in \app{evolution}, have already been used in the thrust analysis of
\rcite{Benitez-Rathgeb:2024ylc}, although they were not presented explicitly there.

The non-cusp anomalous dimension can be determined from the consistency of the
factorization theorem in \eq{factorization}, generalizing the argument of
\rcite{Vladimirov:2020ofp}. The qTMD is renormalized multiplicatively and, since it only
contains space-like Wilson lines, has no cusp anomalous dimension. Its renormalization is that of the two currents
$J_f=H_vq_f$,
\begin{equation}\label{eq:RGEOmega}
\mu\frac{\rd J_f(\mu)}{\rd\mu} = 2\gamma_J\,J_f(\mu)\,,\qquad
\mu\frac{\rd\Omega_f(\mu)}{\rd\mu} = 4\gamma_J\,\Omega_f(\mu)\,,
\end{equation}
where $\gamma_J$ coincides with the anomalous dimension of the heavy-light current in
heavy-quark effective theory~\cite{Chetyrkin:2003vi}, $\gamma_J=-\tilde\gamma_j/2$ in the
notation therein. The TMD satisfies
\begin{equation}\label{eq:RGEF}
\mu\frac{\rd\log(F_f)}{\rd\mu} = \Gc\log\biggl(\frac{\mu^2}{\zeta}\biggr) - \gamma_V\,,\qquad
\zeta\frac{\rd\log(F_f)}{\rd\zeta} = -\mathcal{D}\,,\qquad
\mu\frac{\rd\mathcal{D}}{\rd\mu} = \Gc\,,
\end{equation}
where $\gamma_V$ is the non-cusp anomalous dimension of the Wilson coefficient $C_V$ that
matches the QCD vector current $\bar q\gamma^\mu q$ onto SCET,
$\mu\,\rd\log(C_V)/\rd\mu = \gamma_V + \Gc\log(-Q^2/\mu^2)$, with $Q$ the momentum
of the current~\cite{Moch:2005tm,Baikov:2009bg,Gehrmann:2010ue}.

Since $\Omega$ and $C_{11}$ are free from rapidity divergences and $\zeta\bar\zeta$ is
fixed, the rapidity dependence of $F$ must be compensated by that of $\Psi$,
$\rd\log(\Psi)/\rd\log(\bar\zeta)=-\mathcal{D}$.\footnote{This also follows directly
from the definition of $\Psi$ in \eq{Psidef}. Rapidity divergences only arise from the
light-like soft Wilson lines $S_\nb$ at transverse separation $b$, and are therefore
governed by the CS kernel, as in the TMD soft function.} The
commutativity of the mixed derivatives then implies
\begin{equation}\label{eq:RGEPsi}
\mu\frac{\rd\log(\Psi)}{\rd\mu} = 4\gamma_\Psi + \Gc\log\biggl(\frac{\mu^2}{\bar\zeta}\biggr)\,.
\end{equation}
Here $\gamma_\Psi$ is related to the anomalous dimension of a heavy quark, $\gamma^Q =
-2\gamma_\Psi$~\cite{Becher:2009kw}, known at three loops from the heavy-to-light soft
function~\cite{Bruser:2019yjk}, see also \rcites{Grozin:2014hna,Grozin:2015kna}.
Combining the previous equations with $\zeta\bar\zeta=\mu^2(2\vp)^2$, the $\mu$ independence of
\eq{factorization} yields \eq{RGEC11} with
\begin{equation}\label{eq:gammaC1}
\gC = 2\,(\gamma_J-\gamma_\Psi) + \frac{\gamma_V}{2}\,.
\end{equation}
This relation provides $\gC$ at three loops, with the explicit coefficients collected in
\app{anomalous}.
Following the derivation in App.~E of \rcite{Clavero:2024yav}, one finds
\begin{equation}\label{eq:logZ}
\log(Z_{C_1}) = \frac{1}{2}\,z\Bigl(\gC-\frac{z_\Gamma}{2},a_s\Bigr)
-\frac{\Lmu}{4}\,z_\Gamma(a_s)\,,\qquad
z(\gamma,a_s) \equiv \int_0^{a_s}\!\frac{\rd x}{x}\,\frac{\gamma(x)}{\eps+\hat\beta(x)}\,,
\end{equation}
with $z_\Gamma(a_s)\equiv z(\Gc,a_s)$, and where the integrand is expanded in powers of
$x$ before integrating, without expanding in $\eps$. \rcite{Clavero:2024yav} also gives a closed
expression for $Z_{\as}$, needed to express $\as^{\bare}$ in terms of $\as(\mu)$ in \eq{C1bare}. Up to
three loops \eq{logZ} gives
\begin{align}\label{eq:logZexp}
\log(Z_{C_1}) ={}& a_s\Biggl(\frac{\gC^{(0)}}{2\eps}-\frac{\Gc^{(0)}}{4\eps^2}
-\frac{\Gc^{(0)}}{4\eps}\Lmu\Biggr)
+a_s^2\Biggl[\frac{3\beta_0\Gc^{(0)}}{16\eps^3}
-\frac{1}{4\eps^2}\Biggl(\beta_0\gC^{(0)}+\frac{\Gc^{(1)}}{4}\Biggr)\\
&\qquad+\frac{\gC^{(1)}}{4\eps}
+\frac18\Biggl(\frac{\beta_0\Gc^{(0)}}{\eps^2}-\frac{\Gc^{(1)}}{\eps}\Biggr)\Lmu\Biggr]
+a_s^3\Biggl[\frac{\gC^{(2)}}{6\eps}-\frac{11\beta_0^2\Gc^{(0)}}{72\eps^4}\nn\\
&\qquad+\frac{1}{3\eps^3}\Biggl(\frac12\beta_0^2\gC^{(0)}+\frac{5}{24}\beta_0\Gc^{(1)}
+\frac13\beta_1\Gc^{(0)}\Biggr)
-\frac{1}{6\eps^2}\Biggl(\beta_1\gC^{(0)}+\beta_0\gC^{(1)}+\frac{\Gc^{(2)}}{6}\Biggr)\nn\\
&\qquad-\frac{1}{12}\Biggl(\frac{\beta_0^2\Gc^{(0)}}{\eps^3}
-\frac{\beta_1\Gc^{(0)}+\beta_0\Gc^{(1)}}{\eps^2}+\frac{\Gc^{(2)}}{\eps}\Biggr)\Lmu\Biggr]
+\Ord(a_s^4)\,.\nn
\end{align}
The renormalization factor for $C_{11}$, $Z_{C_{11}}=|Z_{C_1}|^2$, follows in the same way
from \eq{RGEC11}: $\log(Z_{C_{11}})$ is given by twice the right-hand side of \eq{logZ} with
$\Lmu\to\LP$. We denote the coefficients of the renormalization factors by
$Z_{C_X}=1+\sum_{i=1}^\infty a_s^i\,\delta Z_{C_X}^{(i)}$, with $X=1,11$.

We find it convenient to work with the logarithms of the coefficients, which we denote by
lowercase letters, $c_X\equiv\log(C_X)$ and $c_X^{\bare}\equiv\log(C_X^{\bare})$, with $X=1,11$.
Since the first term of \mbox{$c_1^{\bare}=\log(Z_{C_1})+c_1$} contains only $1/\eps^n$ poles,
it is given by the divergent part of $c_1^{\bare}$ once $\as^{\bare}$ is expressed in terms
of $\as(\mu)$, while $c_1$ is the finite part.

\subsection{Structure of logarithms}\label{sec:logs}
The RG equations~\eqref{eq:RGEC1} and \eqref{eq:RGEC11} completely determine the
logarithmic terms of the renormalized coefficients in terms of anomalous
dimensions and lower-order non-logarithmic coefficients. Here we
collect the corresponding all-order relations, which are a convenient way to present
our results and have been used as checks of our computation. We write
\begin{equation}\label{eq:series}
c_X = \sum_{l=1}^\infty a_s^l\sum_{k=0}^{l+1} c_X^{(l,k)}L_X^k\,,\qquad
C_X = 1+\sum_{l=1}^\infty a_s^l\sum_{k=0}^{2l} C_X^{(l,k)}L_X^k\,,
\end{equation}
where $X=1,11$, the logarithms $L_X$ are defined in \eq{logs}, and all coefficients are real. Since $c_X$ obeys an RG equation linear
in $L_X$, at $l$ loops it contains at most $L_X^{l+1}$, compared to $L_X^{2l}$ for $C_X$.
Inserting \eq{series} into \eq{RGEC1} and using $\rd L_X/\rd\log(\mu)=2$, one finds for $c_1$
\begin{align}\label{eq:c1rec}
c_1^{(l,1)} &= \frac{\gC^{(l-1)}}{2} + \sum_{j=1}^{l-1} j\,\beta_{l-j-1}\,c_1^{(j,0)}\,,\qquad
c_1^{(l,2)} = -\frac{\Gc^{(l-1)}}{8} + \frac12\sum_{j=1}^{l-1} j\,\beta_{l-j-1}\,c_1^{(j,1)}\,,\\
c_1^{(l,k>2)} &= \frac1k\sum_{j=k-2}^{l-1} j\,\beta_{l-j-1}\,c_1^{(j,k-1)}\,.\nn
\end{align}
Hence, $c_1^{(l,1)}$ and $c_1^{(l,2)}$ depend on the $l$-loop non-cusp and cusp anomalous
dimensions, respectively,
while the higher logarithms are fixed by the $\beta$-function coefficients and lower-order results.
The leading-logarithm coefficients, $c_1^{(l,l+1)} = -\Gc^{(0)}\beta_0^{l-1}/[4\,l(l+1)]$, are
obtained by solving recursively the last relation in \eq{c1rec} down to $c_1^{(1,2)}=-\Gc^{(0)}/8$,
given by the first line.
For the coefficients of $C_1$ one obtains
\begin{align}\label{eq:C1rec}
C_1^{(l,k)} &= \frac{1}{4k}\Biggl[2\!\!\sum_{n=\lfloor k/2\rfloor}^{l-1}\!\! C_1^{(n,k-1)}
\Bigl(2n\,\beta_{l-n-1}+\gC^{(l-n-1)}\Bigr)\\
&\hspace{3cm}-(1-\delta_{k1})\!\!\sum_{n=\lfloor (k-1)/2\rfloor}^{l-1}\!\! C_1^{(n,k-2)}\,\Gc^{(l-n-1)}\Biggr],\qquad 1\le k\le 2l\,,\nn
\end{align}
with $C_1^{(0,0)}=1$. The relations for $c_{11}$ and $C_{11}$ follow from
\eqs{c1rec}{C1rec} with the replacements $c_1\to c_{11}$, $C_1\to C_{11}$, $\gC\to2\gC$ and $\Gc\to2\Gc$. Solving \eq{C1rec} recursively, one finds that the
highest logarithms exponentiate, $C_1^{(l,2l)} = (-\Gc^{(0)}/8)^l/l!$, as expected from LL evolution. Also, expanding the
exponential, one obtains the coefficients of $C_X$ from those of $c_X$ through the recursion
\begin{align}\label{eq:Cfromc}
C_X^{(l,k)} &= \frac1l\sum_{j=1}^{l} j\!\!\sum_{n=\max[0,\,k-2(l-j)]}^{\min(j+1,\,k)}\!\!
c_X^{(j,n)}\,C_X^{(l-j,k-n)}\,,\qquad 0\le k\le 2l\,,\\
\intertext{with $C_X^{(0,0)}=1$. Isolating the $j=l$ term, which forces $n=k$, yields the inverse relation}
c_X^{(l,k)} &= C_X^{(l,k)} - \frac1l\sum_{j=1}^{l-1} j\!\!\sum_{n=\max[0,\,k-2(l-j)]}^{\min(j+1,\,k)}\!\!
c_X^{(j,n)}\,C_X^{(l-j,k-n)}\,,\qquad 0\le k\le l+1\,.\label{eq:cfromC}
\end{align}
\label{sec:pi2}%
Since $c_{11} = 2\,\re(c_1)$, the coefficients of $c_{11}$ are
linear combinations of those of $c_1$:
\begin{equation}\label{eq:c11fromc1}
c_{11}^{(l,j)} = 2\!\!\sum_{m=0}^{\lfloor(l+1-j)/2\rfloor}\!\!(-\pi^2)^m
\binom{j+2m}{2m}\,c_1^{(l,j+2m)}\,.
\end{equation}
For the modulus squared one has $C_{11} = C_1(\LP+i\pi)\,C_1(\LP-i\pi)$, which gives
\begin{align}
C_{11}^{(l,p)} &= \!\!\sum_{m=0}^{\lfloor(2l-p)/2\rfloor}\!\!(-\pi^2)^m\Biggl[
2\binom{p+2m}{2m}C_1^{(l,p+2m)} + \sum_{j=1}^{l-1}\sum_{k=0}^{p+2m}
C_1^{(l-j,k)}\,C_1^{(j,p+2m-k)}\,S^{\,p}_{k,p+2m-k}\Biggr],\nn\\
S^{\,p}_{k,n} &\equiv \sum_{r=0}^n(-1)^{n-r}\binom{n}{r}\binom{k}{p-r}\,.\label{eq:C11fromC1}
\end{align}
\Eq{c11fromc1} shows that the non-logarithmic coefficient of $c_{11}$,
\begin{equation}\label{eq:c11nonlog}
c_{11}^{(l,0)} = 2\,c_1^{(l,0)} + 2\!\!\sum_{m=1}^{\lfloor(l+1)/2\rfloor}\!\!(-\pi^2)^m\,c_1^{(l,2m)}\,,
\end{equation}
receives contributions from the logarithmic coefficients of $c_1$, which are fixed by
anomalous dimensions and lower-order coefficients through \eq{c1rec}. As shown in \tab{pi2}, the sum of these $\pi^2$-enhanced terms is of opposite
sign to $c_1^{(l,0)}$ and cancels a large fraction of it at each order.
The cancellation is almost complete for the
$n_f$-independent terms, $99.8\%$ at three loops, and becomes weaker for higher powers of $n_f$,
$87\%$ and $77\%$ for the linear and quadratic terms, the latter in agreement
with the \mbox{large-$\beta_0$} result of \tab{pi2lb0}. As a consequence, $c_{11}^{(3,0)}$, and likewise $C_{11}^{(3,0)}$, is dominated by its $n_f$-dependent terms.

Because of this cancellation, the perturbative corrections to $c_{11}$ are much
smaller than those to $c_1$, although the ratios between consecutive orders are similar for
both series. The same holds for $C_{11}$ and $C_1$, see \tab{numbers}. The
asymptotic behavior differs, however: in \msec{largeb0} we show that,
in the \mbox{large-$\beta_0$} limit, $c_1$ has a $u=1/2$ renormalon which is absent in $c_{11}$,
such that the coefficients of $c_1$ eventually grow faster. Summing the $\pi^2$ terms through an imaginary
matching scale~\cite{Ahrens:2008qu}, which amounts to using the series for $c_1$, is
therefore not advantageous.

\begin{table}[t]
\centering
\small
\begin{tabular}{cccc}
\toprule
$l$ & $2c_1^{(l,0)}$ & $\pi^2$ terms & $c_{11}^{(l,0)}$\\
\midrule
1 & $-16.30$ & $13.16$ & $-3.140$\\
2 & $-341.5+38.69\,n_f$ & $308.8-23.39\,n_f$ & $-32.73+15.30\,n_f$\\
3 & $-23875+4269\,n_f-149.1\,n_f^2$ & $23822-3731\,n_f+114.8\,n_f^2$
& $-53.01+537.2\,n_f-34.32\,n_f^2$\\
\bottomrule
\end{tabular}
\caption{Decomposition of the non-logarithmic coefficient $c_{11}^{(l,0)}$ according to
\eq{c11nonlog} into the contribution from $c_1^{(l,0)}$ and the $\pi^2$-enhanced terms,
which are determined by lower-order coefficients and anomalous dimensions.}
\label{tab:pi2}
\end{table}

\section{Multiloop computation}\label{sec:comp}

In this section we describe the computation of $C_1^{(l)}(\eps)$. We first discuss the
general features, which are common to all loop orders, and then present the two- and
three-loop calculations. Our setup closely follows that used for the three-loop bHQET jet
function in \rcite{Clavero:2024yav}, to which we refer for further details.

\subsection{General setup}\label{sec:setup}

We compute $C_1$ through the projection in \eq{projector}. The quark line and the internal gluon, quark and ghost
fields are treated with the QCD Feynman rules for massless quarks, and the
Wilson line with the eikonal rules given in \msec{vdep}.\footnote{The four-gluon vertex is replaced by an interaction mediated by a non-propagating
auxiliary field~\cite{Draggiotis:1998gr,Duhr:2006iq,Weinzierl:2016bus}, such that the color and
Lorentz structures of each diagram factorize and can be computed separately.}
The tree-level and one-loop diagrams are shown in \figs{diagrams1L-a}{diagrams1L-b}, respectively. As discussed in
\msec{vdep}, the result depends on the kinematics only through the overall factor
$[v^2/(2\vp)^2]^{l\eps}$, such that we set $v^2=1$ and $2\vp=1$, and restore the dependence on
$v^2$ and $\vp$ at the end. Since $p^2=0$, this choice
removes all kinematic variables from the computation and turns every integral into a real-valued function of $\eps$. Using \eq{nnbar}, the
projector in \eq{projector} becomes $\slashed{\nb}\slashed{n}/4=\slashed{p}\slashed{v}/(2\vp)$.

\begin{figure}[t]
\centering
\begin{tabular}{c@{\hspace{1.5cm}}c}
\includegraphics[trim=0 0 344 0,clip,scale=0.62]{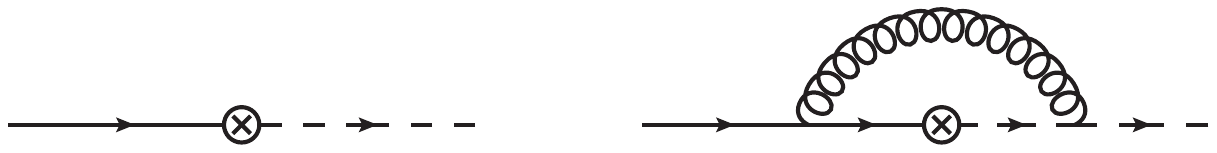} &
\includegraphics[trim=290 0 0 0,clip,scale=0.62]{LO_NLO}\\[1mm]
(a) & (b)
\end{tabular}
\caption{Diagrams contributing to $C_1$ at tree level (a) and one loop (b). The
dashed line represents the Wilson line $H_v$ and the crossed circle the
current insertion. At one loop we only show the non-vanishing diagram in a covariant
gauge.}
\label{fig:diagrams1L}\panels{fig:diagrams1L}
\end{figure}

Feynman diagrams are generated with \texttt{QGRAF}~4.0.5~\cite{Nogueira:1991ex}. We work in a
general covariant gauge, in which the gluon propagator reads
\begin{equation}
\frac{-i}{k^2+i0}\biggl[g^{\mu\nu} - (1-\xi)\,\frac{k^\mu k^\nu}{k^2+i0}\biggr],
\end{equation}
and keep the full dependence on the gauge parameter $\xi$ at every loop order. Each diagram is then assigned to an integral family, defined by its propagator denominators
supplemented by irreducible numerators, such that every scalar product of the loop momenta
among themselves or with $p$ and $v$ is a linear combination of denominators and
numerators. This mapping procedure is handled by the \texttt{Mathematica}~\cite{mathematica} package
\texttt{Looping}~\cite{Looping}, which also identifies scaleless sectors and exploits symmetries coming from shifts of momenta to
find relations among loop integrals. \texttt{Looping} also generates the
\texttt{FORM}~\cite{Vermaseren:2000nd,Ruijl:2017dtg} files needed to compute each diagram, as well as the
input files for \texttt{FIRE}~\cite{Smirnov:2008iw,Smirnov:2019qkx,Smirnov:2023yhb,
Smirnov:2025prc} and \texttt{AMFlow}~\cite{Liu:2022chg,Huang:2026rjb} described below. The Dirac and color algebra are carried out in \texttt{FORM} (the latter with
\texttt{color.h}~\cite{vanRitbergen:1998pn}). After applying the
projector in \eq{projector} and contracting all Lorentz indices, the remaining scalar products are
rewritten in terms of the denominators and irreducible numerators of the corresponding family, so
that each diagram is expressed as a linear combination of scalar integrals of that family. Starting at two
loops, eikonal propagators can become linearly dependent. \texttt{Looping} uses the
multivariate partial-fractioning algorithm of \rcite{Pak:2011xt} to express each affected
integral as a linear combination of integrals with linearly independent propagators.

The resulting scalar integrals are
reduced to master integrals (MIs) using integration-by-parts (IBP)
identities~\cite{Chetyrkin:1981qh,Tkachov:1981wb}, solved with the Laporta algorithm~\cite{Laporta:2000dsw} as implemented in \texttt{FIRE}~7.1 combined with \texttt{LiteRed}~1.83~\cite{Lee:2012cn,
Lee:2013mka} for the identification of symmetries. The MIs of different families are then mapped onto a minimal set with \texttt{Looping}. Dimensional recurrence relations
\cite{Tarasov:1996br,Lee:2009dh,Lee:2010wea} among the remaining MIs were constructed
and checked not to produce further reductions. \tab{counting} summarizes the complexity of
the computation.

Our result passes several strong consistency checks. Individual diagrams depend on the gauge parameter $\xi$, but this dependence cancels in their sum up to three loops already after the IBP reduction, i.e.\ before the MIs are evaluated. The UV poles of $c_1^{\bare}$ agree exactly with the prediction from
\eq{logZexp}, using the three-loop anomalous dimensions collected in \app{anomalous}. The
terms proportional to $n_f$ and $n_f^2$ at two and three loops, respectively, reproduce the
\mbox{large-$\beta_0$} result of \msec{largeb0}.

\begin{table}[t]
\centering
\begin{tabular}{lccc}
\toprule
& 1 loop & 2 loops & 3 loops \\ \midrule
Feynman diagrams & $1$ & $11$ & $\sim 200$ \\
Scalar integrals & $2$ & $139$ & $\gtrsim 27000$ \\
Master integrals & $1$ & $5$ & $48$ \\
\bottomrule
\end{tabular}
\caption{Number of Feynman diagrams in a general covariant gauge, (non-zero) scalar integrals and MIs at each loop order. These numbers
depend on the computational setup and are
only meant to give an idea of the complexity of the calculation.}
\label{tab:counting}
\end{table}

Throughout this section, and in the definition of all MIs, we use the integration measure
\begin{equation}\label{eq:measure}
\int_{k_1\cdots k_l}\equiv\int\prod_{i=1}^{l}\frac{\rd^dk_i}{i\pi^{d/2}}\,.
\end{equation}
At one loop there is a single MI,
\begin{equation}\label{eq:MI1L}
M_0 = \int_k\frac{1}{[-(k-p)^2](v\cdot k)} = 2\,\Gamma(1-\eps)\,\Gamma(2\eps-1)\,,
\end{equation}
and the one-loop
coefficient in \eq{C1oneloop} reads $C_1^{(1)}=C_F(1-\eps)M_0/\eps$. Renormalizing
as described in \msec{RGE}, one finds
\begin{equation}\label{eq:c1oneloop}
c_1^{(1,0)} = -C_F\biggl(2+\frac{5\pi^2}{12}\biggr),\qquad c_1^{(1,1)}=-C_F\,,\qquad
c_1^{(1,2)} = -\frac{C_F}{2}\,.
\end{equation}
At this order $C_X^{(1,i)}=c_X^{(1,i)}$, and \eq{c11fromc1}
gives $c_{11}^{(1,0)}=C_F(\pi^2/6-4)$ and $c_{11}^{(1,i)}=2c_1^{(1,i)}$ for $i=1,2$.

\begin{figure}[t]
\centering
\includegraphics[width=0.31\textwidth]{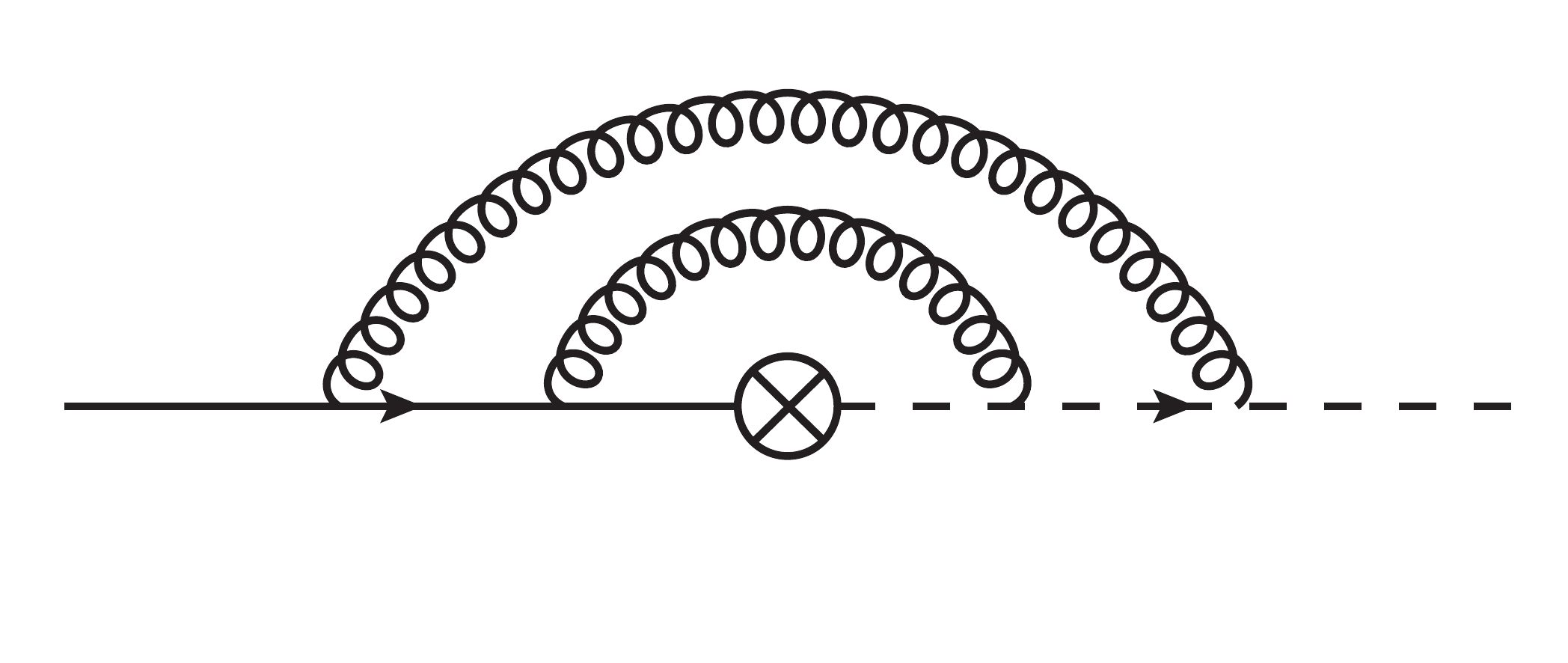}\hfill
\includegraphics[width=0.31\textwidth]{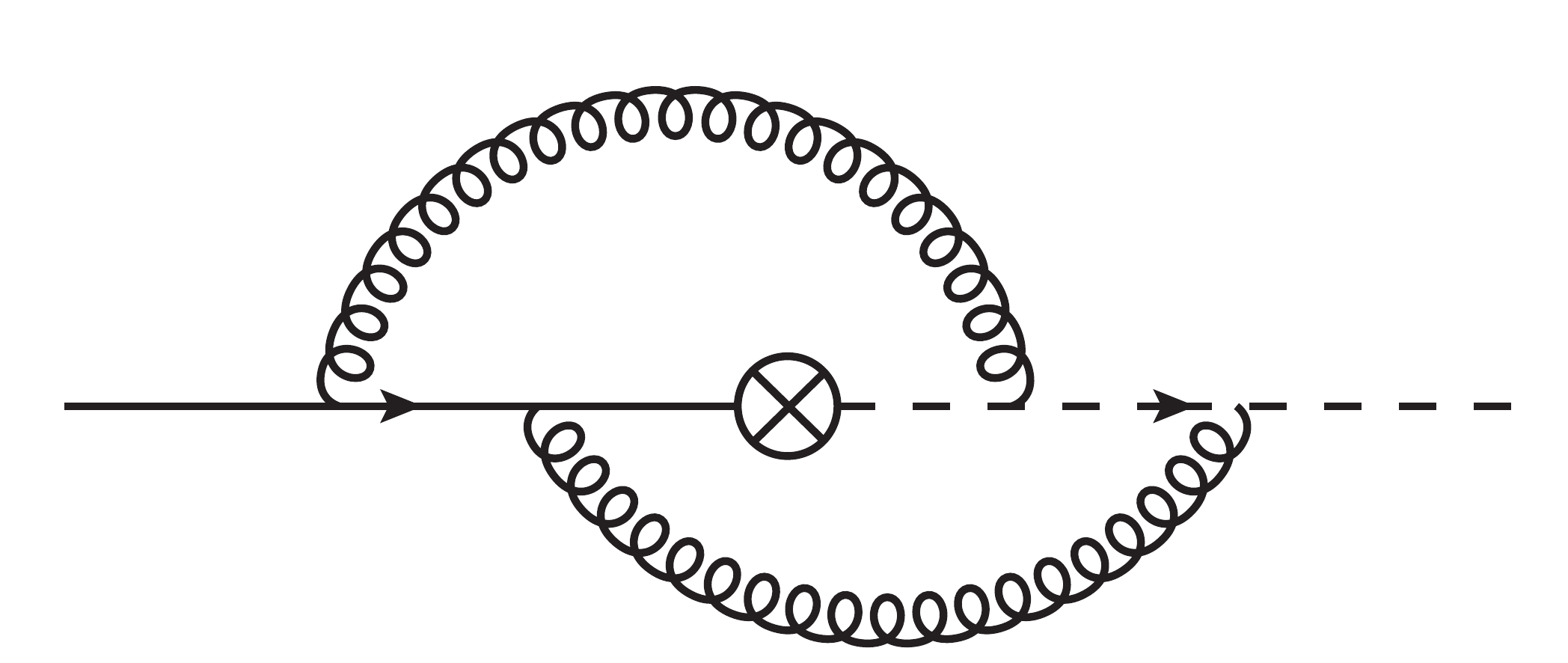}\hfill
\includegraphics[width=0.31\textwidth]{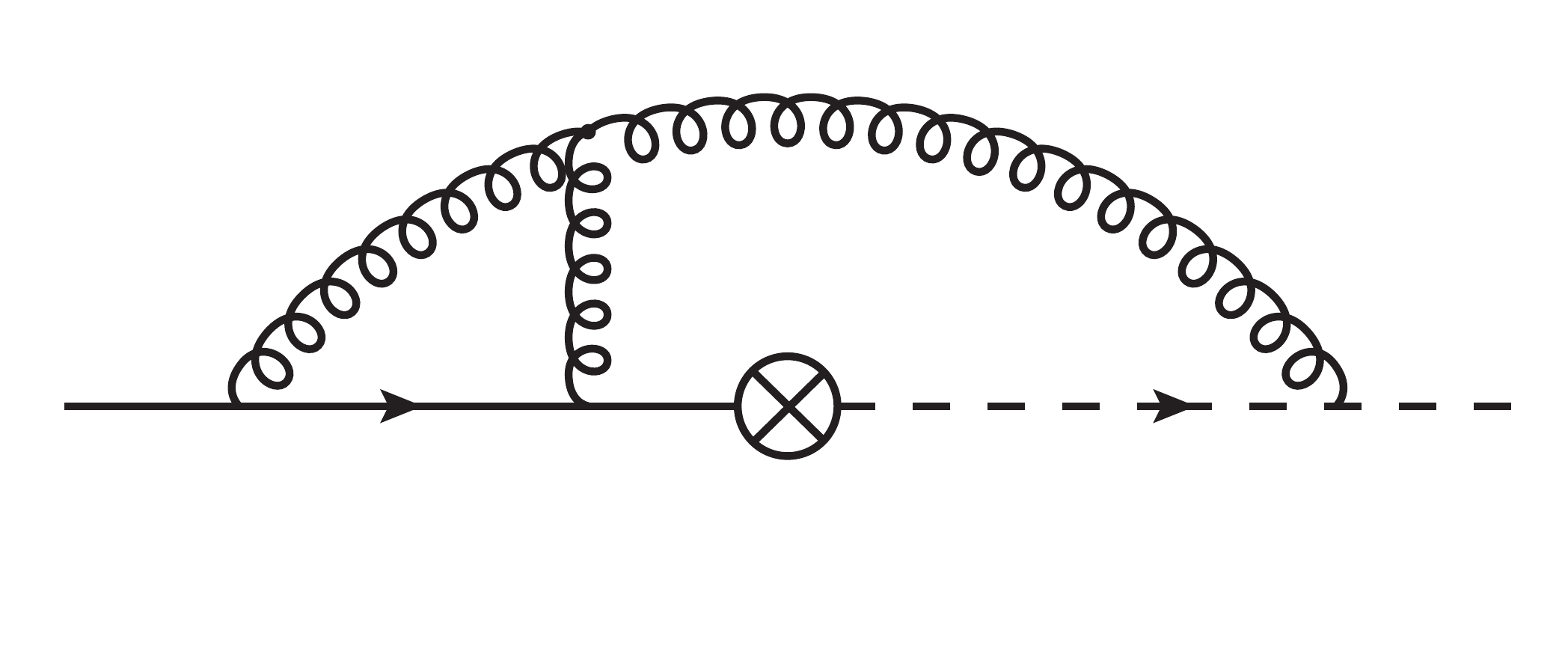}\\[0mm]
\includegraphics[width=0.31\textwidth]{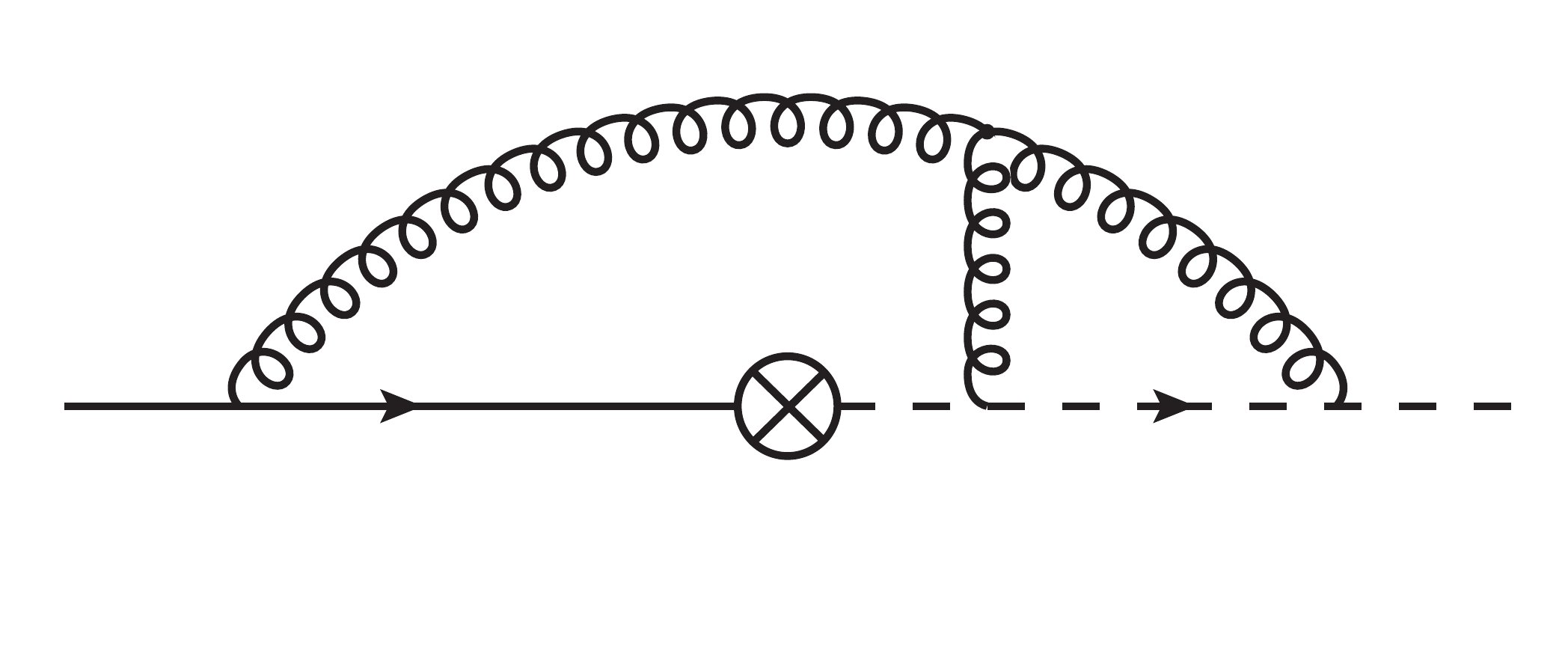}\hfill
\includegraphics[width=0.31\textwidth]{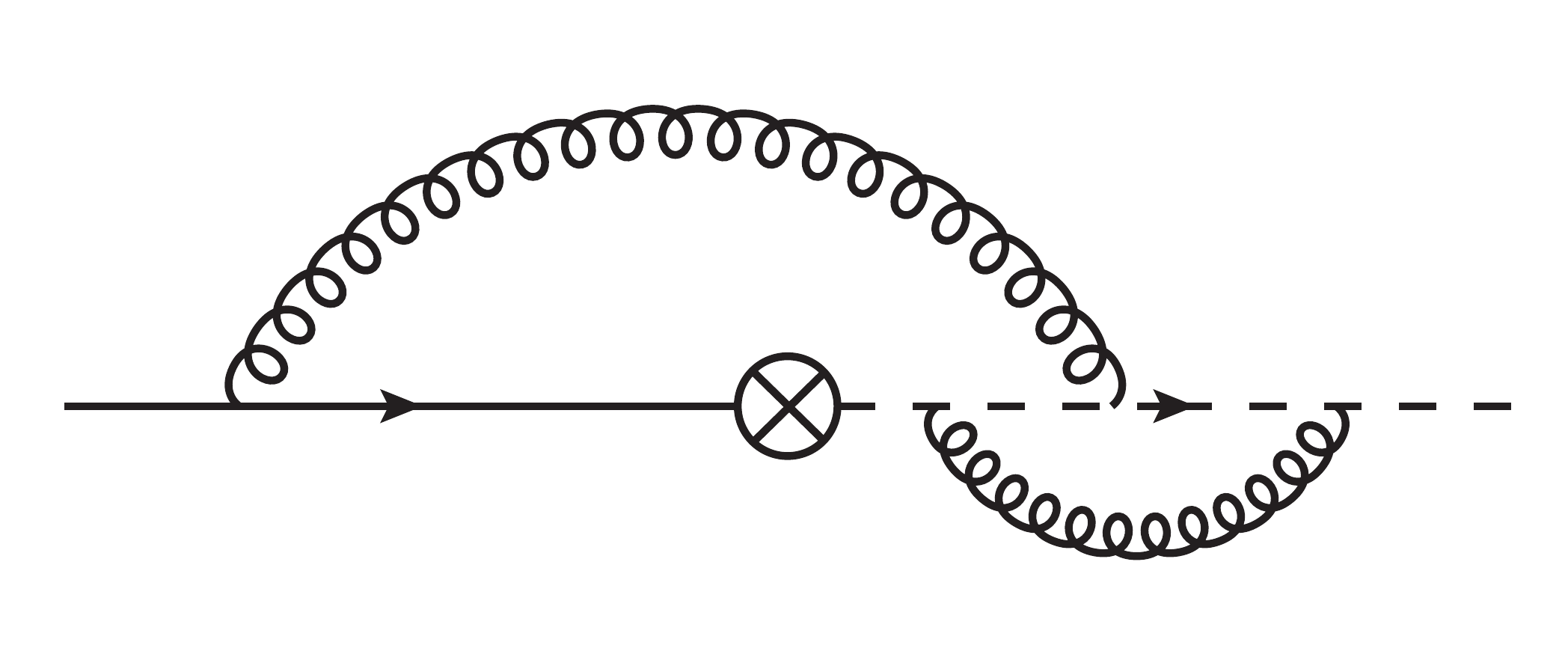}\hfill
\includegraphics[width=0.31\textwidth]{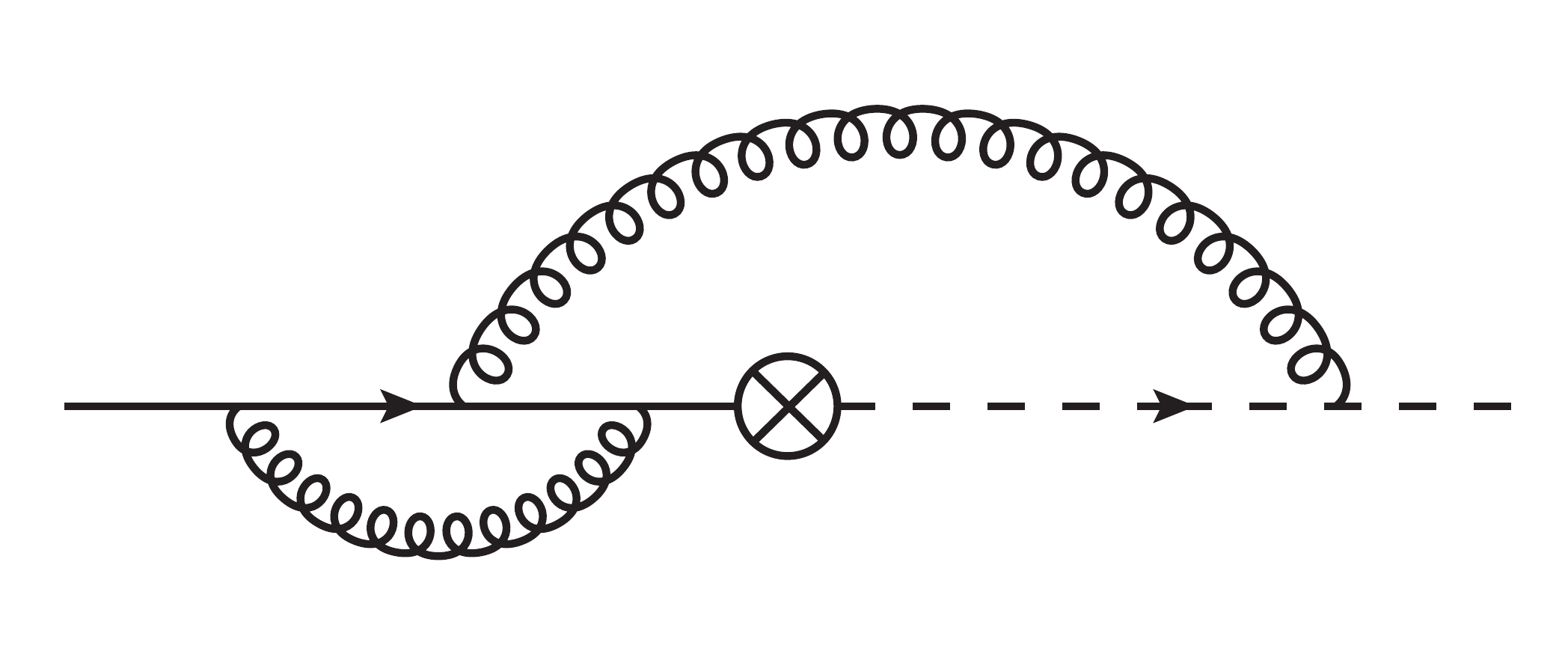}\\[0mm]
\includegraphics[width=0.31\textwidth]{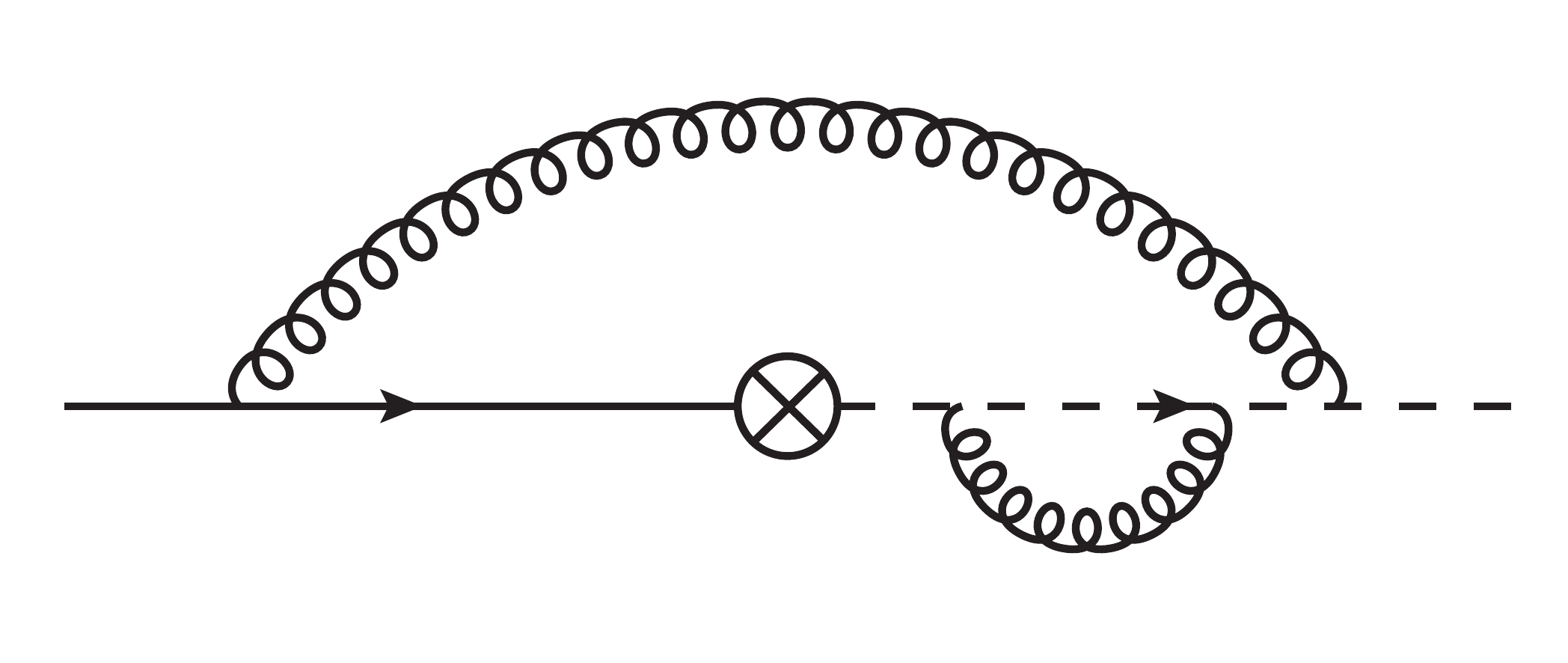}\hfill
\includegraphics[width=0.31\textwidth]{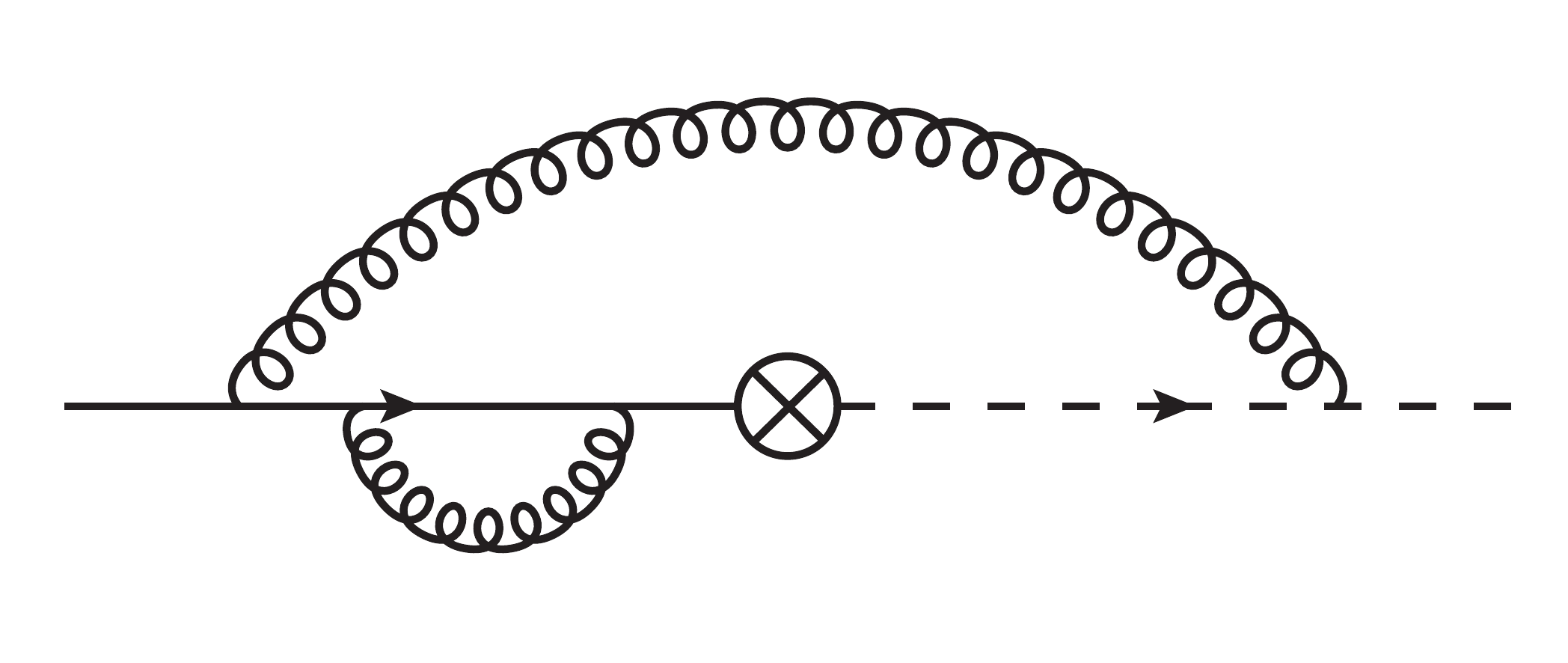}\hfill
\includegraphics[width=0.31\textwidth]{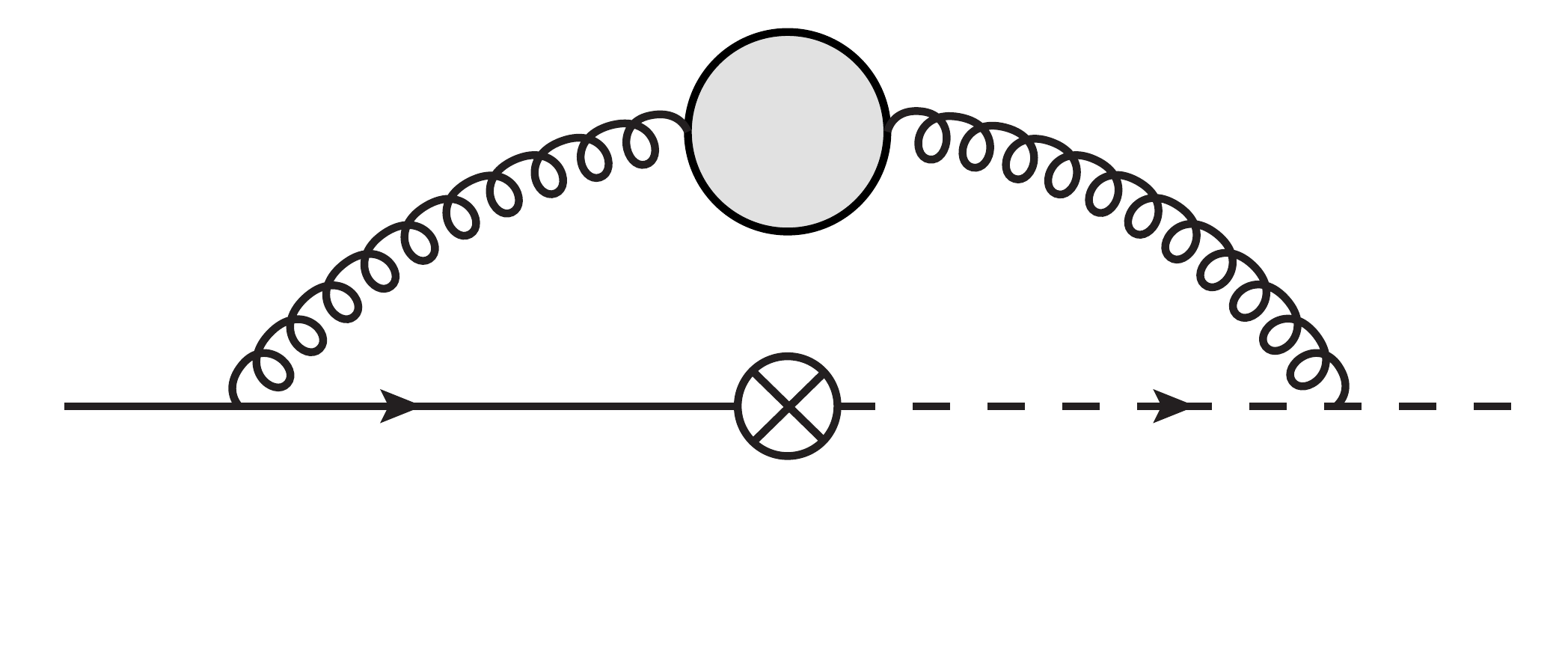}
\caption{Non-vanishing two-loop diagrams contributing to $C_1$ in a general covariant gauge.
Lines are as in \fig{diagrams1L}. The gray blob denotes the one-loop gluon self-energy.}
\label{fig:diagrams2L}
\end{figure}

\subsection{Two loops}\label{sec:2loop}

In order to validate our setup, we have recomputed $C_1$ at two loops. The non-vanishing
Feynman diagrams are shown in \fig{diagrams2L}. After the IBP reduction we find five MIs, four of which are products of Gamma functions,
\begin{align}\label{eq:MI2L}
M_1 &= \int_{k_1k_2}\frac{1}{[-(k_1-p)^2](-k_2^2)\,[v\cdot(k_1+k_2)]} =
2\,\Gamma^2(1-\eps)\,\Gamma(4\eps-3)\,,\\
M_2 &= \int_{k_1k_2}\frac{1}{[-(k_1-p)^2](v\cdot k_2)[v\cdot(k_1+k_2)][-(k_1+k_2-p)^2]} =
-\frac{\sec(2\pi\eps)}{2}\,M_0^2\,,\nn\\
M_3 &= \int_{k_1k_2}\frac{1}{(-k_1^2)(-k_2^2)[v\cdot(k_1+k_2)][-(k_1+k_2-p)^2]} =
\frac{2\,\Gamma^2(1-\eps)}{2\eps-1}\,
\frac{\Gamma(1-4\eps)\Gamma(\eps)\Gamma(4\eps)}{\Gamma(2-3\eps)}\,,\nn\\
M_4 &= \int_{k_1k_2}\frac{1}{[-(k_1-p)^2](v\cdot k_1)(-k_2^2)[v\cdot(k_2+p)]} =
M_0^2\,.\nn
\end{align}
The remaining MI,
\begin{equation}\label{eq:M5def}
M_5 = \int_{k_1k_2}\frac{1}{(-k_1^2)(v\cdot k_2)(-k_2^2)[v\cdot(k_1+k_2)][-(k_1+k_2-p)^2]}\,,
\end{equation}
is the only non-trivial one. We have computed it through a one-fold MB
representation, which yields a closed form in terms of ${}_3F_2$ and ${}_4F_3$ functions of unit
argument, given in \eq{M5}. All five MIs have been verified numerically through $\Ord(\eps^7)$ against
\texttt{AMFlow}~2.0 evaluations with 100 significant digits, with
\texttt{Kira}~3~\cite{Maierhofer:2017gsa,Klappert:2020nbg,Lange:2025fba} as IBP reducer. In terms of these MIs, the bare two-loop coefficient defined in \eq{C1bare} reads
\begin{align}\label{eq:C1bare2L}
C_1^{(2)}(\eps) ={}& \frac{1-\eps}{\eps}\biggl\{C_F^2\biggl[\frac{1-4\eps}{1-2\eps}\,M_5
+\frac{1-\eps}{\eps}\,(M_2+M_4)-\frac{2-\eps+2\eps^2}{2\eps}\,M_3\\
&+\frac{(3-4\eps)(2-13\eps+24\eps^2-16\eps^3+16\eps^4)}{\eps^2(1-2\eps)(1-3\eps)}\,M_1\biggr]\nn\\
&+C_FC_A\biggl[-\frac{1-4\eps}{4(1-2\eps)}\,M_5-\frac{1-\eps}{2\eps}\,M_2
+\frac{3+14\eps-4\eps^2-4\eps^3}{4\eps(3-2\eps)}\,M_3\nn\\
&+\frac{(3-4\eps)(1-8\eps+16\eps^2-8\eps^4)}{2\eps^2(1-2\eps)(1-3\eps)}\,M_1\biggr]
-C_FT_Fn_f\,\frac{2(1-\eps)}{3-2\eps}\,M_3\biggr\}\,,\nn
\end{align}
in full agreement with
\rcite{delRio:2023pse}, as can be seen from its $\eps$ expansion in \eq{C1bare2Lexp}, and with the two-loop heavy-light Sudakov form factor of \rcite{Ji:2023pba}. The computation of \rcite{delRio:2023pse} was performed in the Feynman gauge and required two non-trivial MIs, compared to a single one, $M_5$, in our basis (see \app{MIs2L}). In contrast, we keep the full dependence on the gauge parameter, whose cancellation provides an additional check that, to our knowledge, had not been performed before.

The non-logarithmic two-loop coefficients of $c_1$ and $C_{11}$ read
\begin{align}\label{eq:c1twoloop}
c_1^{(2,0)} &= C_F^2\biggl(10\pi^2-\frac{2\pi^4}{3}-10-15\zeta_3\biggr)
+C_FT_Fn_f\biggl(\frac{656}{81}+\frac{113\pi^2}{54}+\frac{2}{9}\zeta_3\biggr)
\\&\quad+C_FC_A\biggl(\frac{241}{18}\zeta_3-\frac{1942}{81}-\frac{1759\pi^2}{216}+\frac{53\pi^4}{120}\biggr),\nn\\
C_{11}^{(2,0)} &= C_F^2\biggl(\frac{58\pi^2}{3}-\frac{95\pi^4}{72}-12-30\zeta_3\biggr)
+C_FT_Fn_f\biggl(\frac{1312}{81}+\frac{17\pi^2}{27}+\frac49\zeta_3\biggr)\nn\\
&\quad+C_FC_A\biggl(\frac{241}{9}\zeta_3-\frac{3884}{81}-\frac{559\pi^2}{108}+\frac{11\pi^4}{20}\biggr),\nn
\end{align}
and all logarithmic coefficients follow from \eqs{C1rec}{gammaC1}.

\subsection{Three loops}\label{sec:3loop}

At three loops, after the IBP reduction we are left with 48 MIs, listed in \app{MIs3L}. They have been computed with the strategies summarized in \tab{MI3Lalt}. Twenty MIs are known in closed form to all orders in $\eps$. Nineteen of them are evaluated by
direct integration over Feynman parameters: 16 are products of Gamma functions, and three are
expressed in terms of ${}_3F_2$ functions of unit argument, whose $\eps$ expansions are
obtained with \texttt{HypExp}~\cite{Huber:2005yg,Huber:2007dx}. The remaining one, which also
appears in the three-loop bHQET jet function~\cite{Clavero:2024yav}, coincides with an integral computed to all orders in \rcite{Grozin:2000jv}.
The $\eps$ expansion of another MI shared with the bHQET jet function was obtained analytically in \rcite{Grozin:2001fw} and extended to higher orders in \rcite{Clavero:2024yav} by trading it for a finite
integral~\cite{vonManteuffel:2014qoa}, which was then integrated with
\texttt{HyperInt}~\cite{Panzer:2014caa}.
All these results have been verified against high-precision
numerical evaluations obtained with \texttt{AMFlow}.

The remaining MIs were evaluated numerically with
up to 200 significant digits using \texttt{AMFlow}, and their $\eps$
expansions were reconstructed analytically with the PSLQ algorithm~\cite{Ferguson:1999},
fitting each coefficient to a basis of products of zeta values up to the maximal
transcendental weight at the corresponding order in $\eps$. A fit was accepted only when the integer relation found by PSLQ remained unchanged as the number of digits used was increased.

Inserting the MIs into the IBP-reduced amplitude we obtain the bare coefficient
$C_1^{(3)}(\eps)$. After coupling renormalization, all UV poles of $c_1^{\bare}$ agree exactly with the
prediction of \eq{logZexp}. Since the single pole determines the non-cusp anomalous
dimension, our computation provides the first direct determination of $\gC^{(2)}$, which
was previously known only through the relation in \eq{gammaC1} that follows from the
consistency of the factorization theorem~\cite{delRio:2023pse,Liu:2023onm}. The agreement thus confirms this relation, and
the factorization theorem itself, at three loops.

The non-logarithmic three-loop coefficient of the logarithm of $C_1$ reads
{\allowdisplaybreaks
\begin{align}\label{eq:c1threeloop}
c_1^{(3,0)} ={}& C_F^3\biggl(\frac{16}{3}-\frac{674}{3}\zeta_3-8\zeta_3^2+\frac{422}{3}\zeta_5
-\frac{419\pi^2}{12}+\frac{94\pi^2}{9}\zeta_3-\frac{764\pi^4}{135}+\frac{1570\pi^6}{1701}\biggr)\\
&+C_F^2C_A\biggl(-\frac{21443}{81}-\frac{10043}{27}\zeta_3+\frac{76}{3}\zeta_3^2+\frac{413}{9}\zeta_5
+\frac{286069\pi^2}{972}\nn\\
&\qquad\qquad-\frac{3875\pi^2}{27}\zeta_3+\frac{4399\pi^4}{1215}-\frac{4972\pi^6}{8505}\biggr)\nn\\
&+C_F^2T_Fn_f\biggl(\frac{181285}{972}+\frac{21524}{81}\zeta_3-\frac{968}{9}\zeta_5
-\frac{81929\pi^2}{972}+\frac{940\pi^2}{27}\zeta_3-\frac{1094\pi^4}{1215}\biggr)\nn\\
&+C_FC_A^2\biggl(-\frac{13694791}{52488}+\frac{86371}{243}\zeta_3-\frac{166}{9}\zeta_3^2
+\frac{236}{9}\zeta_5-\frac{2906249\pi^2}{17496}\nn\\
&\qquad\qquad+\frac{949\pi^2}{18}\zeta_3-\frac{12731\pi^4}{9720}-\frac{3809\pi^6}{20412}\biggr)\nn\\
&+C_FC_AT_Fn_f\biggl(\frac{1821715}{13122}-\frac{12170}{81}\zeta_3-8\zeta_5
+\frac{396085\pi^2}{4374}-10\pi^2\zeta_3+\frac{9779\pi^4}{2430}\biggr)\nn\\*
&-C_FT_F^2n_f^2\biggl(\frac{107168}{6561}+\frac{688}{243}\zeta_3+\frac{2348\pi^2}{243}
+\frac{1354\pi^4}{1215}\biggr).\nn
\end{align}}%
The main
result of this work, the non-logarithmic three-loop coefficient of $C_{11}$, is
{\allowdisplaybreaks
\begin{align}C^{(3,0)}_{11} ={}&
C_F^3\biggl(80-\frac{988}{3}\zeta_3-16\zeta_3^2+\frac{844}{3}\zeta_5-\frac{911\pi^2}{6}
+\frac{143\pi^2}{9}\zeta_3-\frac{731\pi^4}{270}+\frac{44213\pi^6}{27216}\biggr)\nn\\
&+C_F^2C_A\biggl(-\frac{27350}{81}-\frac{22978}{27}\zeta_3+\frac{152}{3}\zeta_3^2
+\frac{826}{9}\zeta_5+\frac{299375\pi^2}{486}\nn\\
&\qquad\qquad-\frac{10507\pi^2}{54}\zeta_3-\frac{25141\pi^4}{1944}-\frac{14663\pi^6}{13608}\biggr)\nn\\
&+C_F^2T_Fn_f\biggl(\frac{149797}{486}+\frac{42904}{81}\zeta_3-\frac{1936}{9}\zeta_5
-\frac{95287\pi^2}{486}+\frac{1450\pi^2}{27}\zeta_3+\frac{10999\pi^4}{2430}\biggr)\nn\\
&+C_FC_A^2\biggl(-\frac{13694791}{26244}+\frac{172742}{243}\zeta_3-\frac{332}{9}\zeta_3^2
+\frac{472}{9}\zeta_5-\frac{1321295\pi^2}{8748}\nn\\
&\qquad\qquad+\frac{289\pi^2}{9}\zeta_3+\frac{39379\pi^4}{4860}-\frac{6571\pi^6}{51030}\biggr)\nn\\
&+C_FC_AT_Fn_f\biggl(\frac{1821715}{6561}-\frac{24340}{81}\zeta_3-16\zeta_5
+\frac{154759\pi^2}{2187}-\frac{28\pi^2}{3}\zeta_3-\frac{2281\pi^4}{1215}\biggr)\nn\\
&-C_FT_F^2n_f^2\biggl(\frac{214336}{6561}+\frac{1376}{243}\zeta_3+\frac{1192\pi^2}{243}
+\frac{188\pi^4}{1215}\biggr).\label{eq:C11threeloop}
\end{align}}%
The logarithmic terms $C_{11}^{(3,k\ge1)}$ and $c_{11}^{(3,k\ge1)}$ follow from \eqs{C1rec}{c1rec},
respectively, with the replacements indicated above. Numerical values of the non-logarithmic coefficients for QCD are given
in \tab{numbers}.

\begin{table}[t]
\centering
\begin{tabular}{cc|rrrr}
\toprule
$l$ & $k$ & $c_1^{(l,0)}$ & $C_1^{(l,0)}$ & $c_{11}^{(l,0)}$ & $C_{11}^{(l,0)}$\\
\midrule
1 & 0 & $-8.14978$ & $-8.14978$ & $-3.14009$ & $-3.14009$\\ \midrule
2 & 0 & $-170.749$ & $-137.540$ & $-32.7278$ & $-27.7977$\\
& 1 & $19.3460$ & $19.3460$ & $15.2973$ & $15.2973$\\ \midrule
3 & 0 & $-11937.4$ & $-10636.1$ & $-53.0121$ & $44.5958$\\
& 1 & $2134.35$ & $1976.68$ & $537.211$ & $489.176$\\
& 2 & $-74.5520$ & $-74.5520$ & $-34.3204$ & $-34.3204$\\
\bottomrule
\end{tabular}
\caption{Coefficients of $n_f^k$ in the non-logarithmic terms of $c_1$, $C_1$, $c_{11}$ and
$C_{11}$ for QCD ($C_F=4/3$, $C_A=3$, $T_F=1/2$), as a function of the number of light flavors.}
\label{tab:numbers}
\end{table}

\section{The large-\texorpdfstring{$\boldsymbol{\beta_0}$}{beta0} limit}\label{sec:largeb0}

The \mbox{large-$\beta_0$} limit~\cite{Beneke:1994qe,Ball:1995ni,Beneke:1998ui} provides
all-order information on the perturbative series: it predicts exactly the terms of the
form $C_F\,\as^{n+1}n_f^n$, which are then promoted to $\beta_0^n$ by naive
non-abelianization, $n_f\to-3\beta_0/(4T_F)$, and determines the structure of renormalons. For $C_1$, the
corresponding bubble-chain computation was carried out in \rcite{Liu:2023onm}. We adapt the formalism of \rcites{Gracia:2021nut,Clavero:2024yav} to the present case, where all necessary steps
are described in detail, and extend the analysis of
\rcite{Liu:2023onm} to the renormalization factor, the renormalons of $C_{11}$ and the
convergence of the perturbative series.

In the \mbox{large-$\beta_0$} limit, the only diagram contributing to $C_1$ is the one-loop
vertex correction of \fig{diagrams1L-b} with an arbitrary number of fermion-bubble insertions
in the gluon propagator. With $n$ insertions, the gluon propagator is raised to a
non-integer power, $1/(-\ell^2)\to1/(-\ell^2)^{1+u}$ with $u=n\eps$. The corresponding
one-loop integral can be reduced with IBP relations to a single MI, which is easily computed in closed form. Factoring out the coupling and the kinematic factor $[v^2/(2\vp)^2]^{u+\eps}$, analogous to
\eq{C1bare} and as in \rcite{Gracia:2021nut}, we obtain
\begin{equation}\label{eq:bfun}
b(\eps,u) = -\frac{2\pi C_F\,(1-\eps)\,\Gamma(1-u-\eps)}
{(u+\eps)\sin[2\pi(u+\eps)]\,\Gamma(2-u-2\eps)}\,,
\end{equation}
in agreement with \rcite{Liu:2023onm}. Note that \eq{bfun} reduces to \eq{C1oneloop} for $u=0$. Following \rcite{Gracia:2021nut}, all-order results in the
\mbox{large-$\beta_0$} limit are expressed in terms of the function
\begin{align}\label{eq:Gfun}
G_{C_1}(\eps,u) &= -\frac{2\pi C_F\,e^{\eps\gamma_E}\,u\,(1-\eps)\,\Gamma(1-u)}
{\sin(2\pi u)\,\Gamma(2-u-\eps)}\,D(\eps)^{\frac{u}{\eps}-1}\,,\\
D(\eps) &= \frac{6\,e^{\eps\gamma_E}\,\Gamma^2(2-\eps)\,\Gamma(1+\eps)}{\Gamma(4-2\eps)}\,,\nn
\end{align}
where $D(\eps)$ arises from the fermion bubble. The function $G_{C_1}$ is related
to \eq{bfun} through $G_{C_1}(\eps,u)=u^2\,b(\eps,u-\eps)\,e^{\eps\gamma_E}D(\eps)^{u/\eps-1}$. Since $D(\eps)=1+5\eps/3+\Ord(\eps^2)$, one has
\begin{equation}\label{eq:G0u}
G_{C_1}(0,u) = \frac{2\pi C_F\, u\, e^{\frac{5u}{3}}}{(u-1)\sin(2\pi u)}\,.
\end{equation}
For $C_{11}$, the factor $[v^2]^{u}=e^{\mp i\pi u}$ combines with its complex conjugate
into $2\cos(\pi u)$, such that
\begin{equation}\label{eq:G11fun}
G_{C_{11}}(\eps,u) = 2\cos(\pi u)\,G_{C_1}(\eps,u)\,,\qquad
G_{C_{11}}(0,u) = \frac{2\pi C_F\, u\, e^{\frac{5u}{3}}}{(u-1)\sin(\pi u)}\,.
\end{equation}
In the following, we define $\beta\equiv\beta_0\,a_s$.
The anomalous dimensions in the \mbox{large-$\beta_0$} limit are obtained from the behavior of
$G_{C_1}$ around $u=0$~\cite{Gracia:2021nut}. The cusp anomalous dimension,
\mbox{$\Gc(\beta)=-4\beta\,G_{C_1}(-\beta,0)/\beta_0$}, reproduces the closed form derived in
\rcite{Scimemi:2016ffw}, as expected from its universality. For the non-cusp
anomalous dimension of $C_1$ we find, in agreement with \rcite{Liu:2023onm},
\begin{equation}\label{eq:gammalb0}
\gC(\beta) = \frac{2}{\beta_0}\biggl\{\beta\,\frac{\rd G_{C_1}(-\beta,u)}{\rd u}\bigg|_{u=0}
+\int_0^1\!\frac{\rd x}{1-x}\,\bigl[G_{C_1}(-\beta x,0)-G_{C_1}(-\beta,0)\bigr]\biggr\},
\end{equation}
whose expansion in $\beta$ reproduces the $n_f$ and $n_f^2$ terms of $\gC^{(1)}$ and $\gC^{(2)}$ in
\app{anomalous}. The expansion of $\gC(\beta)$ in $\beta$ has radius of convergence $|\beta|=1$, set by a branch point at $\beta=1$. In contrast, the expansion of $\Gc(\beta)$ converges for $|\beta|<5/2$,
its nearest singularity being a pole at $\beta=-5/2$.
For physical values, $\beta\simeq0.2$, a few terms suffice, while the convergence becomes
slow as $\beta$ approaches the boundary, as shown in \fig{lb0conv-a} for $\beta=0.9$.

\begin{figure}[t]
\centering
\includegraphics[width=\textwidth]{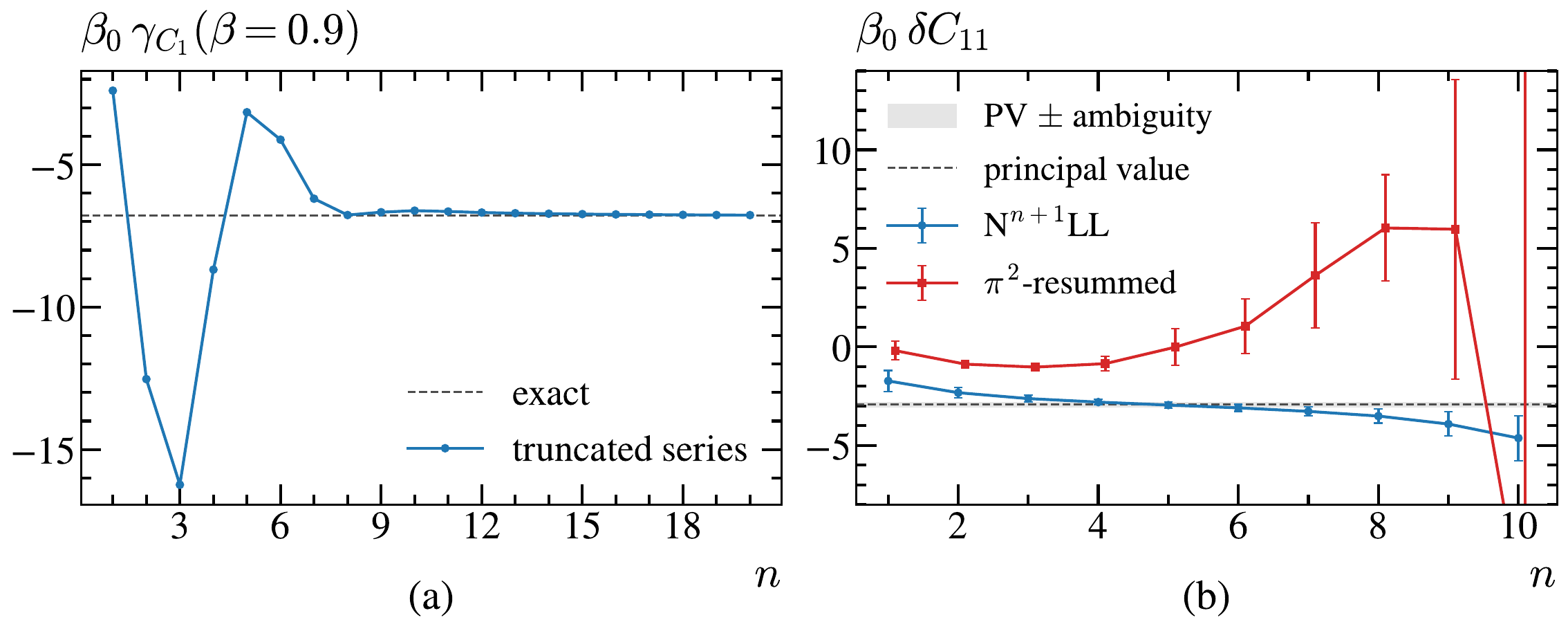}
\caption{Large-$\beta_0$ limit. (a) Partial sums of the expansion of the non-cusp
anomalous dimension of $C_1$ in powers of $\beta$, truncated at $\beta^n$, compared to the
exact result of \eq{gammalb0} (dashed), for $\beta=0.9$ and $C_F=4/3$. (b) Perturbative series for the $\Ord(1/\beta_0)$ correction to $C_{11}$, $\beta_0\,\delta C_{11}$,
for \mbox{$\LQCD=0.4\,$GeV}, \mbox{$2\vp=10\,$GeV} and \mbox{$\mu=20\,$GeV}. Blue: $n$-loop matching at $\mu_0$
plus N$^{n+1}$LL evolution, with $\mu_0=\xi\,2\vp$ and error bars from the variation $1/2\le\xi\le2$. Red:
$\pi^2$-resummed series, with $C_1$ matched at $\mu_0=i\xi\,2\vp$ and error bars from the same variation. The
dashed line and gray band show the PV Borel sum and the ambiguity of \eq{amb}, $\beta_0\,\Delta C_{11}\simeq0.13$, hardly visible on this scale.}
\label{fig:lb0conv}\panels{fig:lb0conv}
\end{figure}

Similarly, at
$\Ord(1/\beta_0)$ the renormalization factor takes the form
$Z_{C_1}=1+\delta Z_{\rm nc}+\delta Z_{\rm c}\,\Lmu$, with
\begin{align}\label{eq:Zlb0}
\beta_0\,\delta Z_{\rm c} &= \int_{-\beta}^0\!\rd h\,\frac{G_{C_1}(h,0)}{\eps-h}\,,\\
\beta_0\,\delta Z_{\rm nc} &= \int_{-\beta}^0\!\rd h\,\biggl\{\frac{1}{\eps-h}
\frac{\rd G_{C_1}(h,u)}{\rd u}\bigg|_{u=0}\!+\frac{1}{h\eps}\log\biggl(1+\frac{h}{\beta}\biggr)
\biggl[G_{C_1}(0,0)-\frac{\eps\,G_{C_1}(h,0)}{\eps-h}\biggr]\biggr\}.\nn
\end{align}
These closed forms are obtained by summing the series of poles given in
\rcite{Gracia:2021nut}. They agree with \eq{logZ} evaluated in the \mbox{large-$\beta_0$} limit, and their poles reproduce the $n_f^{l-1}$ terms of our
$l$-loop computation for $l\le3$. The finite part of $C_{11}$ at $\mu=2\vp$ can be written as
\begin{align}\label{eq:C11lb0}
\beta_0\,\delta C_{11} ={}& \int_0^\infty\!\frac{\rd u}{u^2}\,e^{-\frac{u}{\beta}}\biggl[
G_{C_{11}}(0,u)-G_{C_{11}}(0,0)-u\,\frac{\rd G_{C_{11}}(0,\tau)}{\rd\tau}\bigg|_{\tau=0}\biggr]
\\
&+\int_{-\beta}^0\!\frac{\rd\eps}{\eps}\biggl\{\frac{\rd}{\rd u}\bigl[G_{C_{11}}(\eps,u)
-G_{C_{11}}(0,u)\bigr]_{u=0}
\nn\\&\qquad-\frac{1}{\eps}\log\biggl(1+\frac{\eps}{\beta}\biggr)
\biggl[G_{C_{11}}(\eps,0)-G_{C_{11}}(0,0)-\eps\,\frac{\rd G_{C_{11}}(\tau,0)}{\rd\tau}
\bigg|_{\tau=0}\biggr]\biggr\},\nn
\end{align}
where $C_{11}=1+\delta C_{11}+\Ord(1/\beta_0^2)$ and $\beta=\beta(2\vp)$. The first line is an inverse Borel transform in the variable $u$, the subtractions rendering the integrand finite at $u=0$, while the expansion of the second line in $\beta$ converges. The
analogous expression for $C_1$ at the same scale is obtained by replacing
$G_{C_{11}}(\eps,u)\to e^{\mp i\pi u}\,G_{C_1}(\eps,u)$, where the phase arises from the
factor $[v^2]^u$ and generates the imaginary part. The dependence on $\mu$ is fixed by the RG equation with the anomalous
dimensions given above. Expanding $\delta C_{11}$ and $\delta C_1$ in $\beta$, we reproduce the
$C_FT_Fn_f$ and $C_FT_F^2n_f^2$ terms of our two- and three-loop results,
Eqs.~\eqref{eq:c1twoloop}, \eqref{eq:c1threeloop} and \eqref{eq:C11threeloop}.

\begin{table}[t]
\centering
\begin{tabular}{crrrr}
\toprule
$l$ & $2c_1^{(l,0)}$ & $\pi^2$ terms & $c_{11}^{(l,0)}$ & Cancellation \\
\midrule
1 & $-12.22$ & $9.870$ & $-2.355$ & $81\%$\\
2 & $-43.53$ & $26.32$ & $-17.21$ & $60\%$\\
3 & $-251.6$ & $193.7$ & $-57.92$ & $77\%$\\
4 & $-1416$ & $1195$ & $-220.7$ & $84\%$\\
5 & $-1.383\times10^{4}$ & $1.271\times10^{4}$ & $-1123$ & $92\%$\\
6 & $-1.254\times10^{5}$ & $1.186\times10^{5}$ & $-6800$ & $95\%$\\
7 & $-1.754\times10^{6}$ & $1.705\times10^{6}$ & $-4.857\times10^{4}$ & $97\%$\\
8 & $-2.186\times10^{7}$ & $2.147\times10^{7}$ & $-3.909\times10^{5}$ & $98\%$\\
9 & $-4.003\times10^{8}$ & $3.968\times10^{8}$ & $-3.568\times10^{6}$ & $99\%$\\
10 & $-6.374\times10^{9}$ & $6.338\times10^{9}$ & $-3.580\times10^{7}$ & $99\%$\\
\bottomrule
\end{tabular}
\caption{Decomposition of $c_{11}^{(l,0)}$ in the \mbox{large-$\beta_0$} limit as in \tab{pi2}, in
units of $C_F\beta_0^{\,l-1}$. The last column gives $1-|c_{11}^{(l,0)}/2c_1^{(l,0)}|$.}
\label{tab:pi2lb0}
\end{table}

The large-order behavior of the perturbative series is determined by the singularities of
the Borel integrand in \eq{C11lb0} on the positive real axis. For $C_1$, the integrand has a
double pole at $u=1$ and simple poles at all other positive half-integer and
integer values of $u$, see \eq{G0u}. Close to $u=1/2$, the integrand behaves as
$4e^{5/6}C_F\,[v^2]^{1/2}e^{-u/\beta}/(u-\tfrac12)$. With the ambiguity defined as the difference between the integrals along contours
slightly above and below the real axis divided by $2\pi i$, we find
\begin{equation}
\beta_0\,\Delta C_1=4e^{5/6}C_F\,[v^2]^{1/2}\,\frac{\LQCD}{2\vp}
+\Ord\Biggl[\frac{\LQCD^2}{(2\vp)^2}\Biggr],
\end{equation}
where $\LQCD$ is defined through ${\beta(\mu)=1/[2\log(\mu/\LQCD)]}$.
For a space-like Wilson line, $[v^2]^{1/2}=\pm i$, and hence the leading renormalon of
$C_1$ only affects its imaginary part.
This is in agreement with \rcite{Liu:2023onm}, where the linear infrared renormalon of $C_1$ (called there the heavy-light Sudakov kernel) was identified and related to the slow convergence of
the imaginary parts observed in lattice extractions of the CS kernel from quasi wave
functions. In $C_{11}$, on the other hand, the factor $2\cos(\pi u)$ relating
$G_{C_{11}}(0,u)$ to $G_{C_1}(0,u)$ exactly cancels the $u=1/2$ pole, as well as all poles
at half-integer $u$. The leading renormalon of $C_{11}$ is therefore the double pole at
$u=1$, corresponding to a quadratic ambiguity. Close to $u=1$ the integrand behaves as
$-2C_F\,e^{5u/3}/[u\,(u-1)^2]$, and
the ambiguity reads
\begin{equation}\label{eq:amb}
\beta_0\,\Delta C_{11} = \frac{4\,e^{5/3}C_F}{3}\,\frac{\LQCD^2}{(2\vp)^2}\,
\biggl|1+3\log\biggl(\frac{\LQCD}{2\vp}\biggr)\biggr|
+\Ord\Biggl[\frac{\LQCD^4}{(2\vp)^4}\Biggr],
\end{equation}
where we have dropped the overall sign, since the ambiguity is usually associated with the highest
precision that can be attained by truncating the series. This quadratic ambiguity is consistent with the
expected size of power corrections to the factorization theorem in
\eq{factorization}~\cite{Rodini:2022wic,Liu:2023onm}.

In \fig{lb0conv-b} we compare the RG-improved perturbative series for $C_{11}$ in the
\mbox{large-$\beta_0$} limit with its Borel sum, defined through the principal value (PV)
prescription, for \mbox{$\LQCD=0.4\,$GeV}, \mbox{$2\vp=10\,$GeV} and \mbox{$\mu=20\,$GeV}. At order $n$ we
include the $n$-loop matching at $\mu_0=\xi\,2\vp$ and N$^{n+1}$LL evolution to $\mu$, which
in the \mbox{large-$\beta_0$} limit can be computed in closed form, and estimate uncertainties
varying $1/2\le\xi\le2$. The series approaches the PV result up to
$n\simeq5$ and diverges afterwards, as expected from the $u=1$ renormalon. The minimal term is of the
size of the ambiguity in \eq{amb}, shown as a gray band.

For time-like processes such as Drell-Yan or Higgs production, the $\pi^2$ terms generated
by the analytic continuation of the hard function are large and spoil the convergence, which
motivated their resummation by choosing an imaginary matching scale~\cite{Ahrens:2008qu}.
In our case, as discussed in \msec{pi2}, the $\pi^2$ terms largely cancel against the
non-logarithmic coefficients of $c_1$, which suggests that their resummation is not
beneficial. This is even more evident in the \mbox{large-$\beta_0$} limit, see \tab{pi2lb0}, where
we extend \tab{pi2} to ten loops: the cancellation grows with the order, reaching $99\%$ at
ten loops, since the factorially growing contribution of the $u=1/2$ renormalon is present
in $c_1$ but absent in $c_{11}$. In our context, $\pi^2$-resummation amounts to evaluating $C_1$ at
$\mu_0=\pm i\,\xi\,(2\vp)$, such that $\Lmu$ becomes real, evolving it with the
complex-valued coupling $\as(\mu_0)$ to the real scale $\mu$, and taking the modulus
squared. The result of this procedure in the \mbox{large-$\beta_0$} limit is shown in red in
\fig{lb0conv-b}. Although the first terms are less dependent on $\xi$, the series does
not approach the PV result: it stabilizes at a different value, and starts diverging
already at $n\simeq5$, with larger uncertainties than the standard approach. We conclude that $\pi^2$-resummation does not improve the behavior of
the perturbative series for $C_{11}$, and we do not use it in our phenomenological
analysis.

\section{Secondary massive quarks}\label{sec:massive}

Lattice simulations of qTMDs are increasingly performed with dynamical charm quarks, and
the hard scale $2\vp$ can be comparable to the charm mass. In this section we compute
the $\Ord(\as^2)$ corrections to $C_1$ and $C_{11}$ from a secondary quark with mass
$m$, i.e.\ a massive quark-antiquark bubble inserted in the one-loop gluon propagator.
We consider the case in which this quark is an active flavor in both QCD and SCET. The SCET
matrix elements are then no longer scaleless, and $C_1$ is given by the ratio of the QCD and SCET
matrix elements, which at $\Ord(\as^2)$ reduces to the difference of their massive-quark contributions. The MB technique of \rcite{Bris:2024bcq} yields this contribution
directly from the \mbox{large-$\beta_0$} function $b(\eps,u)$ of \eq{bfun}, and provides small-
and large-mass expansions that can be summed in closed form.\footnote{\label{fn:QCDmatch}If, instead, the massive quark is not a dynamical degree of freedom of SCET, QCD with $n_\ell+1$ flavors must first be matched onto QCD with $n_\ell$ flavors, which is subsequently matched onto SCET.} Since it is described in detail in
\rcite{Bris:2024bcq}, we only sketch the computation here, in terms of the reduced mass $\hat m\equiv m/(2\vp)$.

With $\as$ defined with ${n_f=n_\ell+1}$ active flavors, we write the two-loop contribution of the massive-quark bubble to $C_1$ as
$\delta C_1^{(m)}=a_s^2C_FT_F\,F_2(m,2\vp,\mu,\eps)+\Ord(a_s^3)$, with
{\allowdisplaybreaks
\begin{align}
F_2 &= H_2-\frac43F_1(0)\biggl[\biggl(\frac{\mu^2e^{\gamma_E}}{m^2}\biggr)^{\!\eps}
\Gamma(\eps)-\frac1\eps\biggr],\\
H_2 &= \biggl[-\frac{\mu^2e^{\gamma_E}}{(2\vp)^2}\biggr]^\eps\biggl(\frac{\mu^2e^{\gamma_E}}{m^2}\biggr)^{\!\eps}
\int_{c-i\infty}^{c+i\infty}\frac{\rd h}{2\pi i}\bigl(-\hat m^{-2}\bigr)^h
G(h,\eps)\,m_1(h,\eps)\,,\nn\\*
G(h,\eps) &= \frac{4\,\Gamma(h)\Gamma(1-h)\Gamma(2+h)\Gamma(h+\eps)}{(2h+3)\Gamma(2h+2)}\,,\nn\\*
C_F\,F_1(0) &= \biggl[-\frac{\mu^2e^{\gamma_E}}{(2\vp)^2}\biggr]^\eps C_1^{(1)}(\eps)\,,\nn
\end{align}}%
where $C_F\,m_1(h,\eps)=b(\eps,-h)$, with $b$ given in \eq{bfun}, $F_1(0)$ is the massless one-loop
result, and the second term in $F_2$ implements the $\MSb$ subtraction of the massive-quark vacuum polarization.
The fundamental strip for the MB integral is bounded by poles at $h=0$ and $h=\eps$.
Closing the contour to the left (right) generates the expansion
for small (large) quark mass. The massless limit is given by the
sum of residues at $h=0$ and $h=-\eps$ (the latter contributing only to the real part of $H_2$), and the decoupling limit $\hat m\to\infty$, by minus the residue at
$h=\eps$. The massless limit
reproduces the $n_f$ terms of the two-loop renormalization factor, and hence of
$\Gc^{(1)}$ and $\gC^{(1)}$, obtained in our computation laid out in \msec{2loop}.
{\allowdisplaybreaks
Since the UV divergences are independent of the quark mass, and the matching coefficient has no
IR divergences, the mass corrections
$\Delta_0F_2\equiv F_2(m)-F_2(0)$ are finite, and we can set $\eps=0$. We define \mbox{$F_2^{(11)}\equiv2\,\re[F_2]$} and
$F_2^I\equiv\im[F_2]$, which contribute to $c_{11}$ and to $\im[c_1]$, respectively. The large-$h$ behavior of the MB integrand,
$\propto\csc^2(\pi h)(2\hat m)^{-2h}/h^{7/2}$, shows that the large- and small-mass expansions
converge for $\hat m\ge1/2$ and $\hat m\le1/2$, respectively. For $\Delta_0F_2^{(11)}$ we find
\begin{align}
\Delta_0F_2^{(11)} ={}& -\biggl(\frac{416}{27}+\frac{4\pi^2}{9}\biggr)L_q-\frac{32}{9}L_q^2-\frac49L_q^3
+\frac{16\zeta_3}{3}-\frac{2560}{81}-\frac{32\pi^2}{27}\\
&-\sum_{k=1}^\infty\frac{8\,\hat m^{-2k}\,[(k-1)!]^2}{(2k+3)\,(2k+1)!}
\biggl(\mathcal{L}_{k-1,-3}+\frac{2}{2k+3}\biggr)\nn\\
={}& \sum_{k=1}^\infty\frac{8\,\hat m^{2k}\,(2k-2)!}{(2k-3)(k!)^2}\biggl[
\frac{8}{(2k-3)^2}-\frac{4\mathcal{L}_{k,2}}{2k-3}
+\mathcal{L}_{k,2}^2+\frac{\pi^2}{3}+2H_k^{(2)}-4H_{2k-2}^{(2)}\biggr],\nn
\end{align}
with $L_q=\log(\hat m^2)$,
$H_n^{(k)}=\sum_{j=1}^n j^{-k}$ the (generalized) harmonic numbers, \mbox{$H_n\equiv H_n^{(1)}$}, and
\mbox{$\mathcal{L}_{k,i}\equiv L_q-2H_k+2H_{2k-i}$}. Summing up the
series one gets
\begin{align}
&\Delta_0F_2^{(11)} = -\frac49L_q^3-\frac{32}{9}L_q^2-\frac{4\pi^2}{9}L_q-\frac{32\pi^2}{27}
-\frac{128\hat m^2}{9}(2+L_q)\\
&\quad+\begin{cases}
\dfrac{16}{3}\Cl_3(\Theta)-\dfrac{128}{9}(1-\hat m^2)\sqrt{4\hat m^2-1}\,\Cl_2(\Theta)\,, & \hat m>\frac12\,,\\[3mm]
\dfrac83\biggl[\Li_3(-r)+\Li_3\biggl(-\dfrac1r\biggr)\biggr]
+\dfrac{64}{9}(1-\hat m^2)\sqrt{1-4\hat m^2}\,\biggl[\Li_2(-r)-\Li_2\biggl(-\dfrac1r\biggr)\biggr], & \hat m<\frac12\,,
\end{cases}\nn
\end{align}
\begin{figure}[t]
\centering
\includegraphics[width=\textwidth]{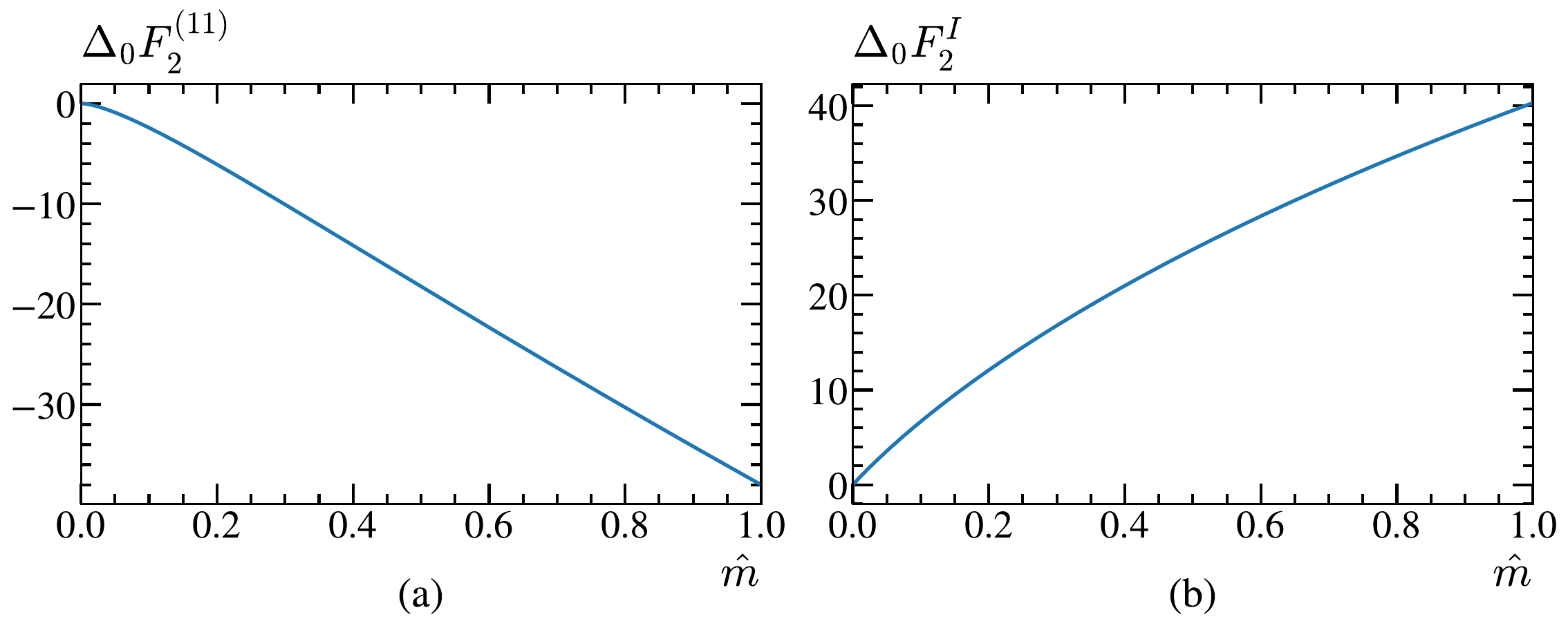}
\caption{Mass corrections from a secondary quark to (a) $c_{11}$ and (b) the imaginary
part of $c_1$.}
\label{fig:secondary}\panels{fig:secondary}
\end{figure}%
where $r=(1-\sqrt{1-4\hat m^2})^2/(4\hat m^2)$, $\Theta=2\arcsin[1/(2\hat m)]$, and the
Clausen functions are $\Cl_n(\Theta)=\im\bigl[\Li_n(e^{i\Theta})\bigr]$ for even $n$ and
$\Cl_n(\Theta)=\re\bigl[\Li_n(e^{i\Theta})\bigr]$ for odd $n$. For the imaginary part, the large- and small-mass expansions read
{\interdisplaylinepenalty=10000
\begin{align}
\Delta_0F_2^I ={}& \frac{208\pi}{27}+\frac{2\pi^3}{3}+\frac{32\pi}{9}L_q+\frac{2\pi}{3}L_q^2
+4\pi\sum_{k=1}^\infty\frac{\hat m^{-2k}\,[(k-1)!]^2}{(2k+3)\,(2k+1)!}\\
&-\frac{\pi^2}{\hat m}\sum_{k=0}^\infty\binom{2k}{k}\frac{(4\hat m)^{-2k}}{(k+1)(k+2)(2k+1)}\nn\\
={}& 8\pi^2\hat m+8\pi\hat m^2L_q-\frac{64\pi^2}{9}\hat m^3
-16\pi\sum_{k=2}^\infty\frac{\hat m^{2k}\,(2k-4)!}{(k!)^2}
\bigl[1+(k-1)\,\mathcal{L}_{k,4}\bigr],\nn
\end{align}}%
which sum to
\begin{align}
\Delta_0F_2^I ={}& \frac{2\pi}{3}L_q^2+\frac{32\pi}{9}L_q+\frac{64\pi}{9}\hat m^2+8\pi^2\hat m
-\frac{64\pi^2}{9}\hat m^3\\
&+\begin{cases}
\dfrac{8\pi}{3}\phi^2-\dfrac{64\pi}{9}\phi\,(1-\hat m^2)\sqrt{4\hat m^2-1}\,, & \hat m>\frac12\,,\\[3mm]
\dfrac{64\pi}{9}\theta\,(1-\hat m^2)\sqrt{1-4\hat m^2}-\dfrac{8\pi}{3}\theta^2\,, & \hat m<\frac12\,,
\end{cases}\nn
\end{align}
with $\phi=(\pi-\Theta)/2$ and $\theta=-\log(r)/2$. The small-mass expansion of
$\Delta_0F_2^I$ starts with the linear term $8\pi^2\hat m$, visible as the nonzero slope at
$\hat m=0$ in \fig{secondary-b}, a manifestation of the $u=1/2$ renormalon discussed in
\msec{largeb0}. The real part $\Delta_0F_2^{(11)}$ (\fig{secondary-a}), instead, starts at $\Ord(\hat m^2)$,
consistent with the absence of this renormalon in $c_{11}$.

\begin{figure}[t]
\centering
\includegraphics[width=\textwidth]{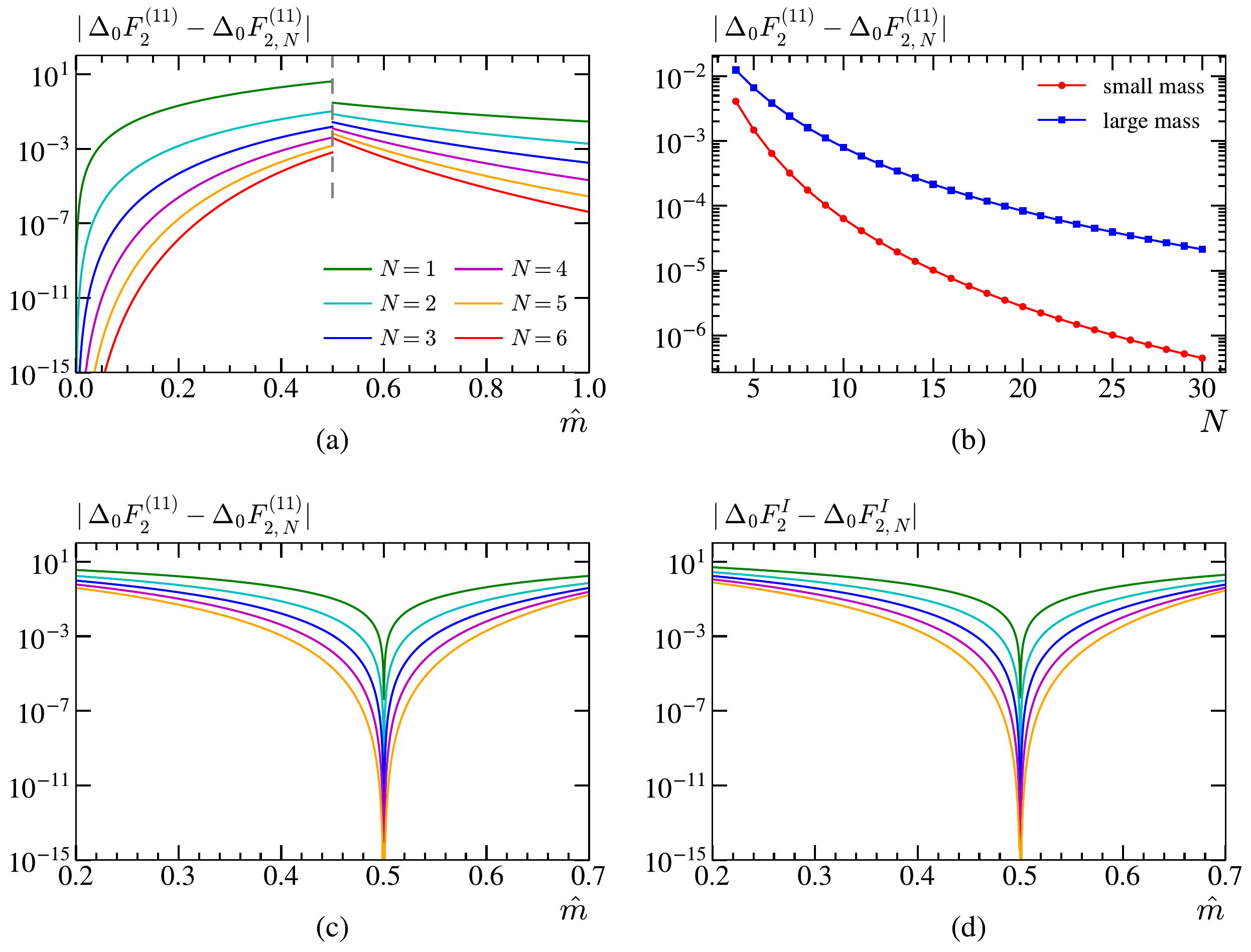}
\caption{Convergence of the expansions of the secondary-quark corrections. (a) Absolute
difference between the closed form of $\Delta_0F_2^{(11)}$ and its small- and large-mass expansions, with
the sums truncated at $k=N$ for $1\le N\le6$. The vertical dashed line indicates the boundary of
convergence, $\hat m=1/2$. (b) Same difference at the boundary for the small-mass (red) and
large-mass (blue) expansions, as a function of $N$. (c), (d) Absolute difference between the
closed forms of $\Delta_0F_2^{(11)}$ and $\Delta_0F_2^I$, respectively, and their threshold
expansions in $1-4\hat m^2$ truncated at $n=N$, for $1\le N\le5$, with the color code of (a).}
\label{fig:secondaryconv}\panelsfour{fig:secondaryconv}
\end{figure}

\Fig{secondaryconv-a} shows the
convergence of the small- and large-mass expansions as a function of the truncation order $N$. Already for $N=2$ in the
small- and $N=1$ in the large-mass expansion we obtain
an accurate approximation over the whole mass range. \Fig{secondaryconv-b} shows that both
expansions also converge at the boundary, $\hat m=1/2$, albeit slowly. Both
$\Delta_0F_2^{(11)}$ and $\Delta_0F_2^I$, however, are analytic at $\hat m=1/2$: their closed forms for $\hat m<1/2$ are
even functions of $\sqrt{1-4\hat m^2}$, such that the analytic continuation reproduces those
for $\hat m>1/2$. In other words, the expressions for $\hat m<1/2$ are valid for all
masses, with $\sqrt{1-4\hat m^2}=i\sqrt{4\hat m^2-1}$ for $\hat m>1/2$. Hence
\begin{align}
\Delta_0F_2^{(11)} ={}& \sum_{k=0}^\infty d_k\,(1-4\hat m^2)^k\,,\qquad
\Delta_0F_2^I = \sum_{k=0}^\infty e_k\,(1-4\hat m^2)^k\,,\\
d_0 ={}& \frac{8\pi^2}{27}[3\log(2)-4]+\frac{32}{9}\bigl[\log^3(2)-4\log^2(2)+2\log(2)-2\bigr]-4\zeta_3\,,\nn\\
d_{k\ge1} ={}& \frac{4}{9k}\Biggl\{\pi^2+12\log^2(2)+24[1-\log(2)]
-18\sum_{j=1}^{k-1}\frac{H_{j-1}-2+2\log(2)}{j(2j-3)}\Biggr\},\nn\\
e_0 ={}& \frac{28\pi^2}{9}+\frac{8\pi}{3}\log^2(2)-\frac{64\pi}{9}\log(2)+\frac{16\pi}{9}\,,\nn\\
e_{k\ge1} ={}& \frac{8\pi}{3k}\biggl[H_k-H_{2k}+\log(2)-\frac43-\frac{1}{2k}\biggr]
+\frac{16\pi}{9}\biggl(\frac{3}{2k-1}+\frac{1}{2k-3}\biggr)\nn\\
&-\frac{4\pi^2(6k-7)}{3\cdot4^k(2k-1)(2k-3)}\binom{2k}{k}\,.\nn
\end{align}
These series converge for $0<\hat m<1/\sqrt2$. The partial sum for $\Delta_0F_2^{(11)}$ truncated at $k=10$ reproduces the closed form within $2\times10^{-5}$ for
\mbox{$0.4\le\hat m\le0.6$}, and within $3\times10^{-3}$ for \mbox{$0.3\le\hat m\le0.65$}, such that together
with the small- and large-mass expansions it provides a rapidly convergent representation over the
whole mass range, and the same holds for $\Delta_0F_2^I$. The convergence of both series for the
first orders is shown in \figs{secondaryconv-c}{secondaryconv-d}. The analogous results
for a massive gluon are shown in \app{massive}.

Finally, we relate the results in the scheme with ${n_\ell+1}$ active flavors, in which the
massless limit is manifest, to those with $n_\ell$ flavors, where decoupling is manifest.
With $a_s^{(n_\ell+1)}(\mu) = a_s^{(n_\ell)}(\mu)\Bigl[1+\frac{4T_F}{3}
a_s^{(n_\ell)}(\mu)\log\bigl(\frac{\mu^2}{m^2}\bigr)\Bigr]+\Ord(a_s^3)$, we find
\begin{equation}
C_{11}(n_\ell+1,\mu) = \mathcal{M}_{C_{11}}(\mu)\,C_{11}(n_\ell,\mu)\,,\qquad
\mathcal{M}_{C_{11}}(\mu) = 1+\bigl[a_s^{(n_\ell)}(\mu)\bigr]^2C_FT_F\,
\mathcal{M}^{(2)}_{C_{11}}(\mu)\,,
\end{equation}
with
\begin{align}
\mathcal{M}^{(2)}_{C_{11}} ={}& \frac43\biggl(\frac23+L_q\biggr)\LP^2
+\frac43\biggl(\frac{40}{9}+\frac{\pi^2}{2}+2L_q\biggr)\LP-\frac89\LP^3
-\frac49L_q^3-\frac{32}{9}L_q^2\\
&-\frac43\biggl(\frac{68}{9}+\frac{\pi^2}{2}\biggr)L_q+\frac{52}{9}\biggl(\zeta_3-\frac83\biggr)
-\frac{5\pi^2}{9}\,.\nn
\end{align}
Here $C_{11}(n_\ell,\mu)$ is the hard function with $n_\ell$ massless flavors, and
$\mathcal{M}_{C_{11}}$ corresponds to the matching of SCET with $n_\ell+1$ flavors onto SCET with
$n_\ell$ flavors. It should not be confused with the case discussed in footnote~\ref{fn:QCDmatch},
in which QCD with $n_\ell+1$ flavors is first matched onto QCD with $n_\ell$ flavors.
}
\section{Phenomenological analysis}\label{sec:pheno}

In this section we study the numerical impact of our three-loop result. We first analyze
the perturbative behavior of the hard function $C_{11}$, and then the correction
$\Delta c_{11}$ entering the determination of the CS kernel from ratios of qTMDs.

In the matching of lattice qTMDs onto TMDs, the number of active
flavors in $C_{11}$ is dictated by the sea-quark content of the simulation. Most existing
lattice studies of qTMDs, quasi wave functions and the CS kernel employ $n_f=2+1$
ensembles~\cite{LatticeParton:2020uhz,Schlemmer:2021aij,Shu:2023cot,
LatticePartonLPC:2023pdv,Bollweg:2024zet,Mukherjee:2024xie,Tan:2025ofx}, while some use
$n_f=2+1+1$ ensembles with a dynamical charm
quark~\cite{Li:2021wvl,LatticePartonLPC:2022eev,LatticePartonCollaborationLPC:2022myp},
and the first exploratory calculation was performed in the quenched
approximation~\cite{Shanahan:2020zxr}, that is, with $n_f=0$. For $2+1+1$ ensembles and
$2\vp\sim m_c$, charm-mass effects can be taken into account with the results of
\msec{massive}. In the following numerical analyses we consider $n_f=3$, and hence these
corrections do not apply. The results for $n_f=4$ with a massless charm quark are very similar, hence we do not show them.

\subsection{Hard function}\label{sec:phenoC11}

\Tab{numbers} shows that the non-logarithmic coefficients of $C_{11}$ grow quickly. At
the natural scale $\mu=2\vp$ one has
\begin{equation}
C_{11}(\mu=2\vp) = 1 - 3.140\,a_s + 18.09\,a_s^2 + 1203\,a_s^3 + \Ord(a_s^4)\,,
\end{equation}
such that for $2\vp=2\,$GeV, where $\as(2\,{\rm GeV})\simeq0.30$, the one-, two- and
three-loop corrections amount to $-7.4\%$, $+1.0\%$ and $+1.6\%$, respectively. The
three-loop correction is therefore of the same size as the two-loop one, and cannot be neglected. As
discussed in \msec{pi2}, the size of $C_{11}^{(3,0)}$ is the result of a large
cancellation between $c_1^{(3,0)}$ and the $\pi^2$-enhanced terms, which are both
individually an order of magnitude larger.

\begin{figure}[t]
\centering
\includegraphics[width=\textwidth]{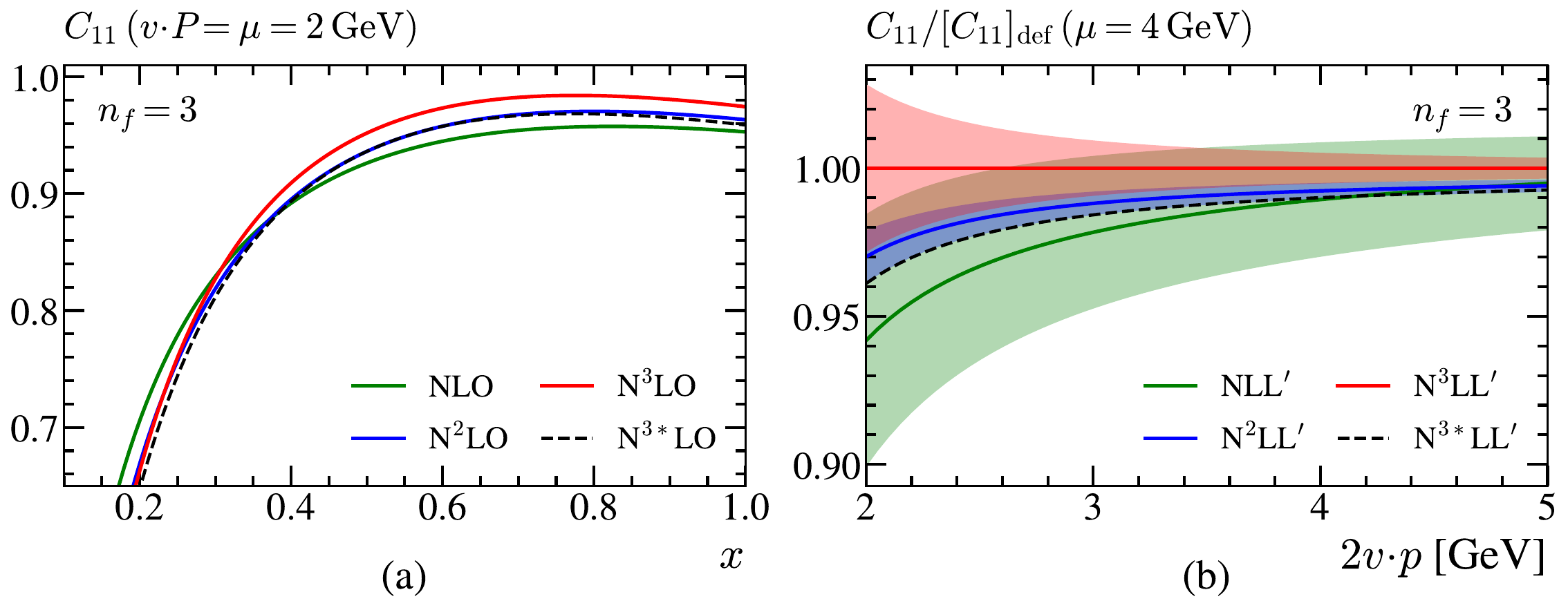}
\caption{(a) $C_{11}$ at fixed order as a function of the momentum fraction $x$. (b)
RG-improved $C_{11}$ as a function of $2\vp$, normalized to the central N$^3$LL$^\prime$ curve,
$[C_{11}]_{\rm def}$. Bands are obtained by varying the matching scale $\mu_0=\xi\,2\vp$ with
$1/2\le\xi\le2$. N$^{3*}$LO and N$^{3*}$LL$^\prime$ denote the N$^3$LO and N$^3$LL$^\prime$
results with the non-logarithmic three-loop coefficient set to zero.}
\label{fig:fixedorder}\panels{fig:fixedorder}
\end{figure}

In \fig{fixedorder-a} we show $C_{11}$ in fixed-order perturbation
theory as a function of the momentum fraction $x$, for $\vP=\mu=2\,$GeV, values customarily used in current lattice simulations. For $x\gtrsim0.4$ the corrections are small and the N$^3$LO result
lies $1$--$2\%$ above the N$^2$LO one. Setting the non-logarithmic three-loop coefficient to zero, as done in
\rcite{delRio:2023pse} (N$^{3*}$LO), the result stays within $1\%$ of N$^2$LO, and coincides
with it at $x=1/2$, where $\LP$ vanishes, so that there the difference between the N$^3$LO and N$^2$LO results is entirely due to the
non-logarithmic three-loop coefficient computed here. At small $x$, on the other hand, the large logarithm
$\LP=\log[\mu^2/(2x\vP)^2]$ spoils the convergence and RG improvement is required.
The RG-improved coefficient is obtained by evaluating $C_{11}$ at a scale
$\mu_0\sim2\vp$ and evolving it to a common scale $\mu$ with \eq{C11evol}, using the
analytic expressions of \app{evolution}. At N$^k$LL$^\prime$ we use the $k$-loop fixed-order matching coefficient
together with the \mbox{$(k+1)$-loop} cusp anomalous dimension and $\beta$ function, and the
$k$-loop non-cusp anomalous dimension. Our three-loop result was the last missing
ingredient for N$^3$LL$^\prime$. The strong coupling is evolved and matched across flavor thresholds with
\texttt{REvolver}~\cite{Hoang:2021fhn} from \mbox{$\as^{(5)}(m_Z)=0.1181$}, using five-loop
running~\cite{Baikov:2016tgj,Herzog:2017ohr,Luthe:2017ttg,Chetyrkin:2017bjc} and four-loop
matching~\cite{Schroder:2005hy,Chetyrkin:2005ia} at the scales $\mu=\overline m_q(\overline m_q)$, with
$\overline m_c(\overline m_c)=1.3\,$GeV and $\overline m_b(\overline m_b)=4.2\,$GeV. Perturbative uncertainties are estimated
by varying $\mu_0=\xi\,2\vp$ with $1/2\le\xi\le2$. \Fig{fixedorder-b} shows the resummed $C_{11}$ at
$\mu=4\,$GeV as a function of $2\vp$ at NLL$^\prime$, N$^2$LL$^\prime$ and N$^3$LL$^\prime$,
normalized to the central N$^3$LL$^\prime$ curve.
The N$^3$LL$^\prime$ band overlaps with the lower orders, but its central value lies at
or above the upper edge of the N$^2$LL$^\prime$ band for $2\vp\lesssim3\,$GeV, and its scale
variation is larger, reflecting the size of the non-logarithmic three-loop coefficient. Indeed, the
N$^{3*}$LL$^\prime$ curve, for which this coefficient is set to zero, lies within $1\%$ of the
central N$^2$LL$^\prime$ one. This indicates that
scale variation at N$^2$LL$^\prime$ underestimates the perturbative uncertainty for
$2\vp\lesssim3\,$GeV.

\subsection{Collins-Soper kernel}\label{sec:CSpheno}
\label{sec:CSratio}

\Eq{factorization} implies that the ratio of qTMDs at two different hadron momenta
$P_1$ and $P_2$ (at the same $x$ and $b$, and with $p_i\equiv xP_i$) is free from the non-perturbative soft
factor $\Psi$ and lattice artifacts associated with the Wilson lines. Choosing
$\bar\zeta=\mu^2$, so that $\zeta=(2\vp)^2$, and using
$\rd\log(F)/\rd\log(\zeta)=-\mathcal{D}$, one obtains
\begin{equation}\label{eq:CSkernel}
\mathcal{D}(b_T,\mu) = \frac{1}{2\log\biggl(\dfrac{\vp_2}{\vp_1}\biggr)}\Biggl\{\log\Biggl[\frac{\Omega^{[\Gamma]}_f(x,b;\mu,P_2)}{\Omega^{[\Gamma]}_f(x,b;\mu,P_1)}
\Biggr]+\Delta c_{11}(\mu,2\vp_1,2\vp_2)\Biggr\} + \Ord(\lambda^2)\,,
\end{equation}
\begin{figure}[t]
\centering
\includegraphics[width=\textwidth]{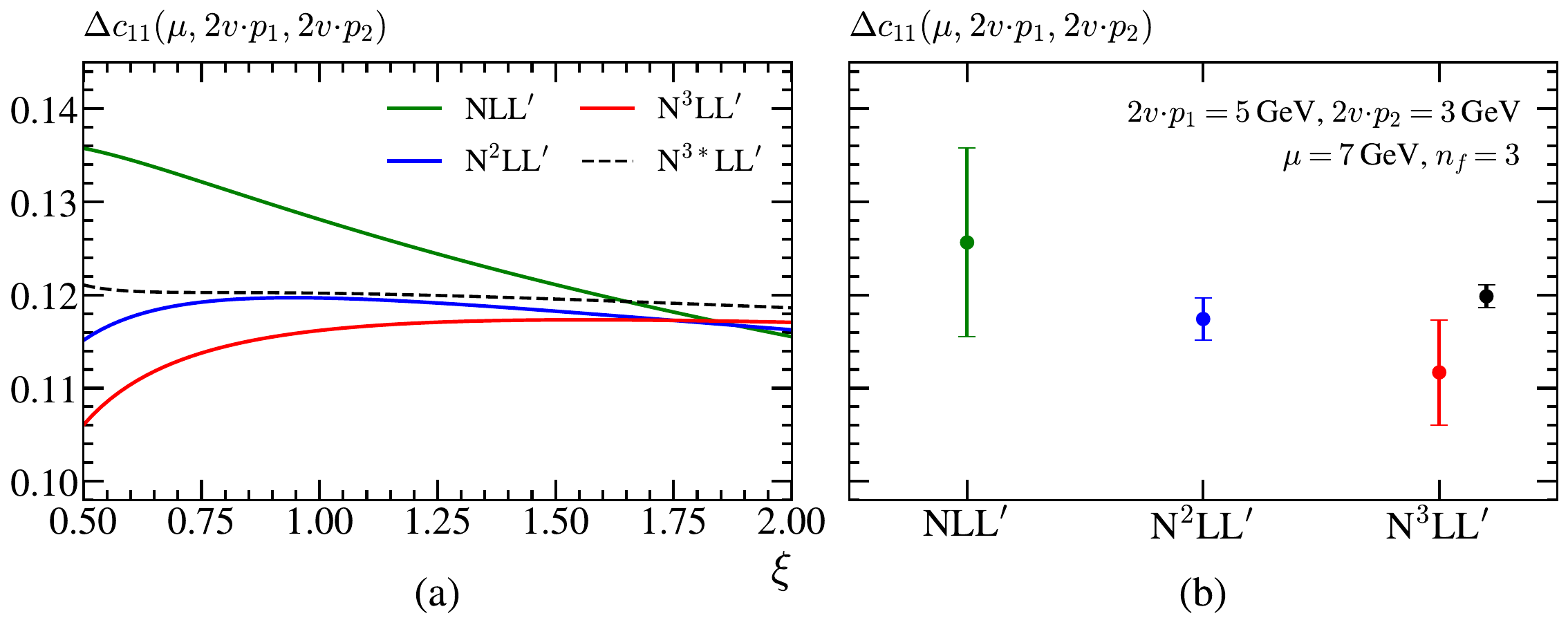}
\caption{(a) RG-improved $\Delta c_{11}$, entering the determination of the CS kernel,
as a function of $\xi=\mu_i/(2\vp_i)$. N$^{3*}$LL$^\prime$ (black) denotes the
N$^3$LL$^\prime$ result with the non-logarithmic three-loop coefficient set to zero. (b) Central
values and uncertainties from the variation $1/2\le\xi\le2$.}
\label{fig:CS}\panels{fig:CS}
\end{figure}%
where $\Delta c_{11}(\mu,2\vp_1,2\vp_2)\equiv c_{11}(\mu,2\vp_1)-c_{11}(\mu,2\vp_2)$. This is the strategy proposed in
\rcites{Ebert:2018gzl,Ebert:2019tvc,Vladimirov:2020ofp} and followed in most of the lattice determinations cited in \msec{intro}. Power corrections to \eq{factorization} are expected
to be sizable at small $x$ and moderate $\vP$.

Using the series in \eq{series}, $\Delta c_{11}$ reads
\begin{align}\label{eq:Deltac11}
\Delta c_{11}(\mu,2\vp_1,2\vp_2) &= 2\log\biggl(\frac{\vp_2}{\vp_1}\biggr)
\sum_{l=1}^\infty a_s^l\sum_{p=0}^{l}\Delta c_{11}^{(l,p)}\biggl(\frac{\vp_1}{\vp_2}\biggr)
\log^p\biggl[\frac{\mu^2}{(2\vp_1)^2}\biggr],\\
\Delta c_{11}^{(l,p)}(\rho) &= \sum_{k=0}^{l-p}\binom{k+p+1}{p}\,c_{11}^{(l,k+p+1)}\,
[2\log(\rho)]^k\,.\nn
\end{align}
Since only the logarithmic coefficients of $c_{11}$ contribute, $\Delta c_{11}$ at
$\Ord(a_s^l)$ is fully determined by $c_{11}^{(j<l,0)}$ and
anomalous dimensions. As a consequence, our three-loop result determines the
four-loop term of $\Delta c_{11}$ at fixed order, except for the unknown
four-loop non-cusp anomalous dimension $\gC^{(3)}$. From \eq{RGEC11}, $\mu\,\rd\Delta c_{11}/\rd\mu=-2\,\Gc\log(\vp_2/\vp_1)$, which implies
\begin{align}
\Delta c_{11}^{(l,1)}(\rho) &= -\frac{\Gc^{(l-1)}}{2}+\sum_{j=1}^{l-1} j\,\beta_{l-j-1}\,
\Delta c_{11}^{(j,0)}(\rho)\,,\\
\Delta c_{11}^{(l,k>1)}(\rho) &= \frac1k\sum_{j=k-1}^{l-1}j\,\beta_{l-j-1}\,
\Delta c_{11}^{(j,k-1)}(\rho)\,.\nn
\end{align}
When the two hard scales are sufficiently different, it is advantageous to evaluate each
coefficient at its natural scale, $\mu_i\sim2\vp_i$, and to evolve to the common
$\mu$. Using the evolution kernels in \eq{kernels} one finds
\begin{align}\label{eq:Deltac11res}
&\Delta c_{11}(\mu,2\vp_1,2\vp_2) = c_{11}(\mu_1,2\vp_1)-c_{11}(\mu_2,2\vp_2)
+\tilde\omega_{\gC}(\mu_1,\mu_2)+\tilde k_{\Gc}(\mu_2,\mu_1)\nn\\
&\hspace{5.25cm}-\log\biggl(\frac{\mu_2}{2\vp_2}\biggr)\tilde\omega_{\Gc}(\mu_1,\mu_2)
+\log\biggl(\frac{\vp_1}{\vp_2}\biggr)\tilde\omega_{\Gc}(\mu_1,\mu)\,.
\end{align}
For $\mu_1\neq\mu_2$ the non-logarithmic three-loop coefficients do not cancel and
enter at N$^3$LL$^\prime$, so that our result is required for $\Delta c_{11}$ at this accuracy. Uncertainties can be estimated by varying $\mu_1$ and
$\mu_2$ around their canonical values. We vary them simultaneously, $\mu_i=\xi\,2\vp_i$ with a
common $\xi$ in the range $1/2\le\xi\le2$, since both terms are the same perturbative series evaluated at different hard
scales, such that the missing higher orders have the same origin. In this way, $\Delta c_{11}$ vanishes for $\vp_1=\vp_2$ at any order and
for any $\xi$, as the exact one does, such that the right-hand side of \eq{CSkernel} and its
uncertainty remain finite for $\vp_1\to\vp_2$. Independent variations of $\mu_1$ and $\mu_2$
would instead generate a spurious non-zero $\Delta c_{11}$ in this limit. For $\mu_1=\mu_2=\mu_0$, \eq{Deltac11res} reduces
to the fixed-order $\Delta c_{11}$ at $\mu_0$ evolved with the cusp anomalous dimension only.
In \fig{CS} we show the RG-improved $\Delta c_{11}$ for $2\vp_1=5\,$GeV, $2\vp_2=3\,$GeV,
$\mu=7\,$GeV. The dependence on $\xi$ is reduced when
going from NLL$^\prime$ to N$^2$LL$^\prime$, while at N$^3$LL$^\prime$ the central value shifts
by about $-5\%$ and the scale variation increases. Both effects are due to the three-loop
constant: the N$^{3*}$LL$^\prime$ result, for which it is set to zero, has a scale variation of only $\pm1\%$
and lies $2\%$ above the N$^2$LL$^\prime$ one, such that the three-loop constant alone shifts the
central value by about $-7\%$. As for $C_{11}$ itself, the
three-loop correction is larger than suggested by lower-order scale variations, and it
should be taken into account in lattice determinations of the CS kernel.

\section{Conclusions and outlook}\label{sec:conclusions}

We have computed the hard function $C_{11}=|C_1|^2$ of the factorization
theorem relating quasi-TMD distributions to physical TMDs at three loops. The
coefficient $C_1$ is given by the on-shell matrix element of a massless quark attached to
a space-like Wilson line, which we computed with an automated setup in a general covariant
gauge, reducing more than 27000 scalar integrals to 48 MIs. These were obtained
analytically, either in closed form in terms of Gamma and generalized hypergeometric
functions, or from PSLQ fits to high-precision numerical evaluations. The cancellation of
the gauge parameter provides a strong check of our result, and the obtained UV poles agree with the predictions based on the known three-loop anomalous dimensions. This yields the first direct calculation of the three-loop non-cusp anomalous dimension of $C_1$, and confirms the consistency of the factorization theorem at this order. At two loops we
reproduce the known results for $C_1$, obtained directly~\cite{delRio:2023pse} and from the threshold limit of the qPDF matching kernel~\cite{Ji:2023pba}, now with the full dependence on the gauge parameter.

We have derived all-order relations that fix the logarithmic coefficients of
$C_X$ and $\log(C_X)$, $X=1,11$, in terms of anomalous dimensions and lower-order non-logarithmic coefficients.
We also derived algebraic relations between the perturbative coefficients of $C_{11}$ and $C_1$,
and used them to show that the non-logarithmic coefficients of $\log(C_{11})$ result
from a strong cancellation between the genuine $l$-loop constant of $\log(C_1)$ and
$\pi^2$-enhanced terms. The latter originate from the space-like nature of the Wilson line
and are fixed by anomalous dimensions and lower-order coefficients. The three-loop correction turns out to be as large as the two-loop one for
hard scales of a few GeV, and its inclusion visibly affects both the central value and the
uncertainty of the RG-improved N$^3$LL$^\prime$ predictions for $C_{11}$ and the
difference $\Delta c_{11}$ entering lattice determinations of the Collins-Soper kernel. For
$\Delta c_{11}$, our result also determines the four-loop term at fixed order, up to the unknown four-loop non-cusp anomalous dimension.

In the \mbox{large-$\beta_0$} limit we obtained closed expressions for the anomalous dimensions
as well as $C_1$ and $C_{11}$ in terms of a Borel integral, which reproduce the $n_f^{l-1}$ terms of our
$l$-loop results for $l\le3$. We confirm that $C_1$ has an infrared renormalon at
$u=1/2$~\cite{Liu:2023onm}, which for a space-like Wilson line is purely imaginary and
cancels exactly in $C_{11}$, and show that the same cancellation holds for all half-integer poles. The leading renormalon of $C_{11}$ is a double pole at
$u=1$, corresponding to an ambiguity of order $\LQCD^2/(2\vp)^2$. We have also studied the
summation of $\pi^2$ terms through an imaginary matching scale and found it does not
improve the behavior of the series: in the \mbox{large-$\beta_0$} limit the $\pi^2$-resummed series
does not approach the principal-value Borel sum and diverges earlier.

Finally, we computed the two-loop corrections from secondary massive quarks, relevant
for lattice simulations with dynamical charm quarks. We obtained closed analytic results,
threshold, small- and large-mass expansions that together converge
rapidly over the whole mass range, and the decoupling relation between schemes with
different numbers of active flavors.

Our results allow lattice analyses of qTMDs and the Collins-Soper kernel to be carried out at
N$^3$LL$^\prime$ accuracy. The heavy-light Sudakov form factor $C_1$ also governs the threshold factorization of
the qPDF matching kernel~\cite{Ji:2023pba}, whose other ingredient, a space-like
heavy-quark jet function, follows from the bHQET jet function~\cite{Jain:2008gb} by
analytic continuation. Since the latter is known at three loops~\cite{Clavero:2024yav},
our result also enables threshold resummation for qPDFs at N$^3$LL$^\prime$. Likewise, it
provides the three-loop matching coefficient of quasi-TMD wave functions, given by the product
$C_1(2x\vP)\,C_1(2\bar x\vP)$ with $\bar x=1-x$~\cite{Ji:2021znw,Avkhadiev:2023poz,Liu:2023onm}, in which,
unlike in $C_{11}$, the imaginary parts add up and the $u=1/2$ renormalon does not cancel.
Natural extensions of this work include the computation of the corresponding coefficient
for gluon qTMDs and a combined analysis with lattice data.

\acknowledgments
This work was supported in part by the Spanish MICIU/AEI/10.13039/501100011033 grant
No.~PID2025-171348NB-I00 and the JCyL grant SA091P24 under program EDU/841/2024. A.M.C.\ is
supported by an FPU scholarship funded by the Spanish MICIU under grant No.~FPU22/02506. The
diagrams in this paper were drawn using JaxoDraw~\cite{Binosi:2003yf,Binosi:2008ig}.

\appendix
\section{Anomalous dimensions}\label{app:anomalous}

{\allowdisplaybreaks
For completeness we collect the coefficients of the QCD $\beta$ function and of the
anomalous dimensions used in this work. The $\beta$
function coefficients~\cite{Gross:1973id,Politzer:1973fx,Caswell:1974gg,Jones:1974mm,Tarasov:1980au,Larin:1993tp} are
\begin{align}
\beta_0 &= \frac{11}{3}C_A-\frac43T_Fn_f\,,\qquad
\beta_1 = \frac{34}{3}C_A^2-\frac{20}{3}C_AT_Fn_f-4C_FT_Fn_f\,,\\[1mm]
\beta_2 &= \frac{2857}{54}C_A^3+\biggl(2C_F^2-\frac{205}{9}C_FC_A-\frac{1415}{27}C_A^2\biggr)T_Fn_f
+\biggl(\frac{44}{9}C_F+\frac{158}{27}C_A\biggr)T_F^2n_f^2\,,\nn
\end{align}
and $\beta_3$, computed in \rcites{vanRitbergen:1997va,Czakon:2004bu}, is given for $N_c=3$ by
\begin{equation}
\beta_3 = 29242.96-6946.290\,n_f+405.0890\,n_f^2+1.499314\,n_f^3\,.
\end{equation}
The coefficients of the cusp anomalous dimension up to three loops
are~\cite{Korchemsky:1987wg,Moch:2004pa}
\begin{align}
\Gc^{(0)} &= 4C_F\,,\qquad
\Gc^{(1)} = 4C_F\biggl[C_A\biggl(\frac{67}{9}-\frac{\pi^2}{3}\biggr)-\frac{20}{9}T_Fn_f\biggr],\\
\Gc^{(2)} &= 4C_F\biggl[C_A^2\biggl(\frac{245}{6}-\frac{134\pi^2}{27}+\frac{22}{3}\zeta_3
+\frac{11\pi^4}{45}\biggr)+C_FT_Fn_f\biggl(16\zeta_3-\frac{55}{3}\biggr)\nn\\
&\quad+C_AT_Fn_f\biggl(\frac{40\pi^2}{27}-\frac{418}{27}-\frac{56}{3}\zeta_3\biggr)
-\frac{16}{27}T_F^2n_f^2\biggr],\nn
\end{align}
and the four-loop coefficient, needed at N$^3$LL, was computed in
\rcites{Henn:2019swt,vonManteuffel:2020vjv,Henn:2019rmi,Bruser:2019auj,Moch:2018wjh,Moch:2017uml}. For $N_c=3$ it reads
\begin{equation}
\Gc^{(3)} = 20702.35-5171.916\,n_f+195.5772\,n_f^2+3.272344\,n_f^3\,.
\end{equation}
The non-cusp anomalous dimension of $C_1$,
obtained from \eq{gammaC1} with the three-loop results for $\gamma_J$~\cite{Chetyrkin:2003vi},
$\gamma_\Psi$~\cite{Bruser:2019yjk} and $\gamma_V$~\cite{Moch:2005tm,Baikov:2009bg,
Gehrmann:2010ue}, is
{\interdisplaylinepenalty=10000
\begin{align}
\gC^{(0)} ={}& -2C_F\,,\\
\gC^{(1)} ={}& C_F\biggl[C_F\biggl(\frac{14\pi^2}{3}-24\zeta_3-4\biggr)
+C_A\biggl(22\zeta_3-\frac{554}{27}-\frac{11\pi^2}{6}\biggr)+T_Fn_f\biggl(\frac{160}{27}+\frac{2\pi^2}{3}\biggr)\biggr],\nn\\
\gC^{(2)} ={}& C_F\biggl\{C_F^2\biggl[\biggl(\frac{16\pi^2}{3}-32\biggr)\zeta_3+240\zeta_5+4
-\frac{41\pi^2}{3}-\frac{32\pi^4}{45}\biggr]\nn\\
&+C_A^2\biggl[\biggl(\frac{2852}{9}-\frac{56\pi^2}{9}\biggr)\zeta_3-100\zeta_5-\frac{144827}{1458}
-\frac{4031\pi^2}{486}-\frac{103\pi^4}{90}\biggr]\nn\\
&+C_FC_A\biggl[\frac{1207\pi^2}{27}+\frac{271\pi^4}{135}-\frac{986+8\pi^2}{3}\zeta_3
-120\zeta_5-\frac{176}{9}\biggr]\nn\\
&+C_FT_Fn_f\biggl(\frac{752}{9}\zeta_3+\frac{2533}{27}-\frac{302\pi^2}{27}-\frac{28\pi^4}{27}\biggr)
+T_F^2n_f^2\biggl(\frac{6752}{729}-\frac{32}{27}\zeta_3-\frac{40\pi^2}{27}\biggr)\nn\\
&+C_AT_Fn_f\biggl(\frac{6118}{729}-\frac{1808}{27}\zeta_3+\frac{2378\pi^2}{243}
+\frac{22\pi^4}{45}\biggr)\biggr\}.\nn
\end{align}}%
The two-loop coefficient agrees with \rcites{delRio:2023pse,Ji:2023pba}, and the
three-loop coefficient is confirmed by the pole structure of our three-loop computation.
}

\section{Master integrals}\label{app:MIs}

In this appendix we collect further details on the two- and three-loop MIs used in \msec{comp}.

\subsection{Two loops}\label{app:MIs2L}

The only non-trivial two-loop MI, $M_5$ in \eq{M5def}, has been computed through a one-fold MB
representation. We find
\begin{equation}\label{eq:M5}
M_5 = \frac{2\,\Gamma(4\eps)\,\Gamma(1-4\eps)}{\Gamma(1-2\eps)}\,\bigl(S_1+S_2+S_3\bigr)\,,
\end{equation}
with
{\allowdisplaybreaks
\begin{align}
S_1 &= -\frac{2\,\Gamma(\eps)\,\Gamma^2(1-\eps)\,\Gamma(1-2\eps)}{\eps\,\Gamma(1-3\eps)}\;
{}_3F_2\biggl[\genfrac{}{}{0pt}{}{1-2\eps,\ \tfrac12,\ 3\eps}{1+\eps,\ \tfrac32};1\biggr],\\
S_2 &= \frac{\Gamma(\eps)\Gamma(2\eps)\Gamma(1-3\eps)}{\tfrac12-\eps}\;
{}_3F_2\biggl[\genfrac{}{}{0pt}{}{1-3\eps,\ 2\eps,\ \tfrac12-\eps}{1-\eps,\ \tfrac32-\eps};1\biggr],\nn\\
S_3 &= -\frac{\Gamma^2(1-\eps)\,\Gamma(-2\eps)}{\eps\,\Gamma(1-4\eps)\,(\tfrac12+\eps)}\;
{}_4F_3\biggl[\genfrac{}{}{0pt}{}{1,\ 1-\eps,\ 4\eps,\ \tfrac12+\eps}
{1+\eps,\ 1+2\eps,\ \tfrac32+\eps};1\biggr].\nn
\end{align}}%
Its $\eps$ expansion, obtained with \texttt{HypExp}~\cite{Huber:2005yg,Huber:2007dx} and
confirmed with a PSLQ~\cite{Ferguson:1999} fit to 100-digit \texttt{AMFlow}~\cite{Liu:2022chg,Huang:2026rjb} numerics, reads
\begin{align}
e^{2\eps\gamma_E}M_5 ={}& \frac{2\pi^2}{3\eps} + 4\pi^2-12\zeta_3
+\eps\biggl(24\pi^2+\frac{44\pi^4}{45}-72\zeta_3\biggr)
\\&+\eps^2\biggl(144\pi^2+\frac{88\pi^4}{15}-432\zeta_3-\frac{430\pi^2\zeta_3}{9}-72\zeta_5\biggr)\nn\\
&+\eps^3\biggl(864\pi^2+\frac{176\pi^4}{5}+\frac{13\pi^6}{540}-2592\zeta_3
-\frac{860\pi^2\zeta_3}{3}+392\zeta_3^2-432\zeta_5\biggr)+\Ord(\eps^4)\,.\nn
\end{align}
Expanding \eq{C1bare2L} in $\eps$ we recover
\begin{align}\label{eq:C1bare2Lexp}
C_1^{(2)}(\eps) ={}& C_F\,e^{-2\eps\gamma_E}\biggl\{\frac{C_F}{2\eps^4}
+\frac{1}{\eps^3}\biggl(C_F-\frac{11}{12}C_A+\frac13T_Fn_f\biggr)\\
&+\frac{1}{\eps^2}\biggl[C_F\biggl(\frac52+\frac{5\pi^2}{12}\biggr)
+C_A\biggl(\frac{\pi^2}{12}-\frac{133}{36}\biggr)+\frac{11}{9}T_Fn_f\biggr]\nn\\
&+\frac1\eps\biggl[C_F\biggl(5+2\pi^2-\frac{25}{3}\zeta_3\biggr)
+C_A\biggl(\frac{11}{2}\zeta_3-\frac{673}{54}-\frac{143\pi^2}{72}\biggr)\nn\\
&+T_Fn_f\biggl(\frac{112}{27}+\frac{13\pi^2}{18}\biggr)\biggr]
+C_A\biggl(\frac{395}{18}\zeta_3-\frac{3130}{81}-\frac{2089\pi^2}{216}+\frac{159\pi^4}{360}\biggr)\nn\\
&+C_F\biggl(4+\frac{145\pi^2}{12}-\frac{59}{3}\zeta_3-\frac{107\pi^4}{240}\biggr)
+T_Fn_f\biggl(\frac{1088}{81}+\frac{143\pi^2}{54}-\frac{26}{9}\zeta_3\biggr)\biggr\}\!
+\Ord(\eps)\,,\nn
\end{align}
in full agreement with \rcite{delRio:2023pse}.

\begin{table}[t]
\centering
\setlength{\tabcolsep}{3pt}
\resizebox{\textwidth}{!}{%
\begin{tabular}{cccccccccc}
\toprule
$T$ & $D_1$ & $D_2$ & $D_3$ & $D_4$ & $D_5$ & $D_6$ & $D_7$ & $D_8$ & $D_9$ \\ \midrule
1 & $k_1^2$ & $(k_1+p)^2$ & $k_2^2$ & $v\!\cdot\!k_2$ & $k_3^2$ & $v\!\cdot\!(k_3+p)$ & $(k_1+k_2)^2$ & $(k_1+k_3+p)^2$ & $v\!\cdot\!(k_1+k_2+k_3+p)$ \\
2 & $v\!\cdot\!k_1$ & $(k_1-p)^2$ & $k_1^2$ & $k_2^2$ & $(k_2-p)^2$ & $(k_1+k_2-p)^2$ & $k_3^2$ & $(k_1+k_3)^2$ & $(k_2-k_3-p)^2$ \\
3 & $k_1^2$ & $(k_1-p)^2$ & $v\!\cdot\!k_2$ & $k_2^2$ & $k_3^2$ & $v\!\cdot\!(k_3+p)$ & $v\!\cdot\!(k_1+k_2)$ & $(k_1-k_3-p)^2$ & $(k_1+k_2-k_3-p)^2$ \\
4 & $k_1^2$ & $(k_1-p)^2$ & $k_2^2$ & $v\!\cdot\!k_2$ & $k_3^2$ & $v\!\cdot\!(k_3+p)$ & $(k_1-k_2)^2$ & $(k_1-k_3-p)^2$ & $(k_2-k_3-p)^2$ \\
5 & $k_1^2$ & $(k_1-p)^2$ & $v\!\cdot\!k_2$ & $k_2^2$ & $v\!\cdot\!(k_1+k_2)$ & $(k_1+k_2-p)^2$ & $k_3^2$ & $(k_1+k_3-p)^2$ & $(k_2-k_3)^2$ \\
6 & $k_1^2$ & $v\!\cdot\!k_1$ & $k_2^2$ & $(k_2-p)^2$ & $v\!\cdot\!k_3$ & $(k_3-p)^2$ & $(k_1-k_2)^2$ & $(k_1-k_3)^2$ & $(k_1-k_2-k_3+p)^2$ \\
7 & $k_1^2$ & $v\!\cdot\!(k_1+p)$ & $k_2^2$ & $(k_2-p)^2$ & $v\!\cdot\!k_3$ & $k_3^2$ & $(k_1+k_2)^2$ & $(k_1-k_3+p)^2$ & $(k_1+k_2-k_3)^2$ \\
8 & $k_1^2$ & $v\!\cdot\!(k_1+p)$ & $(k_1+p)^2$ & $v\!\cdot\!k_2$ & $k_2^2$ & $(k_1-k_2+p)^2$ & $k_3^2$ & $(k_1-k_3+p)^2$ & $(k_2-k_3)^2$ \\
9 & $k_1^2$ & $(k_1-p)^2$ & $k_2^2$ & $v\!\cdot\!k_2$ & $v\!\cdot\!k_3$ & $(k_3-p)^2$ & $(k_1-k_2)^2$ & $v\!\cdot\!(k_1+k_3-p)$ & $(k_1-k_2+k_3-p)^2$ \\
10 & $k_1^2$ & $(k_1-p)^2$ & $v\!\cdot\!k_2$ & $k_2^2$ & $v\!\cdot\!k_3$ & $(k_3-p)^2$ & $v\!\cdot\!(k_1+k_2)$ & $(k_1+k_2-p)^2$ & $(k_1+k_2-k_3)^2$ \\
11 & $k_1^2$ & $(k_1-p)^2$ & $v\!\cdot\!k_1$ & $k_2^2$ & $v\!\cdot\!(k_2+p)$ & $k_3^2$ & $(k_1+k_3-p)^2$ & $v\!\cdot\!(k_1+k_3)$ & $(k_1-k_2+k_3-p)^2$ \\
12 & $k_1^2$ & $(k_1-p)^2$ & $k_2^2$ & $v\!\cdot\!k_2$ & $k_3^2$ & $v\!\cdot\!(k_3+p)$ & $(k_1-k_2)^2$ & $(k_1-k_3-p)^2$ & $v\!\cdot\!k_1$ \\
13 & $k_1^2$ & $v\!\cdot\!k_1$ & $k_2^2$ & $(k_2-p)^2$ & $v\!\cdot\!k_3$ & $(k_3-p)^2$ & $(k_1-k_2)^2$ & $(k_1-k_3)^2$ & $(k_1-p)^2$ \\
14 & $v\!\cdot\!k_1$ & $(k_1-p)^2$ & $k_2^2$ & $(k_2-p)^2$ & $k_3^2$ & $v\!\cdot\!k_3$ & $v\!\cdot\!(k_1-k_2)$ & $(k_1-k_3-p)^2$ & $(k_1-k_2-k_3)^2$ \\
15 & $v\!\cdot\!k_1$ & $k_1^2$ & $k_2^2$ & $(k_2-p)^2$ & $k_3^2$ & $v\!\cdot\!(k_3+p)$ & $v\!\cdot\!(k_1+k_2)$ & $(k_1-k_3)^2$ & $(k_1+k_2-k_3-p)^2$ \\
16 & $k_1^2$ & $(k_1-p)^2$ & $v\!\cdot\!k_1$ & $k_2^2$ & $v\!\cdot\!(k_2+p)$ & $k_3^2$ & $(k_1+k_3-p)^2$ & $(k_2+k_3)^2$ & $v\!\cdot\!(k_1+k_2+k_3)$ \\
\bottomrule
\end{tabular}}
\caption{Denominators of the three-loop integral families containing MIs, with
$v^2=1$ and $2\vp=1$. For quadratic entries the denominator is $D_j=-q^2$, while eikonal entries give $D_j$ directly.}
\label{tab:families}
\end{table}

The computation of \rcite{delRio:2023pse} required two non-trivial integrals, given in
Eqs.~(37) and (38) therein which, after setting $v^2=1$ and $2\vp=1$, we compare with our MIs. The second one is simply $I_{(38)}=-M_5/4$, and we agree with its expansion. The
first one, on the other hand, is not an independent MI in our basis.
Once mapped onto one of our integral families, IBP relations reduce it
to a linear combination of $M_1$ and $M_2$,
\begin{equation}
I_{(37)} = -\frac{2\,(4d^2-24d+35)}{(d-4)^2}\,M_1 - \frac{d-3}{2(d-4)}\,M_2
= -\frac{\pi^2}{6\eps}-\frac{1}{3}\bigl(\pi^2+6\zeta_3\bigr)+\Ord(\eps)\,,
\end{equation}
such that in our basis only one MI, $M_5$, is not a product of Gamma functions, compared
to two in \rcite{delRio:2023pse}.

\subsection{Three loops}\label{app:MIs3L}

The 48 three-loop MIs belong to the 16 integral families listed in \tab{families}. With
$v^2=1$ and $2\vp=1$, we define
\begin{equation}
G_T(a_1,\ldots,a_9) = \int_{k_1k_2k_3}
\prod_{j=1}^{9}\frac{1}{D_j^{a_j}}\,,
\end{equation}
where $D_j$ is the $j$-th denominator of family $T$ in \tab{families}, as indicated in its caption, with the Feynman $i0$
prescription understood. None of the MIs contains irreducible numerators. The MIs are listed in \tab{MIlist}, and the methods used to compute each of them
are summarized in \tab{MI3Lalt}.

\begin{table}[t]
\centering
\footnotesize
\begin{tabular}{ccc@{\hspace{1cm}}ccc@{\hspace{1cm}}ccc}
\toprule
MI & $T$ & $\{a_i\}$ & MI & $T$ & $\{a_i\}$ & MI & $T$ & $\{a_i\}$ \\ \midrule
1 & 1 & $000110110$ & 17 & 1 & $011111101$ & 33 & 12 & $011011101$ \\
2 & 1 & $001010111$ & 18 & 1 & $011111110$ & 34 & 12 & $011111101$ \\
3 & 1 & $001011110$ & 19 & 1 & $100111110$ & 35 & 13 & $011111110$ \\
4 & 1 & $010101110$ & 20 & 1 & $100112110$ & 36 & 13 & $110111110$ \\
5 & 1 & $010111100$ & 21 & 2 & $110100111$ & 37 & 13 & $010101110$ \\
6 & 1 & $011001011$ & 22 & 3 & $011111101$ & 38 & 14 & $100110110$ \\
7 & 1 & $011001110$ & 23 & 4 & $111111111$ & 39 & 14 & $110101110$ \\
8 & 1 & $011011001$ & 24 & 5 & $101111110$ & 40 & 14 & $110110101$ \\
9 & 1 & $001011111$ & 25 & 6 & $101111111$ & 41 & 14 & $110111101$ \\
10 & 1 & $001110111$ & 26 & 6 & $111111111$ & 42 & 14 & $111001111$ \\
11 & 1 & $001111110$ & 27 & 7 & $111111111$ & 43 & 14 & $111111001$ \\
12 & 1 & $001111111$ & 28 & 8 & $110111110$ & 44 & 14 & $111001011$ \\
13 & 1 & $011001111$ & 29 & 8 & $110011110$ & 45 & 15 & $100111110$ \\
14 & 1 & $011010111$ & 30 & 9 & $100111110$ & 46 & 16 & $011111001$ \\
15 & 1 & $011011111$ & 31 & 10 & $011011110$ & 47 & 16 & $011110110$ \\
16 & 1 & $011101110$ & 32 & 11 & $011110110$ & 48 & 16 & $011110111$ \\
\bottomrule
\end{tabular}
\caption{The 48 three-loop MIs, $G_T(a_1,\ldots,a_9)$, with the families $T$ defined in
\tab{families}. The exponents $\{a_i\}$ are given as a string of digits.}
\label{tab:MIlist}
\end{table}

\section{Analytic solution of the RG equation}\label{app:evolution}

{\allowdisplaybreaks
In this appendix we give the analytic expressions for the evolution kernels in
\eq{kernels}, for generic anomalous dimensions $\gamma$ and $\Gamma$ with coefficients defined
as in \eq{ADexp}, which we use with $\Gamma=\Gc$ and $\gamma\in\{\gC,\Gc\}$. Using
$\rd\log\mu=-\rd a_s/[2a_s\hat\beta(a_s)]$, the second kernel can be written as
\begin{equation}
\tilde k_\Gamma(\mu_0,\mu) = \frac12\int_{a_0}^{a_\mu}\!\rd a_s\,
\frac{\Gamma(a_s)}{a_s\,\hat\beta(a_s)}\int_{a_0}^{a_s}\frac{\rd a_s'}{a_s'\hat\beta(a_s')}\,,
\end{equation}
with $a_i\equiv a_s(\mu_i)$, which is the form we use below.
\begin{table}[t]
\centering
\begin{tabular}{@{}lcp{0.42\textwidth}@{}}
\toprule
Method & \# & MIs \\ \midrule
\multicolumn{3}{@{}l}{\textit{Closed form, all orders in $\eps$}} \\ \addlinespace
Direct integration ($\Gamma$ functions) & 16 & \raggedright 1--8, 29--33, 37--39 \tabularnewline \addlinespace
Direct integration (${}_3F_2$ functions) & 3 & 44--46 \\ \addlinespace
Known result \cite{Grozin:2000jv} & 1 & 47 \\ \midrule
\multicolumn{3}{@{}l}{\textit{Expansion in $\eps$}} \\ \addlinespace
Quasi-finite + \texttt{HyperInt} \cite{Grozin:2001fw,Clavero:2024yav} & 1 & 48 \\ \addlinespace
\texttt{AMFlow} + PSLQ & 27 & \raggedright 9--28, 34--36, 40--43 \tabularnewline
\bottomrule
\end{tabular}
\caption{Methods used to compute the 48 three-loop MIs, numbered as in \tab{MIlist}.}
\label{tab:MI3Lalt}
\end{table}
Defining, as in
\rcite{Hoang:2021fhn}, $b_i=\beta_i/\beta_0$ and the coefficients $c_i$ through
\begin{equation}
\frac{\beta_0\,a_s}{\hat\beta(a_s)} = 1+\sum_{i=1}^\infty c_i\,a_s^i\,,\qquad
c_{n+1} = -\sum_{i=1}^{n+1}c_{n+1-i}\,b_i\,,\quad c_0=1\,,
\end{equation}
one obtains
\begin{equation}
\tilde\omega_\gamma(\mu_1,\mu_2) = -\frac{1}{\beta_0}\Biggl[\gamma^{(0)}
\log\biggl(\frac{a_2}{a_1}\biggr)+\sum_{n=1}^\infty\hat\delta_n\bigl(a_2^n-a_1^n\bigr)\Biggr],
\end{equation}
with $\hat\delta_n\equiv\sum_{i=0}^n c_i\,\gamma^{(n-i)}/n$, and
\begin{align}
\tilde k_\Gamma(\mu_0,\mu) ={}& \frac{1}{2\beta_0^2}\sum_{n=0}^\infty k_n\,a_\mu^{n-1},\\
k_0 ={}& \Gamma^{(0)}\Biggl\{1+\frac{a_\mu}{a_0}\Biggl[\log\biggl(\frac{a_\mu}{a_0}\biggr)-1\Biggr]\Biggr\},\nn\\
k_1 ={}& \hat d_1\Biggl[\frac{a_\mu}{a_0}-1-\log\biggl(\frac{a_\mu}{a_0}\biggr)\Biggr]
+\frac{\Gamma^{(0)}c_1}{2}\log^2\biggl(\frac{a_\mu}{a_0}\biggr),\nn\\
k_{n>1} ={}& \hat d_n\biggl(\frac{a_\mu}{a_0}-1\biggr)+\Biggl[c_1\hat d_{n-1}
-\frac{c_n\Gamma^{(0)}}{n-1}\biggl(\frac{a_0}{a_\mu}\biggr)^{n-1}\Biggr]
\log\biggl(\frac{a_\mu}{a_0}\biggr)\nn\\*
&+\sum_{i=2}^{n-1}\frac{c_i\hat d_{n-i}}{i-1}\Biggl[1-\biggl(\frac{a_0}{a_\mu}\biggr)^{i-1}\Biggr]
+\frac{1}{n-1}\Biggl[1-\biggl(\frac{a_0}{a_\mu}\biggr)^{n-1}\Biggr]
\Biggl(\frac{c_n\Gamma^{(0)}}{n-1}-\sum_{i=0}^{n-1}c_i\hat d_{n-i}\Biggr),\nn
\end{align}
where $\hat d_n\equiv\sum_{i=0}^n c_i\,\Gamma^{(n-i)}/n$. At
N$^k$LL we truncate the sum in $\tilde k_{\Gc}$ and in $\tilde\omega_{\Gc}$ at $n=k$, and
that in $\tilde\omega_{\gC}$ at $n=k-1$, using the counting $\log\sim1/\as$. The
couplings $a_i$ are evaluated numerically with \texttt{REvolver}~\cite{Hoang:2021fhn}
using five-loop running at all orders. The difference with respect to a strict
$(k+1)$-loop running for $\as$ at N$^k$LL is beyond the accuracy of each order.}

\section{Massive gluon}\label{app:massive}

In this appendix we give the one-loop result for a gluon of mass $m_g$, obtained
with the same technique as the secondary massive quark corrections discussed in \msec{massive}. As there, the massive gluon
is taken to be a degree of freedom of both QCD and SCET, such that $F_1$ below is a contribution
to the matching coefficient $C_1$. We define $\hat m_g = m_g/(2\vp)$. The one-loop contribution
\mbox{$\delta C_1^{(m_g)} = a_s\,C_F\,F_1(m_g,2\vp,\mu,\eps)+\Ord(a_s^2)$} has the MB representation
\begin{equation}\label{eq:F1MB}
F_1 = \biggl[-\frac{\mu^2e^{\gamma_E}}{(2\vp)^2}\biggr]^{\eps}\int_{c-i\infty}^{c+i\infty}
\frac{\rd h}{2\pi i}\,\bigl(-\hat m_g^{-2}\bigr)^h\,\Gamma(h)\,\Gamma(1-h)\,
m_1(h,\eps)\,,
\end{equation}
\begin{figure}[t]
\centering
\includegraphics[width=\textwidth]{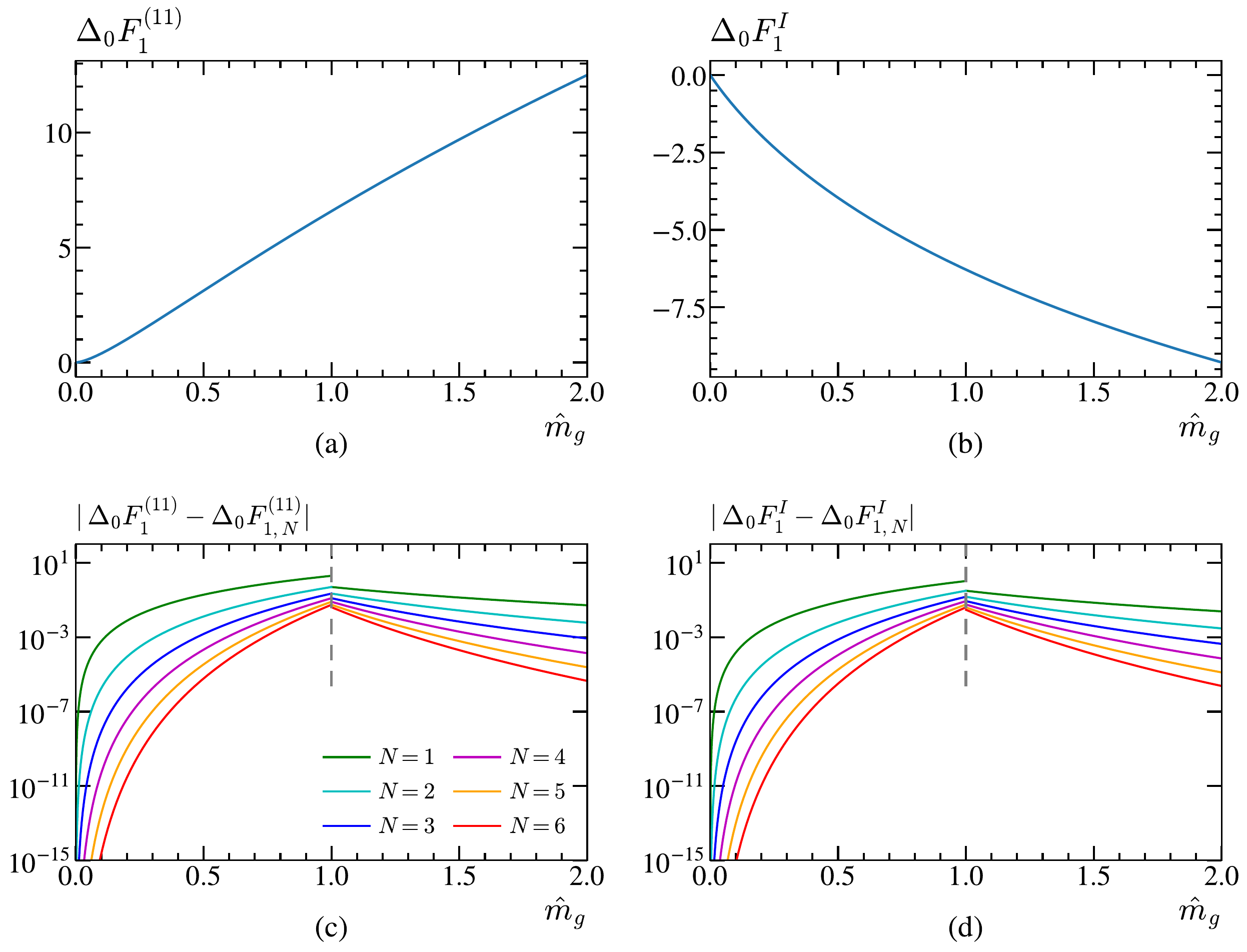}
\caption{Mass corrections from a massive gluon to (a) $c_{11}$ and (b) the imaginary part of
$c_1$. (c), (d) Absolute difference between the closed forms and their small- and large-mass
expansions, with the sums truncated at $k=N$ for $1\le N\le6$. The vertical dashed lines
indicate the boundary of convergence, $\hat m_g=1$.}
\label{fig:gluon}\panelsfour{fig:gluon}
\end{figure}%
where $C_F\,m_1(h,\eps)=b(\eps,-h)$, see \eq{bfun}, and the fundamental strip is $0<c<\eps$, as
for the massive-quark bubble in \msec{massive}. Closing the contour to the left (right)
generates the expansion for small (large) gluon mass. The pole at $h=0$ reproduces the
massless result, whose poles agree with the one-loop renormalization factor, and hence with $\Gc^{(0)}$ and $\gC^{(0)}$, while the pole at $h=\eps$ gives the decoupling limit $m_g\to\infty$:
\begin{equation}
F_1(m_g\to\infty) = -\frac{\pi\csc(\pi\eps)}{\Gamma(2-\eps)}
\bigl(-\hat m_g^{-2}\bigr)^{\eps}\biggl[-\frac{\mu^2e^{\gamma_E}}{(2\vp)^2}\biggr]^{\eps}
\bigl[(1-\eps)(2H_{-\eps}+L_m-H_{\eps-1})+1\bigr],
\end{equation}
with $L_m=\log(-\hat m_g^2)$ and $H_n$ the harmonic numbers analytically continued to
non-integer~$n$.\footnote{They are related to the digamma function through $H_n=\psi(n+1)+\gamma_E$.} As in \msec{massive}, the difference between
the massive and massless results is finite and $\mu$ independent.
We define \mbox{$F_1^{(11)}\equiv2\,\re[F_1]$} and $F_1^I\equiv\im[F_1]$, which contribute to $c_{11}$
and to $\im[c_1]$, respectively, and the mass corrections
$\Delta_0F\equiv F(m_g)-F(0)$. For $\Delta_0F_1^{(11)}$ we find the convergent series
\begin{equation}
\Delta_0F_1^{(11)} = 2+\frac{2\pi^2}{3}+2L_g+L_g^2-\sum_{k=1}^\infty g_k\,\hat m_g^{-2k}
= \hat m_g^2\biggl(2+\frac{2\pi^2}{3}-2L_g+L_g^2\biggr)+\sum_{k=2}^\infty g_{-k}\,\hat m_g^{2k}\,,
\end{equation}
where $L_g=\log(\hat m_g^2)$, $g_k\equiv2[k(k+1)L_g+1+2k]/[k^2(k+1)^2]$, and the first
(second) expression converges for $\hat m_g>1$
($\hat m_g<1$). Summing the series we find, for all $\hat m_g$,
\begin{equation}
\Delta_0F_1^{(11)} = \hat m_g^2\biggl(\frac{2\pi^2}{3}+L_g^2\biggr)
+2(1-\hat m_g^2)\biggl[\frac{\pi^2}{6}-\Li_2(1-\hat m_g^2)\biggr].
\end{equation}
The convergence radius of the two series follows from the large-$h$ behavior of the MB
integrand, $\propto\csc^2(\pi h)\hat m_g^{-2h}/h^2$, which implies that both series also
converge at $\hat m_g=1$. For the imaginary part (with the
convention $\hat m_g^2+i0$) we find
\begin{equation}
\Delta_0F_1^I = -\pi\bigl[2\hat m_g+\hat m_g^2L_g+2(1-\hat m_g^2)\log(1+\hat m_g)\bigr].
\end{equation}
The small-mass expansion of the imaginary part contains a
term linear in $\hat m_g$, a manifestation of the $u=1/2$ renormalon discussed in \msec{largeb0}.
The real part, instead, starts at $\Ord(\hat m_g^2)$. \Fig{gluon} shows the closed forms
and the convergence of the small- and large-mass expansions. Both closed forms are analytic at
$\hat m_g=1$, so an expansion around this point can be derived as in \msec{massive}, but given
their simplicity it is not needed.

\bibliographystyle{JHEP}
\bibliography{qTMD_N3LO}

\end{document}